\documentclass[a4paper,11pt]{article}
\usepackage[dvipsnames]{xcolor}
\usepackage[utf8]{inputenc}
\usepackage[bbgreekl]{mathbbol}
\usepackage{geometry}
\usepackage{multicol}
\usepackage{float} 

\usepackage{extarrows}
\usepackage{xcolor}
\usepackage{amsmath, array, amssymb, amsfonts,amsthm}
\usepackage{mathrsfs}
\usepackage{upgreek}
\usepackage{xfrac}
\usepackage[inline]{enumitem}
\setlist{nolistsep}
\usepackage[french, italian, english]{babel}
\usepackage[all]{xy}
\usepackage{txfonts}  
\usepackage{sectsty}
\usepackage{booktabs}
\usepackage{caption}
\usepackage{dsfont}
\usepackage{mathtools}
\usepackage{slashed}
\usepackage[makeroom]{cancel}
\usepackage[hidelinks]{hyperref}
\usepackage{textcomp}
\usepackage{multicol}
\usepackage[title]{appendix}
\usepackage[square,numbers,sort,compress,comma,merge]{natbib}
\let\cite\citep 
\usepackage{hyperref}
\hypersetup{colorlinks=true, urlcolor=blue, citecolor=blue, linktoc=page}

\usepackage{tikz}
\usepackage{tikz-cd}
\usetikzlibrary{cd}
\tikzcdset{
arrow style=tikz,
diagrams={>={Straight Barb[scale=0.8]}}
}
\usetikzlibrary{matrix,arrows,decorations.pathmorphing}

\DeclareMathAlphabet{\mathpzc}{OT1}{pzc}{m}{it}

\usepackage{fancybox}

\usepackage{mathrsfs}
\usepackage{scrextend}

\usepackage{dutchcal}

\renewcommand\j{\mathcal{j}}
\newcommand\h{\mathcal{h}}

\makeatletter
\renewcommand*\env@matrix[1][\arraystretch]{%
  \edef\arraystretch{#1}%
  \hskip -\arraycolsep
  \let\@ifnextchar\new@ifnextchar
  \array{*\c@MaxMatrixCols c}}
\makeatother

\newcommand{\defeq}{\vcentcolon=}
\newcommand{\rdefeq}{=\vcentcolon}

\newcommand\M{\mathcal{M}}

\newcommand\RR{\mathbb{R}}
\newcommand\CC{\mathbb{C}}

\newcommand\id{\textit{id}}

\newcommand\G{\mathcal{G}}

\renewcommand\H{\mathcal{H}}

\newcommand\SO{\mathcal{SO}}
\newcommand\SL{\mathcal{SL}}

\newcommand\K{\mathcal{K}}
\newcommand\J{\mathcal{J}}

\newcommand\GL{\mathcal{GL}}

\newcommand\W{\mathcal{W}}
\newcommand\vphi{\varphi}

\renewcommand\l{\text{\tiny{L}}}

\renewcommand\epsilon{\varepsilon}

\newcommand\rarrow{\rightarrow}
\newcommand\xrarrow{\xrightarrow}

\newcommand\aut{\mathfrak{aut}}
\newcommand\diff{\mathfrak{diff}}

\newcommand\LieG{\mathfrak{g}}
\newcommand\LieH{\mathfrak{h}}

\newcommand\su{\mathfrak{su}}
\newcommand\so{\mathfrak{so}}
\renewcommand\sl{\mathfrak{sl}}

\newcommand\gl{\mathfrak{gl}}

\newcommand\ups{\upupsilon}

\renewcommand\t{\tilde}
\renewcommand\b{\bar }

\renewcommand\d{\partial}
\newcommand\s{\sigma}
\newcommand\bs{\boldsymbol}

\renewcommand\-{^{-1}}
\newcommand\Ad{\text{Ad}}
\newcommand\ad{\text{ad}}
\renewcommand\id{\text{id}}

\makeatletter

\newcommand{\Rmnum}[1]{\expandafter\@slowromancap\romannumeral #1@}
\makeatother

\makeatletter
\newcommand{\leqnomode}{\tagsleft@true\let\veqno\@@leqno}
\newcommand{\reqnomode}{\tagsleft@false\let\veqno\@@eqno}
\makeatother

\DeclareMathOperator{\Diff}{Diff}
\DeclareMathOperator{\Aut}{Aut}

\DeclareMathOperator{\Tr}{Tr}

\theoremstyle{definition}

\usepackage{tikz}
\newcommand{\ghostbuster}{%
\begin{tikzpicture}[baseline=-0.5ex,scale=0.16]
  \draw[red,  thick] (0,0) circle (1.35);
  \fill[white,draw=black,line width=0.8pt]
    (-0.65,-0.65)
    .. controls (-0.8,0.0) and (-0.65,0.75) .. (0,0.85)
    .. controls (0.65,0.75) and (0.8,0.0) .. (0.65,-0.65)
    -- (0.35,-0.42) -- (0.0,-0.65)
    -- (-0.3,-0.42) -- cycle;
  \fill[black] (-0.28,0.25) circle (0.09);
  \fill[black] (0.28,0.25) circle (0.09);
  \draw[red,line width=1pt] (-0.95,0.95) -- (0.95,-0.95);
\end{tikzpicture}%
}

\newcommand{\ghostplain}{%
\begin{tikzpicture}[baseline=-0.5ex,scale=0.16]
  \fill[white,draw=black,line width=0.8pt]
    (-0.65,-0.65)
    .. controls (-0.8,0.0) and (-0.65,0.75) .. (0,0.85)
    .. controls (0.65,0.75) and (0.8,0.0) .. (0.65,-0.65)
    -- (0.35,-0.42) -- (0.0,-0.65)
    -- (-0.3,-0.42) -- cycle;

  \fill[black] (-0.28,0.25) circle (0.09);
  \fill[black] (0.28,0.25) circle (0.09);
\end{tikzpicture}%
}

\newcommand{\partialghosbusting}{%
  \ghostbuster
  \hspace{0.13em}%
  {\scriptsize$+$}%
  \hspace{-0.1em}
  \ghostplain
}


\begin{document}


\title{\vspace{-1.2cm}Schwarzian through Cocyclic Dressing \\ 
in Projective Cartan Geometry}

\author{J. T. \textsc{François} $\,{}^{a,\, b,\, c,\,
*}$ \and L. \textsc{Ravera} $\,{}^{d,\,e,\,f,\,\star}$ }

\date{}

\maketitle
\begin{center}
\vskip -0.8cm
\noindent
${}^a$ Department of Philosophy, University of Graz -- Uni Graz. \\
Heinrichstraße 26/5, 8010 Graz, Austria.\\[1mm]
 
${}^b$ Department of Mathematics \& Statistics, Masaryk University -- MUNI.\\
Kotlářská 267/2, Veveří, Brno, Czech Republic.\\[1mm] 

${}^c$ Department of Physics, Mons University -- UMONS.\\
20 Place du Parc, 7000 Mons, Belgium.\\[1mm]

${}^d$ DISAT, Politecnico di Torino -- PoliTo. \\
Corso Duca degli Abruzzi 24, 10129 Torino, Italy. \\[1mm]

${}^e$ Istituto Nazionale di Fisica Nucleare, Section of Torino -- INFN. \\
Via P. Giuria 1, 10125 Torino, Italy. \\[1mm]

${}^f$ \emph{Grupo de Investigación en Física Teórica} -- GIFT, UCSC. \\
Universidad Cat\'{o}lica De La Sant\'{i}sima Concepci\'{o}n (UCSC), \\ Alonso de Ribera 2850, Concepción, Chile. \\[1mm]

\vspace{.2mm}

${}^*$ {\small{jordan.francois@uni-graz.at}} \qquad \quad ${}^\star$ {\small{lucrezia.ravera@polito.it}}
\end{center}


\vspace{-6mm}

\begin{abstract}

The Dressing Field Method is applied within $1D$ projective Cartan geometry. 
The dressed projective Cartan connection, a relational variable, is a cocyclic gauge field whose transformation via a 1-cocycle of Diff$(M)$ features the Schwarzian derivative shift. 
It thus generalizes the coadjoint representation of the Bott-Thurston group, and encodes the universal structure of energy-momentum (EM) tensors of $2D$ CFTs.
Upon dressing for Diff$(M)$, formally, the  fully invariant projective Cartan connection then yields invariant CFT EM tensors. 
Dressed projective tractors, also seen as $1D$ twistors, encode Sturm-Liouville-Hill operators when covariantly constant.
In the dressed BRST structure of the  geometry, the dressed ghost underpins the Schwarzian anomaly.

\end{abstract}

\noindent
\textbf{Keywords}: Projective Cartan geometry, Schwarzian, CFT, Dressing Field Method, relational variables.

\vspace{-4mm}

\tableofcontents

\section{Introduction}
\label{Introduction}

In  \cite{Polyakov1989} Polyakov obtained the central extension of the algebra of  vector fields of a $2D$ manifold (string worldsheet) from the Lie algebra of `gauge translations' preserving a peculiar gauge fixing of an $S\!L(2, \RR)$ gauge potential. 
This~``\emph{geometrical surprise}" was revisited in  \cite{Lazzarini-Tidei2008}, which correctly pointed out the relevance of the projective Cartan geometric viewpoint.
 But it also used the language of higher frame bundles \cite{Kobayashi1972, Kobayashi-Nagano1964, Ogiue, Kobayashi1961} which, while elegant abstractly, is computationally rather heavy.
 Both \cite{Polyakov1989, Lazzarini-Tidei2008} relied essentially on the notion of gauge fixing, which tends to \mbox{obscure} the conceptual mechanism at play, as well as the connections to the rich underlying mathematical structures.

We here demonstrate that the latter are transparently revealed through the 
the Dressing Field Method (DFM), a systematic framework allowing an invariant relational (re)formulation of general-relativistic gauge field theories (gRGFTs) \cite{JTF-Ravera2024gRGFT, JTF-Ravera-MFS2026, Francois2023-a, JTF-Ravera2025-AdP, JTF-Ravera_NoBdryPb_2025, JTF-RaveraMAG2025, JTF-Ravera2025-Bundle-NR-Mech, Ravera:2026vwp}, conceptually rooted in the foundations of the topic \cite{JTF-Ravera-Foundation2025, Berghofer-et-al2026, Francois2018}.
Let us preview the result obtained.

Though there is by now a fair body of work on the DFM, 
it not yet mainstream. 
So,~as necessary background, section \ref{The Dressing Field Method and relational formulation} gives a dense but self contained primer, hopefully  accessible.
It~is~not a mere review, but
 contains original results: notably Proposition 3 of section \ref{Partial symmetry reduction and residual transformations of the first kind: cocyclic fields} and its BRST version Proposition 3.b in section~
\ref{Dressed BRST framework and dressed ghosts}.\footnote{The latter section, detailing the notion of \emph{dressed BRST algebra} and \emph{dressed ghost}, happens to answer  questions raised in recent literature  \cite{Freidel-Kirklin2026, Grassi-Porrati2024} regarding the link between BRST (gauge fixing) and dressing.}
Section \ref{Projective Cartan geometry} then succinctly presents projective Cartan geometry, in particular its $1D$ version to which the DFM is to be applied. 
There as throughout this work, we shall systematically use a matrix notation: 
 not uncommon in Cartan geometry \cite{Sharpe, Cap-Slovak09}, but less widespread in theoretical physics despite its great efficiency. 
In~that we follow the  Souriau-Duval school \cite{Souriau1974, Duval-et-al1982, Duval-et-al1983}. 
It is instrumental in  revealing key aspects of the relevant  mathematical structure to be discussed.

This will show in the main section \ref{Dressing in 1D projective Cartan geometry} where,  extracting dressing fields from the   $1D$ projective Cartan connection $\upvarpi$, we build 
the (self-) dressed gauge-invariant field $\upvarpi^{\bs u}$ (naturally a relational variable).
Its residual transformations under diffeomorphisms (computed via three 
elementary matrix products) involve
the group-valued 1-cocycle~$C(\j)$ for $\Diff(M)$
-- a key output of the DFM -- 
 making it a
 \emph{cocyclic  field} \cite{Francois2019_II}. 
 As a result, the $\Diff(M)$-transformation of $\upvarpi^{\bs u}$'s Schouten component 
features the Schwarzian derivative of $\psi \in \Diff(M)$.
 This shows dressed cocyclic projective Cartan connections to be the geometric underpinning of $2D$ CFT energy-momentum  tensors (clarifying \cite{Polyakov1989, Lazzarini-Tidei2008}); such CFTs are also thereby revealed to be dressed (relational) theories. 
 We~next show how one may dress further and produce a $\Diff(M)$-invariant dressed projective Cartan connection $\upvarpi^{(\bs \ups, \bs u)}$, a
 fully relational variable  encoding $\Diff(M)$-invariant CFT energy-momentum  tensors. 
We then consider dressed projective tractors ${\sf t}^{\bs u}$, which can be understood as $1D$ twistors, whose
covariant constancy is shown to encode Sturm-Liouville-Hill operators.
The (dressed) BRST treatment of the above illustrates the DFM inbuilt `ghost-busting mechanism'. 

Section \ref{Relation to the Bott-Thurston and Gelfand-Fuchs 2-cocycles}
 reveals why  $\upvarpi^{\bs u}$  generalizes the coadjoint representation of the Gelfand-Fuchs-Weis (Virasoro) algebra $\widehat\diff(S^1)$ and of the Bott-Thurston group $\widehat\Diff(S^1)$. 
The 1-cocycle $C(\j)$ and its linearization, the 1-cocycle $a(X)$ of $\diff(M)$,  establish  maps of  group and Lie algebra cohomologies, which allow to build the Bott-Thurston 2-cocycle from an Heisenberg 2-cocycle, and the Gelfand-Fuchs 2-cocycle from a Kac-Moody 2-cocycle. 

Section \ref{Conclusion} concludes with  brief remarks on other natural applications of our framework, and on the relevance of the results presented here to the broader DFM-based program of relational formulation (and quantization) of gRGFTs.
A short appendix \ref{Appendix A} 
revisits a well-known example, providing a  simple(r) case of $\Diff(M)$-cocyclic fields.

\clearpage

\section{The Dressing Field Method and relational formulation}
\label{The Dressing Field Method and relational formulation}

To describe the basics of the Dressing Field Method (DFM), we must first review elementary notions about the kinematics of classical gRGFTs. 
This is also the occasion to fix our notations.

\subsection{Kinematics of general-relativistic gauge field theories} 
\label{Kinematics of general-relativistic gauge field theories} 

A point $\upphi$ of the field space $\Phi$ of a gRGFT is a collection of forms $\upphi=\{\upphi_i\}$ on an $N$-dimensional manifold $M$ 
\emph{a priori} representing the manifold of spatiotemporal events.
Typically one has $\upphi=\{A, e, \vphi, \ldots \}$, with $A \in \Omega^1(M, \LieH)$ a gauge potential with values in $\LieH$ the Lie algebra of a Lie group $H$, $\vphi \in \Omega^0(M, V)$ a matter field with values in a representation $(\rho, V)$ of $H$, $e$ a soldering 1-form (yielding a metric $g$), etc. 
Fields are subject to the right action of the group $\mathfrak G=\Diff(M) \ltimes \H$, with $\Diff(M)$ the group of diffeomorphism of $M$ and the (`internal') gauge group defined by $\H \defeq \big\{ \eta, \gamma: M \rarrow H \,|\, \eta^\gamma=\gamma\- \eta \gamma \big\}$,
where $\eta^\gamma$ denotes the action of the element $\gamma$ on $\eta$. 
The semi-direct product is 
$
(\psi, \gamma)\cdot(\psi', \gamma')= \big(\psi \circ \psi', \, \gamma(\psi^{-1*} \gamma') \big),
 \text{ so that } 
(\psi, \gamma)\- = (\psi\-, \psi^* \gamma\-).
$
The right action on field space is
\begin{equation}
\label{right-action-Phi}  
\begin{aligned}
\Phi \times \big( \Diff(M) \ltimes \H\big) &\rarrow \Phi, \\
 \big( \upphi; (\psi, \gamma) \big) &\mapsto \upphi^{(\psi, \gamma)} \defeq \psi^* (\upphi^\gamma) = \psi^* \big({\sf a}(\gamma\-)\, \upphi \big),
\end{aligned}
\end{equation}
with  ${\sf a}$ the right action of $\H$ on $\Phi$:  $\Phi \times \H \rarrow \Phi$, $(\upphi, \gamma) \mapsto \upphi^\gamma \defeq {\sf a}(\gamma\-)\, \upphi$.
Typically, for a  standard gauge potential $A$, its curvature 2-form $F=dA +\tfrac{1}{2}[A, A] \in \Omega^2(M, \LieH)$, and a standard matter representation-valued field $\vphi$, we have:
$A^\gamma = {\sf a}(\gamma\-)\,A \defeq \gamma\- A \gamma + \gamma\- d\gamma$,  $F^\gamma = {\sf a}(\gamma\-)\,F \defeq \gamma\- F \gamma$, and $\vphi^\gamma = {\sf a}(\gamma\-)\,\vphi \defeq \rho(\gamma)\- \vphi$.
In case $H=S\!O(1,3)$, the previous holds, and for the co-tetrad field $e$ in the defining representation we get $e^\gamma =\gamma\- e$. 

Infinitesimal transformations of $\upphi$ are given  by the linearization of  \eqref{right-action-Phi}, i.e.\ by the action of the Lie algebra Lie$\mathfrak{G}=\diff(M) \ltimes \text{Lie}\H$ on~$\Phi$, with Lie bracket
$
\big[\,(X', \lambda')\,,\  (X, \lambda) \,\big]_{\text{Lie}\mathfrak{G}}
=
\left( \, [X', X]_\diff\,, \ [\lambda', \lambda]_\LieH - X'(\lambda) + X(\lambda)\, \right),
$
where $[X', X]_\diff=-[X', X]_{\Gamma(TM)} = \mathfrak{L}_{X} X'$  and 
$\mathfrak L_X$ is the Lie derivative along $X\in \diff(M)\simeq \Gamma(TM)$.
Its action  is
\begin{equation}
\label{right-action-Phi-inf}  
\begin{aligned}
\Phi \times \big( \diff(M) \ltimes \text{Lie}\H\big) &\rarrow \Phi, \\
 \big( \upphi; (X, \lambda) \big) &\mapsto  \delta_{(X, \lambda)} \upphi 
 =
 \delta_X \upphi + \delta_\lambda \upphi
 \defeq
 \mathfrak L_X \upphi - \alpha(\lambda)\upphi.
\end{aligned}
\end{equation}
Here
$\mathfrak L_X \upphi \defeq \tfrac{d}{ds} \upphi^{\psi_s} |_{s=0} 
=
\tfrac{d}{ds} \psi_s^* \upphi |_{s=0} 
\rdefeq 
L_X \upphi$,\footnote{The Lie derivative on forms, also given by Cartan $L_X = \tfrac{d}{ds} \upphi^*_s |_{s=0} = [\iota_X, d]$,  can differ from the general Lie derivative $\mathfrak{L}_X$,
See  \eqref{Res-1st-kind-cocylic-diff-4} below.} with $\psi_{s=0}=\id_M$,
and
$\alpha: \Phi\, \times\,$Lie$\H \rarrow \Phi$ the linearization of the action ${\sf a}$.
Typically, $\delta_\lambda A = D\lambda= d\lambda +[A, \lambda]$, $\delta_\lambda F = [F, \lambda]$, $\delta_\lambda \vphi = -\rho_*(\lambda)\vphi$, and if $\LieH=\so(1,3)$ we have $\delta_\lambda e =-\lambda e$.

The field space $\Phi$ is fibered by the action \eqref{right-action-Phi}, generating orbits of fields $\mathcal O_{\upphi}$, i.e.\ fibers of $\Phi$.
Excluding field configurations $\upphi_0$ with isometry subgroups, that is considering the physically realistic case, $\Phi$ becomes a principal bundle with \emph{structure group} $\mathfrak G=\Diff(M)\ltimes \H$, with canonical projection $\uppi: \Phi \rarrow \mathcal M= \Phi/\mathfrak G$, where $\mathcal M$ is the base moduli space of orbits, whose points $\{\upphi\}$ are equivalence classes under \eqref{right-action-Phi}, and which thus \emph{abstractly} encodes the physical degrees of freedom (d.o.f.) of a gRGFT. 
The \emph{gauge group} of $\Phi$ is defined by 
\begin{align}
\text{Gau}(\Phi) \defeq \Big\{ (\bs\psi, \bs\gamma): \Phi \rarrow  \mathfrak{G}\,|\, (\bs\psi, \bs\gamma)\big[\upphi^{(\psi, \gamma )} \big]=(\psi, \gamma)\- \cdot (\bs\psi, \bs\gamma)\big[\upphi\big] \cdot (\psi, \gamma) \Big\},
\end{align}
and is isomorphic to the group $\Aut_v(\Phi)$ of vertical automorphisms of $\Phi$, whose elements $\Xi \in \Aut_v(\Phi)$ induce motion along fibers $\mathcal O_\upphi$, so $\id_\M$ on $\M$.
The gauge group Gau$(\Phi)$ is the mathematical object underpinning the notion of ``field-dependent local transformations" one may encounter in  physics -- where  $\mathfrak{G}$ is thus requalified as the group of ``field-independent local transformations". 
It turns out that  Gau$(\Phi)$ is the full
\emph{covariance group} of gRGFTs \cite{JTF-Ravera2024gRGFT}.\footnote{This was foresaw first by Bergmann and Komar  \cite{Bergmann-Komar1972}, considering  covariance of GR under
metric-dependent diffeomorphisms, $\bs\psi[g]$.}
 \medskip
 
\noindent  {\bf Gauge fixing:}  
 Geometrically, a (perfect) gauge fixing is a local section of $\Phi$, $\bs\upsigma: \mathcal U \subset \M \rarrow \Phi_{|\mathcal U}$, $\{\upphi\} \mapsto \bs\upsigma(\{\upphi\})$, whose image is a slice cutting fibers $\mathcal O_{\upphi} \subset \Phi_{|\mathcal{U}}$ once (ideally). By definition of a section, $\uppi \circ \upsigma =\id_\mathcal{U}$.
 Concretely, the image is given by a functional constraint equation on the fields, Im$\bs\upsigma \defeq\{\upphi \in \Phi\, |\, \mathcal C(\upphi)=0 \}$. 
 Such a constraint is not preserved by the action of the structure group $\mathfrak{G}$, $\mathcal C(\upphi^{(\psi, \gamma)})\neq 0$, reflecting the fact that local sections are of course not generically $\mathfrak{G}$-invariant.\footnote{If there is a subgroup $\mathfrak{G}_\mathcal{C}$  defined by elements s.t.\ $\mathcal C(\upphi^{(\psi, \gamma)})=0=\mathcal C(\upphi)$, then the constraint defines an `imperfect', or `partial' gauge fixing: it selects a subbundle $\Phi_\mathcal{C}$ with structure group $\mathfrak{G}_\mathcal{C}$, the residual local symmetry remaining after partial gauge fixing. }
Gauge fixing can be imposed kinematically, by hand, or `dynamically' so to speak, by adding a Lagrange multiplier term $\uplambda\, \mathcal C(\upphi)$ in the Lagrangian of a theory, so that variation w.r.t.\ to the auxiliary variable $\uplambda$ yields the gauge-fixing constraint as its field equation. 
BRST gauge fixing exemplifies this.
\medskip
 
\noindent  {\bf BRST formalism:} 
The BRST framework for gRGFTs is a way to deal with infinitesimal $\mathfrak{G}$-transformations of fields and functionals thereof. 
The BRST complex (and its cohomology) is essentially the Chevalley-Eilenberg complex (and cohomology) of  Lie$\mathfrak{G}=\diff(M)\,\ltimes$ Lie$\H$ with coefficients in the space $\mathcal P(\Phi)$ of differential polynomial functionals of the fields $\upphi$. 
A key object is the pair of \emph{ghost fields} $(\xi, v)$, which 
is effectively  a place holder for any element of Lie$\mathfrak{G}$. 
Ghosts and  standard fields are given respectively ghost degrees $gh(\xi, v)=1$ and $gh(\upphi)=0$.
The BRST operator $s$ increases the ghost degree by 1, it is s.t.\ $(d+s)^2=0$, so $\{\upphi, (\xi, v)\}$ equipped with $d+s$ is a differential bigraded algebra, with total degree $deg =dR +gh$, the sum of the de Rham and ghost degrees -- brackets are accordingly bigraded. 
The elementary BRST algebra, i.e.\ the action of $s$ on the fields and ghosts, is 
\begin{equation}
\label{BRST-bare}
\begin{aligned}
s\upphi 
&=
s_{\text{\tiny{$\diff$}}}\upphi \, +\,  s_{\text{\tiny{int}}}\upphi 
&\quad 
  s(\xi, v)
&= -\tfrac{1}{2}
\big[\,(\xi, v)\,,\ (\xi, v) \,\big]_{\text{Lie}\mathfrak{G}}
=
\left( -\tfrac{1}{2} [\xi, \xi]_{\text{\tiny{$\diff$}}} \,,\
\mathfrak{L}_\xi v  - \tfrac{1}{2}[v, v]_\LieH    \,\right) 
\\[-.2mm]
 &=
 \mathfrak{L}_\xi \upphi \ +\, (-)^{deg(\upphi)} \, \alpha(v)\,\upphi, 
 &\quad 
 \hookrightarrow  
 &=
(s \xi , s v)
 =
\left(\,  s_{\text{\tiny{$\diff$}}}\, \xi\, , \  s_{\text{\tiny{$\diff$}}} v +  s_{\text{\tiny{int}}}\, v\, \right).
\end{aligned}
\end{equation}
Here, $s_{\text{\tiny{int}}}$ generates  `internal' gauge (local) transformations, while $s_{\text{\tiny{$\diff$}}}$ generates $\diff(M)$ (external) transformations.
The~first~relation indeed reproduces \eqref{right-action-Phi-inf} replacing  $(X, \lambda)$ by the ghost fields, and accounting for the total degree. 
The~second relation  ensures that $s^2 \equiv 0$ on $\{ \upphi, (\xi, v)\}$ -- and shows that $(\xi ,v)$ is the Maurer-Cartan form on $\mathfrak{G}$.
The~space of $s$-closed functionals $Z^\bullet(s)$  is the space of $\mathfrak G$-invariant functionals on~$\Phi$.

\subsection{Dressing map and relational variables}
\label{Dressing map and relational variables}

The key notion of the DFM  is that of $\mathfrak{G}$-dressing field: it is
a pair of $\upphi$-dependent maps 
$(\bs\upsilon, \bs u)=\big(\bs\upsilon[\upphi], \bs u [\upphi]\big)$, 
where $\bs\upsilon:N \rarrow M$ is a smooth diffeomorphism between a model manifold $N$ (e.g.\ $N=\mathbb R^n$) and $M$ (or a subset $U\subset M$ where $\upphi$ are defined), and $\bs u: M \rarrow H$ is  a smooth map on $M$ (or, again, $U$ where $\upphi$ are defined).
The dressing fields satisfy the defining $\mathfrak{G}$-transformation (or `equivariance') property
\begin{equation}
\label{dressing-field-def}
\begin{aligned}
\left( \, \bs \upsilon\big[\upphi^{(\psi, \gamma)}\big]\,,\ \bs u \big[\upphi^{(\psi, \gamma)} \big] \right)
&=
\Big(\psi\- \circ \upsilon[\upphi]\, ,\ \psi^*(\gamma\- u [\upphi])\, \Big)
=
(\psi, \gamma)\-\cdot
\big(\,\bs \upsilon[\upphi]\,, \  \bs u[\upphi]\,\big),
\\[.5mm]
\text{or simply }\quad 
(\bs \upsilon, \bs u)^{(\psi, \gamma)}
&=
(\psi, \gamma)\-\cdot
(\bs \upsilon, \bs u).
\end{aligned}
\end{equation}
This property linearizes as the Lie$\mathfrak{G}$-transformation 
$\delta_{(X,  \lambda)}(\bs \upsilon, \bs u)
=
\big( - X \circ \bs \upsilon\,, \ \mathfrak L_X \bs u\, - \lambda \bs u  \,\big)$.
A dressing field induces the \emph{dressing map}
\vspace{-1mm}
\begin{equation}
\label{Dressing-map}
\begin{aligned}
F_{(\bs \upsilon, \bs u)}: \Phi &\rarrow \Phi^{(\bs \upsilon, \bs u)}\simeq \mathcal M, \\[-.3mm]
\upphi &\mapsto F_{(\bs \upsilon, \bs u)}\upphi=\upphi^{(\bs \upsilon, \bs u)}:= {\bs\upsilon}^* (\upphi^{\bs u})= \bs\upsilon^* \big({\sf a}(\bs u\-)\, \upphi \big),
\end{aligned}
\end{equation}
where $\upphi^{(\bs \upsilon, \bs u)}$ are $\mathfrak{G}$-\emph{invariant dressed fields}, points of the space of dressed fields $\Phi^{(\bs \upsilon, \bs u)}$, in 1:1 correspondence with points ($\mathfrak{G}$-classes) $\{\upphi\} \in \M$.
In particular, the $\H$-dressed gauge potential, curvature, and matter fields are 
\begin{equation}
\label{A-phi-H-dressing}
A^{\bs u}:=\bs u\- A \bs u + \bs u \- d \bs u, 
\quad 
F^{\bs u}:=\bs u\- F \bs u, 
 \quad
\varphi^{\bs u}:= \rho(\bs u)\- \varphi,
\quad\text{ and } \quad 
D^{\bs u} \vphi^{\bs u}
= \rho(\bs u)\-DA
= d\vphi^{\bs u} + \rho(A^{\bs u})_*\,\vphi^{\bs u},
\end{equation}
all  clearly $\H$-invariant, and reproducing the notion of Dirac variables/dressing as first found in \cite{Dirac55, Dirac58}.
Comparing \eqref{A-phi-H-dressing} with \eqref{right-action-Phi}, one sees the `DFM rule of thumb' in effect: To dress, first compute the local transformation of your fields, then replace the group elements by dressing fields. The resulting dressed fields are automatically invariant.

We stress that given the defining property \eqref{dressing-field-def}, dressing fields are not gauge group elements, $(\bs\upsilon, \bs u)\notin$ Gau$(\Phi)$: they do not generate elements of $\Aut_v(\Phi)$. 
From which follows that dressed fields 
are \emph{not} elements of $\Phi$, and thus 
cannot be understood as
 `gauge-fixed versions' of the bare fields $\upphi$, i.e.\ as  points of the latter's orbits $\mathcal{O}_\upphi$.
 Gauge fixing and dressing are technically and conceptually distinct operations: 
This should be clear from the fact that the dressing map \eqref{Dressing-map} realizes the canonical projection $\Phi$, $F_{(\bs\upsilon , \bs u)}\simeq \uppi$. 
Gauge fixing  and dressing are thus ``opposite" maps, as local sections and canonical projection are, 
$F_{(\bs\ups, \bs u)} \circ \bs\upsigma \simeq \uppi \circ \upsigma = \id_\M$. 
See \cite{JTF-Ravera2024gRGFT, Berghofer-Francois2024} for  further discussion.

As the dressing field $(\bs \upsilon, \bs u)$ is $\upphi$-dependent, the dressed fields $\upphi^{(\bs \upsilon, \bs u)}$ have a natural \emph{relational interpretation}: 
the d.o.f.\ of $\upphi$ entering $(\bs \upsilon, \bs u)$ act as a \emph{physical reference frame} coordinatizing the remaining d.o.f.\ of $\upphi$.
Dressed fields $\upphi^{(\bs \upsilon, \bs u)}$ are thus general invariant \emph{relational variables}.\footnote{
In the terminology of \cite{Rovelli2002, Rovelli2004}, d.o.f.\ in $(\bs\upsilon, \bs u)$ and those remaining in $\upphi$ are ``partial observables", while $\upphi^{(\bs\upsilon, \bs u)}$ are ``complete  observables''.}   
The dressing map,  a $\upphi$-dependent realization of the canonical projection $\uppi$, thus implements a relational coordinatization of the moduli space $\M$.

In particular,  
the d.o.f.\ of $\upphi$ entering $\bs\ups$ form a spatio-temporal reference frame for those remaining.
\enlargethispage{.4\baselineskip}
They define  $\Diff(M)$-invariant \emph{dressed regions} $U^{\bs\ups}\defeq \bs\ups\-(U) \subset$ Im$\bs\ups\-$, where $U\subset M$ are `bare' unphysical regions (where $\upphi$ are defined) which form the `defining representation' for $\Diff(M)$ whose right action is $(U, \psi) \mapsto U^\psi\defeq \psi\-(U)$. 
Collectively, dressed regions form the physical $\Diff(M)$-invariant spacetime $M^{\bs\ups}=$ Im$\bs\ups\-=N$,  where the dressed fields $\upphi^{(\bs \upsilon, \bs u)}$ `live' (which proves once more that they are not points of the original field space $\Phi$)  and are integrated.

Indeed, for $\mathcal F(\upphi)$ a functional of $\upphi$ that is an $n$-form on $M$, with integral $I=\int_U \mathcal F(\upphi)$ over a domain $U\subset M$, 
one defines the physical (dressed) integrals
$I^{(\bs\ups, \bs u)}\defeq \int_{U^{\bs\ups}} \mathcal F\big(\upphi^{(\bs\ups, \bs u)} \big)$ on $U^{\bs\ups}\subset M^{\bs\ups}$, which is $\mathfrak G$-invariant.
If $\mathcal F(\upphi)$ is $\H$-invariant, then, by definition of integrals, $I$ is $\Diff(M)$-invariant, but, furthermore, since integration is invariant under $\Diff(N,M)$, it is the case that 
$I^{(\bs\ups, \bs u)}\defeq \int_{U^{\bs\ups}} \mathcal F\big(\upphi^{(\bs\ups, \bs u)} \big)
=
\int_{\bs\ups\-(U)}  \bs\ups^* \mathcal{F}(\upphi^{\bs u})
=\int_U \mathcal{F}(\upphi) =I$, which is why `bare' integrals using `unphysical' objects (spaces and fields) can still yield physical magnitudes. 
See \cite{JTF-Ravera2024gRGFT} for details.

\subsubsection{Partial symmetry reduction and residual transformations of the first kind: cocyclic  fields} 
\label{Partial symmetry reduction and residual transformations of the first kind: cocyclic fields} 

Suppose there is a normal subgroup ${\mathfrak{K}} \triangleleft \mathfrak{G}$, s.t.\ $\mathfrak{J} = \mathfrak{G}/ \mathfrak{K}$ is a group. 
Admitting furthermore that $\mathfrak{J}$ naturally identifies as a subgroup of $\mathfrak{G}$, then the latter can be written as a semi-direct product $\mathfrak{G}= \mathfrak{J} \ltimes \mathfrak{K}$. 
Suppose one identifies in a theory a $ \mathfrak{K}$-dressing field, i.e.\ $(\bs\ups, \bs u)$ satisfying \eqref{dressing-field-def} for $(\psi, \gamma) \in \mathfrak{K}$; then, the $\mathfrak K$-invariant dressed fields $\phi^{(\bs\ups, \bs u)}$ should display residual $\mathfrak J$-transformations, called residual transformations of the first kind \cite{JTF-Ravera2024gRGFT}. 
These are well-defined, and easily found (in principle), since the $\mathfrak J$-transformations of the bare fields $\upphi$ are known, and allow to derive the $\mathfrak J$-transformation of $(\bs\ups, \bs u)=\big(\bs\ups[\upphi], \bs u[\upphi]\big)$. 

Consider the important case of internal gauge symmetries, when the gauge group is $\H =\J \ltimes \K$. 
Suppose the theory admits a $\K$-dressing field ${\bs u}={\bs u}[\upphi]$, s.t.\ ${\bs u}^\gamma = \gamma\- {\bs u}$ for $\gamma \in \K$. 
Then $\upphi^{\bs u}={\sf a}(\bs u\-)\, \upphi$ are $\K$-invariant fields. 
Their residual $\J$-transformations are $(\upphi^{\bs u})^\kappa=\big(\upphi^\kappa \big)^{u^\kappa}$ for $\kappa \in \J$, and are thus controlled by $\bs u^\kappa\defeq \bs u[\upphi^\kappa]$, which in turn is in principle determinable since  $\upphi^\kappa$ is known.
Three cases are especially neat and worth stressing.
In the following, we give them in the form of propositions.

\medskip
\noindent  \underline{{\bf \textit{Proposition 1}}}: 
If the $\K$-dressing field $\bs u$ has $\J$-transformation given by 
\vspace{-1mm}
\begin{align}
\label{Res-1st-kind-stand-0}
\bs u^\kappa = \kappa\- \bs u\kappa,
\quad \text{ for }\quad
\kappa \in \J,
\end{align}
then the $\K$-invariant dressed field $\upphi^{\bs u}$ are \emph{standard} $\J$-gauge fields, i.e.\ transform as
\begin{align}
\label{Res-1st-kind-stand-1}
(\upphi^{\bs u})^\kappa 
=
{\sf a}(\kappa\-)\, \upphi^{\bs u},
\end{align}
which is easily checked: 
$(\upphi^{\bs u})^\kappa 
\defeq\big({\sf a}(\bs u\-)\upphi \big)^\kappa 
={\sf a}\big((\bs u^\kappa)\-\big)\, \upphi^\kappa
={\sf a}(\kappa\-\bs u\- \kappa)\, {\sf a}(\kappa\-)\upphi
={\sf a}(\kappa\-\bs u\-) \upphi
\rdefeq{\sf a}(\kappa\-)\, \upphi^{\bs u}.$
In particular, for a dressed gauge potential, its dressed curvature, and a dressed matter field, this is
\begin{align}
\label{Res-1st-kind-stand-2}
(A^{\bs u})^\kappa = \kappa\- A^{\bs u} \kappa + \kappa\- d\kappa, 
\quad 
(F^{\bs u})^\kappa = \kappa\- F^{\bs u} \kappa,
\quad\text{and} \quad
(\vphi^{\bs u})^\kappa =  \rho(\kappa)\- \vphi^{\bs u}.
\end{align}
So $A^{\bs u}$ behaves as a standard $\J$-gauge potential,  yielding the $\J$-covariant derivative $D^{\bs u} \vphi^{\bs u} =d\vphi^{\bs u} +\rho(A^{\bs u})_*\, \vphi^{\bs u}$ as~in~\eqref{A-phi-H-dressing}.

If furthermore  the dressing field $\bs u$ $\Diff(M)$-transforms as 
$\bs u[\upphi]^\psi = \bs u[\upphi^\psi]=\bs u[\psi^*\upphi] =\psi^* \bs u[\upphi] = \bs u[\upphi]  \circ \psi$, or more simply $\bs u^\psi =\psi^*\bs u$,
then it follows that $\bs u^{(\psi, \kappa)} = \psi^*(\kappa\- \bs u \kappa)$,  
so that  
\begin{align}
\label{Res-1st-kind-stand-3}
\big(\upphi^{\bs u}\big)^{(\psi, \kappa)} = \psi^*\big[ (\upphi^{\bs u})^\kappa \big].
\end{align}
 The dressed fields $\upphi^{\bs u}$ thus transform  as \emph{standard} fields under the action of the full residual group \mbox{$\Diff(M)\ltimes \J$}.
Linearly, their $(\diff(M)\ltimes\text{Lie}\J)$-transformation
is then 
$\delta_{(X, \lambda')}\, \upphi^{\bs u} =   \mathfrak L_X \upphi^{\bs u} - \alpha(\lambda')\upphi$,
with $\lambda' \in $ Lie$\J$, which is exactly reminiscent of \eqref{right-action-Phi-inf}, as expected.

\medskip
\noindent   \underline{{\bf \textit{Proposition 2}}}: 
Suppose the $\K$-dressing field $\bs u$ has $\J$-transformation given by 
\begin{align}
\label{Res-1st-kind-cocyclic-0}
\bs u^\kappa = \kappa\- \bs u\,  C(\kappa),
\quad \text{ for }\quad
\kappa \in \J,
\end{align}
where $C: \J \rarrow C^\infty(M,G)$, with $G\supseteq H$, is a 1-cocycle for $\J$ satisfying the defining property
\enlargethispage{.5\baselineskip}
\begin{align}
 \label{1-cocycle-general-def-gauge}
 C(\kappa\kappa')
 =C(\kappa) \, C^\kappa(\kappa'),
\end{align}
with $C^\kappa(\kappa')$ indicating the action of $\J$ on $C$. 
This action is what distinguishes 1-cocycles from  group morphisms, and justifies their alternative name: \emph{crossed homomorphisms}.
When a 1-cocycle is $\upphi$-dependent, it may be written as $C : \J \rarrow C^\infty(\Phi; G)$, or as
$ C: \Phi \times \J \rarrow G$, so that
$C(\kappa)=C(\upphi; \kappa)$, and the $\J$-action is $C^\kappa(\kappa')=C(\upphi^{\kappa}; \kappa')$.
From~\eqref{Res-1st-kind-cocyclic-0}
follows that the $\K$-invariant dressed fields $\upphi^{\bs u}$ are \emph{cocyclic} $\J$-gauge fields, $\upphi^{\bs u}\in \Phi^c$, i.e.\ transform as
\begin{align}
\label{Res-1st-kind-cocyclic-1}
(\upphi^{\bs u})^\kappa 
=
{\sf a}\big(C(\kappa)\-\big)\, \upphi^{\bs u},
\end{align}
where we have assumed that the action ${\sf a}$ of $\H$ extends to an action of $C^\infty(M,G)$. 
This, similarly to Proposition 1, is easily checked: 
$(\upphi^{\bs u})^\kappa 
\defeq\big({\sf a}(\bs u\-)\upphi \big)^\kappa 
={\sf a}\big( C(\kappa)\-\bs u\- \kappa \big)\, {\sf a}(\kappa\-)\upphi
={\sf a}\big(C(\kappa)\-\bs u\-\big)) \upphi
\rdefeq{\sf a}\big(C(\kappa)\-\big)\, \upphi^{\bs u}$.
As special cases of \eqref{Res-1st-kind-cocyclic-1}, for a dressed gauge potential, its dressed curvature, and a dressed matter field, one has 
\begin{align}
\label{Res-1st-kind-cocyclic-2}
(A^{\bs u})^\kappa = C(\kappa)\- A^{\bs u} C(\kappa) + C(\kappa)\- dC(\kappa), 
\quad 
(F^{\bs u})^\kappa = C(\kappa)\- F^{\bs u} C(\kappa),
\quad\text{and} \quad
(\vphi^{\bs u})^\kappa =  \rho\big(C(\kappa)\big)\- \vphi^{\bs u}.
\end{align}
This shows $A^{\bs u}$ to be a \emph{cocyclic} gauge potential, inducing a cocyclic $\J$-covariant derivative $D^{\bs u} \vphi^{\bs u} =d\vphi^{\bs u} +\rho(A^{\bs u})_*\, \vphi^{\bs u}$.

The cocyclic property \eqref{1-cocycle-general-def-gauge} ensures that the $\J$-action \eqref{Res-1st-kind-cocyclic-1} is a right action, i.e.\ 
$\big((\upphi^{\bs u})^\kappa\big)^{\kappa'}=
(\upphi^{\bs u})^{\kappa\kappa'}$. 
Let us check it: 
First, from \eqref{1-cocycle-general-def-gauge} follows the  inversion relation  $C(\kappa)\- = C^\kappa(\kappa\-)$. 
In computing $\big((\upphi^{\bs u})^\kappa \big)^{\kappa'}
=
\big[{\sf a}\big(C(\kappa)\-\big)\, \upphi^{\bs u}\big]^{\kappa'}$ we need $C(\kappa)^{\kappa'}$ which is the action of $\J$ on both $C$ and its variable. 
Given the defining transformation rule of a gauge group element $\kappa^{\kappa'}={\kappa'}\- \kappa \, \kappa'$, and using \eqref{1-cocycle-general-def-gauge} as well as the inversion  relation, this is
\begin{align}
\label{lemma1}
C(\kappa)^{\kappa'}
\defeq C^{\kappa'}\!(\kappa^{\kappa'})
= C^{\kappa'}\!({\kappa'}\- \kappa \, \kappa')
=C^{\kappa'}\!({\kappa'}\-) \,C^{\kappa'{\kappa'}\-}\!(\kappa\kappa')
= C(\kappa')\- \,C(\kappa \kappa').
\end{align}
Then it follows easily that 
$\big((\upphi^{\bs u})^\kappa \big)^{\kappa'}
=
{\sf a}\big(C(\kappa\kappa')\-C(\kappa')\big)\  
{\sf a}\big( C(\kappa')\- \big)\,\upphi^{\bs u}
=
{\sf a}\big( C(\kappa\kappa')\- \big)\,\upphi^{\bs u}
\rdefeq 
\big(\upphi^{\bs u}\big)^{\kappa\kappa'}
$.
This shows that \eqref{1-cocycle-general-def-gauge} is the most general property compatible with the right action of a gauge group ($\J$) on field space ($\Phi^c$). 
Cocyclic~gauge fields are then the most natural generalization of standard gauge fields whose gauge transformations are based on representations: they appear naturally in conformal Cartan geometry, conformal tractor calculus, and twistor theory.  Cocyclic geometry of the field space $\Phi$ (of standard gauge fields $\upphi$) underpins the phenomenon of $(\Diff(M) \ltimes \H)$-anomalies in (effective) quantum (gR)GFT.
See, e.g., \cite{Francois2019_II, Francois2021} and  \cite{JTF-Ravera2024gRGFT}.

Linearly, the Lie$\J$-transformation of the dressed field $\upphi^{\bs u}$
is then 
\begin{align}
\label{Res-1st-kind-stand-4-inf}
\delta_{ \lambda}\, \upphi^{\bs u} =   - \alpha\big(a(\lambda)\big)\,\upphi^{\bs u},
\quad \text{for } \ \lambda \in \text{Lie}\J,
\end{align}
with $a : \text{Lie}\J \rarrow C^\infty(\Phi; \LieG)$, or 
$ a: \Phi \times \text{Lie}\J \rarrow \LieG$, is a non-Abelian Lie$\J$-1-cocycle   satisfying the defining property
\begin{align}
 \label{1-cocycle-general-def-gauge-Lie}
 -a\big( [\lambda, \lambda']\big)
 =
 \delta_\lambda a(\lambda') - \delta_{\lambda'} a(\lambda) + \big[a(\lambda), a(\lambda') \big]. 
\end{align}
This property ensures that $[\delta_\lambda, \delta_{\lambda'}]=-\delta_{[\lambda, \lambda']}$ on $\upphi^{\bs u}$. 
Observe that, for $G$ and $\LieG$ Abelian, this is an exact analogue of the `Wess-Zumino consistency condition' for $\J$-anomalies.

If furthermore $\bs u^\psi =\psi^*\bs u$, and the cocycle satisfies $C(\kappa)^\psi =\psi^*C(\kappa)$, then $\bs u^{(\psi, \kappa)} = \psi^*\big(\kappa\- \bs u C(\kappa)\big)$, 
so that  dressed fields $\upphi^{(\bs\ups, \bs u)}$ transform under the full residual group 
$\Diff(M) \ltimes\J$ as
\begin{equation}
\label{Res-1st-kind-cocyclic-3}
\begin{aligned}
\big(\upphi^{\bs u}\big)^{(\psi, \kappa)} 
&= \psi^*\big[ (\upphi^{\bs u})^\kappa \big]
= \psi^*\big[{\sf a}\big(C(\kappa)\-\big)\, \upphi^{\bs u}\big],  \\[1mm]
\text{linearly } \quad 
\delta_{(X, \lambda')}\, \upphi^{\bs u}
&=  \mathfrak L_X \upphi^{\bs u} - \alpha\big(a(\lambda') \big)\upphi^{\bs u} .
\end{aligned}
\end{equation}
This means that, though they are $\J$-cocyclic field, they remain standard fields under $\Diff(M)$. 
As shown in the next proposition,
cocyclic transformations under $\Diff(M)$ can also manifest explicitly.

\medskip
\noindent   \underline{{\bf\textit{Proposition 3}}}: 
Suppose a dressing field $\bs u$ (for either $\K$ or $\H$) has $\Diff(M)$-transformation given by 
\begin{align}
\label{Res-1st-kind-cocyclic-diff-0}
\bs u^\psi = \psi^* \bs u\,  C(\psi),
\quad \text{ for }\quad
\psi \in \Diff(M),
\end{align}
where $ C: \Diff(M) \rarrow C^\infty(\Phi; G)$, or 
$ C: \Phi \times \Diff(M) \rarrow G\,(\supseteq H)$, is a $\Diff(M)$-1-cocycle with  defining property
\begin{align}
 \label{1-cocycle-general-def-diff}
 C(\psi \circ \psi')
 =
  [\psi'^*C(\psi)]\,C(\psi').
\end{align}
Then the ($\K$- or $\H$-invariant) dressed fields $\upphi^{\bs u}$ are $\Diff(M)$-\emph{cocyclic} fields  transforming as
\begin{align}
\label{Res-1st-kind-cocyclic-diff-1}
(\upphi^{\bs u})^\psi 
=
{\sf a}\big(C(\psi)\-\big)\  [\psi^*\upphi^{\bs u}],
\end{align}
assuming again that the action ${\sf a}$ of $\H$ extends to an action of $C^\infty(M,G)$. 
As for Propositions 1 and 2, we check: 
$(\upphi^{\bs u})^\psi 
\defeq 
\big({\sf a}(\bs u\-)\upphi \big)^\psi 
= {\sf a}\big((\bs u^\psi)\-\big)\upphi^\psi 
= {\sf a}\big( C(\psi)\-\bs \psi^*(u\-) \big)\, \psi^*\upphi
={\sf a}\big(C(\psi)\-\big) \,\psi^* \big[\big({\sf a}(\bs u\-)\big) \upphi \big]
\rdefeq{\sf a}\big(C(\psi)\-\big)\, [\psi^*\upphi^{\bs u}]$.
Considering a special case of \eqref{Res-1st-kind-cocyclic-diff-1}, for a dressed gauge potential, its dressed curvature, and a dressed matter field:
\begin{align}
\label{Res-1st-kind-cocyclic-diff-2}
\hspace{-2mm}
(A^{\bs u})^\psi = C(\psi)\- [\psi^*A^{\bs u}] C(\psi) + C(\psi)\- dC(\psi), 
\quad 
(F^{\bs u})^\psi = C(\psi)\- [\psi^*F^{\bs u}] C(\psi),
\ \text{ and } \
(\vphi^{\bs u})^\psi =  \rho\big(C(\psi)\big)\- [\psi^*\vphi^{\bs u}].
\end{align}
This shows $A^{\bs u}$ is a $\Diff(M)$-\emph{cocyclic} potential inducing a cocyclic $\Diff(M)$-covariant derivative $D^{\bs u}  =d\  +\rho(A^{\bs u})_*$. 
\clearpage

The cocyclic property \eqref{1-cocycle-general-def-diff} ensures that the $\Diff(M)$-action \eqref{Res-1st-kind-cocyclic-diff-1} is a right action, that is 
$\big((\upphi^{\bs u})^\psi\big)^{\psi'}=
(\upphi^{\bs u})^{\psi\circ \psi'}$. 
This can be verified by direct computation, 
\begin{align}
\big((\upphi^{\bs u})^\psi \big)^{\psi'}
&=
{\sf a}\big(C(\psi')\- \big)\, {\psi'}^* \big[(\upphi^{\bs u})^\psi\big]
=   
{\sf a}\big(C(\psi')\- \big)\, {\psi'}^*  {\sf a}\big( C(\psi)\- \big)\, {\psi'}^*\psi^* \upphi^{\bs u} 
= {\sf a}\left(  \big( [{\psi'}^*C(\psi)]\, C(\psi')\big)\-\right)\, (\psi \circ \psi')^* \upphi^{\bs u} \notag\\
&= {\sf a}\big( C(\psi \circ \psi')\-\big)\, (\psi \circ \psi')^* \upphi^{\bs u}
 = (\upphi^{\bs u})^{\psi \circ \psi'}.
\end{align}
Alternatively, one may compute the same in the following way: 
\begin{align}
\big((\upphi^{\bs u})^\psi \big)^{\psi'} = {\sf a}\left( \big( C(\psi)^{\psi'}\big)\-\right)\  [\psi^*\upphi^{\bs u}]^{\psi'} = 
{\sf a}\left( \big( C(\psi)^{\psi'}\big)\-\right)\,
{\sf a}\big( C(\psi')\-\big)\,{\psi'}^* \psi^*\upphi^{\bs u}
={\sf a} \left( \big( C(\psi') \, C(\psi)^{\psi'} \big)\-   \right)\, (\psi\circ\psi')^*\upphi^{\bs u}, \notag
\end{align}
which implies the identity $C(\psi)^{\psi'} =  C(\psi')\-[{\psi'}^*C(\psi)]\, C(\psi') = C(\psi')\- C(\psi \circ \psi')$,
analogous to the identity \eqref{lemma1}. 

Linearly, the $\diff(M)$-transformation of $\upphi^{\bs u}$ is thus
\begin{align}
\label{Res-1st-kind-cocylic-diff-4}
\mathfrak{L}_X \upphi^{\bs u} 
=
\tfrac{d}{ds}(\upphi^{\bs u})^{\psi_s}|_{s=0}
=
 L_X \upphi^{\bs u} - \alpha\big(a(X)\big)\,\upphi^{\bs u},
\end{align}
where $a : \diff(M) \rarrow C^\infty(\Phi; \LieG)$, or 
$ a: \Phi \times  \diff(M)  \rarrow \LieG$, is a non-Abelian $\diff(M) $-1-cocycle    defined by the property
\begin{align}
 \label{1-cocycle-general-def-diff-Lie}
 -a\big( [X, X']_{\text{{\tiny $\diff$}}}\big)
 =
  a\big( [X, X']\big)
 =
  \mathfrak{L}_X a(X') 
 - \mathfrak{L}_{X'} a(X) 
 - \big[a(X), a(X') \big]. 
\end{align}
This property ensures that $[\mathfrak{L}_X, \mathfrak{L}_{X'}]
=
\mathfrak{L}_{[X, X']}$ on $\upphi^{\bs u}$. 
Remind  that the Lie bracket in $\diff(M)$ is the opposite of the vector fields' bracket, in $\Gamma(TM)$, i.e.\  $[X, X']_{\text{{\tiny $\diff$}}} = -[X, X']$.
Again, for $G$ and $\LieG$ Abelian, this is an exact analogue of the `Wess-Zumino consistency condition' for $\diff(M)$-anomalies.

The case of Proposition 3 may perhaps seem the most counterintuitive. 
Yet, it actually is the one with the most well-known representative, which we briefly review in Appendix \ref{Appendix A}: 
It can be read immediately, but it is possibly especially well appreciated in the context of sections \ref{Dressing in 1D projective Cartan geometry} and  \ref{Relation to the Bott-Thurston and Gelfand-Fuchs 2-cocycles}.  
\medskip

Propositions 1, 2, and 3 can be mixed, so that under the residual group of transformations $\Diff(M) \ltimes \J$ the dressed fields can be standard or cocyclic for both subgroups, or standard for one and cocyclic for the other.
Whichever is the case, one may next try to find another dressing field to reduce, partially or fully, the residual transformations of the first kind. 
We review this in the following section.

\subsubsection{Further symmetry reduction: cocyclic dressing fields}
\label{Further symmetry reduction: cocyclic dressing fields}

Further reduction of the  $\Diff(M) \ltimes \J$ residual transformation of  the dressed fields $\upphi^{\bs u}$ may be achieved if one identifies other dressing fields fit for the purpose. 
We can spell out their necessary properties. 

In the context of Proposition 1, a $\J$-dressing field $\bs u'$ would have to satisfy
\begin{align}
\label{2nd-J-dressing-standard}
   {\bs u'}^ \kappa = \kappa \- \bs u',
   \quad \text{ and } \quad
   {\bs u'}^\gamma =\bs u'.
\end{align}
The first relation is the defining property of a dressing field, the second is a compatibility condition that ensures that the $\K$-invariance obtained after the first dressing operation is not lost by a next one. 
By the defining property of the $\K$-dressing field $\bs u$ and its $\J$-transformation
\eqref{Res-1st-kind-stand-0}, 
one easily shows that the combination $\bs u \bs u'$ is an $\H$-dressing, since 
$(\bs u \bs u')^\gamma = \gamma\- \bs u \bs u'$ and $(\bs u \bs u')^\kappa = \kappa\-\bs u \bs u'$.
One then forms the $\H$-invariant dressed fields $\upphi^{\bs u \bs u'}=(\upphi^{\bs u})^{\bs u'} ={\sf a}({\bs u'}\-)\upphi^{\bs u}$. 
In particular;
\vspace{-3mm}
\begin{align}
\label{2nd-dressing-cocyclic-ex}
A^{\bs u\bs u'} = {\bs u'}\- A^{\bs u} \bs u' + {\bs u'}\- d\bs u', 
\quad 
F^{\bs u\bs u'} = {\bs u'}\- F^{\bs u} \bs u',
\quad\text{and} \quad
\vphi^{\bs u\bs u'} =  \rho(\bs u')\- \vphi^{\bs u}.
\end{align}

In the context of Proposition 2, assuming that $C^\gamma =C$ for $\gamma \in \K$, the  new dressing field $\bs u'$ above yields a \emph{cocyclic}~$\J$-\emph{dressing field} $C(\bs u')$ satisfying, using \eqref{1-cocycle-general-def-gauge} and the inversion relation, 
\begin{align}
\label{2nd-J-dressing-cocyclic-gauge}
C(\bs u')^\kappa 
=
C^\kappa\big( {\bs u'}^ \kappa \big)
=
C^\kappa\big( \kappa \- \bs u'\big)
=
C^\kappa(\kappa\-) \, C^{\kappa \kappa\-}(\bs u')
=C(\kappa)\-C(\bs u)
\quad \text{ and } \quad
C({\bs u'})^\gamma 
=
C^\gamma({\bs u'}^\gamma)
=
C(\bs u').
\end{align}
Again, the first relation is the defining property of a $\J$-cocyclic dressing field, while the second, depending crucially on the $\K$-invariance of the 1-cocycle $C$, is a compatibility condition ensuring that the $\K$-invariance gained via the first dressing operation is not lost after a second one. 
By the defining property of $\bs u$ and  its $\J$-transformation \eqref{Res-1st-kind-cocyclic-0}, together with the above properties of the cocyclic $C(\bs u')$, one easily shows that $\bs u\,C(\bs u')$ is an $\H$-dressing~field: 
$\big(\bs u \, C(\bs u') \big)^\gamma = \gamma\- \bs u \, C(\bs u')$ and $\big(\bs u \, C(\bs u') \big)^\kappa = \kappa\-\bs u \, C(\bs u')$.
One may then form  the $\H$-invariant dressed fields $\upphi^{\bs u \, C(\bs u')}=(\upphi^{\bs u})^{C(\bs u')}
= {\sf a}\big( C(\bs u') \-\big)\, \upphi^{\bs u}$, 
with, in particular,
\begin{align}
\label{2nd-dressing-cocyclic-ex2}
A^{\bs u\, C(\bs u')} = C(\bs u')\- A^{\bs u} C(\bs u') + C(\bs u')\- dC(\bs u'), 
\quad 
F^{\bs u\, C(\bs u')} = C(\bs u')\- F^{\bs u} C(\bs u'),
\quad\text{and} \quad
\vphi^{\bs u\, C(\bs u')} =  \rho\big(C(\bs u')\big)\- \vphi^{\bs u}.
\end{align}
Their invariance is indeed easily checked by inspection, from \eqref{Res-1st-kind-cocyclic-1} and \eqref{2nd-J-dressing-cocyclic-gauge}. 

Both sets of dressed fields $\upphi^{\bs u \bs u'}$ and $\upphi^{\bs u \, C(\bs u')}$ support residual $\Diff(M)$-transformation.
If $(\bs u')^\psi= \psi^* \bs u'$ and $C(\bs u')^\psi= \psi^* C(\bs u')$, then 
$(\upphi^{\bs u \bs u'})^\psi = \psi^*\upphi^{\bs u \bs u'}$ and $\big( \upphi^{\bs u \, C(\bs u')} \big)^\psi = \psi^* \big[\upphi^{\bs u C(\bs u')}\big]$.

In the context of Proposition 3, assuming $C^\gamma =C$ for $\gamma \in \K$ (or $\H$), since by  \eqref{dressing-field-def} a $\Diff(M)$-dressing field  is s.t.\ 
\begin{align}
 \label{2nd-dressing-diff}   
 \bs \ups^\psi = \psi\- \circ \bs \ups, 
 \quad \text{ and } \quad 
 \bs\ups^\gamma = \bs \ups,
\end{align}
it will induce a \emph{cocyclic} $\Diff(M)$-\emph{dressing field} $C(\bs\ups): N \rarrow G$ which, using \eqref{1-cocycle-general-def-diff} and the ensuing inversion relation $C(\psi)\- =\psi^*C(\psi\-)$, satisfies
\begin{equation}
\label{2nd-J-dressing-cocyclic-diff}
\begin{aligned}
C(\bs\ups)^\psi
\defeq&\,
C(\bs\ups^\psi)
=
C(\psi\- \circ \bs\ups)
=
\bs\ups^* C(\psi\-)\, C(\bs \ups)
=
\bs\ups^* \psi^{-1*}C(\psi)\-C(\bs\ups)  &\quad \text{ and } \quad 
C(\bs\ups)^\gamma &= C(\bs\ups). \quad
\\
=&\, [(\bs\ups^\psi)^*C(\psi)\-]\,C(\bs\ups),
\end{aligned}
\end{equation}
The first relation defines a cocyclic $\Diff(M)$-dressing field, the second ensures the $\H$- (or $\K$-) invariance of $\upphi^{\bs u}$ is preserved. 
One may then form the $\Diff(M)$-invariant dressed fields (notice how these differ from \eqref{Dressing-map})
\begin{align}
 \label{Diff-inv-dressed-fields}
 \upphi^{(\bs \ups, \bs u)}
 \defeq
 (\upphi^{\bs u})^{\bs \ups}
 \defeq
 {\sf a} \big( C(\bs\ups)\-\big)\, [\bs\ups^* \upphi^{\bs u}].
\end{align}
Their invariance under $\Diff(M)$ is easily verified: by \eqref{Res-1st-kind-cocyclic-diff-1} and the dressing properties \eqref{2nd-dressing-diff}-\eqref{2nd-J-dressing-cocyclic-diff}, we find
\begin{align}
\big( \upphi^{(\bs \ups, \bs u)} \big)^\psi
 =
 {\sf a}\left( \big(C(\bs\ups)^\psi \big)\- \right)\, \left[(\ups^\psi)^* (\upphi^{\bs u})^\psi \right]
 &=
  {\sf a} \left( C(\bs\ups)\- \big[(\ups^\psi)^* C(\psi) \big] \right)\ 
  \left[ (\bs\ups^\psi)^* 
  \left({\sf a}\big(C(\psi)\-\big)\  [\psi^*\upphi^{\bs u}] \right) \right] \notag\\[1mm]
 &=  {\sf a} \big( C(\bs\ups)\- \big)\,\big[ 
 (\bs\ups^\psi)^* \psi^* \upphi^{\bs u} \big]
 =
 {\sf a} \big( C(\bs\ups)\- \big)\, \big[ \bs\ups^* \upphi^{\bs u}\big] 
 \rdefeq 
 \upphi^{(\bs \ups, \bs u)}.
\end{align}
As discussed earlier, this invariance under $\Diff(M)$ can be understood from the fact that these fields are no more fields on $M$, but on (regions of) the physical manifold of spatiotemporal events $M^{\bs\ups}=$ Im$\bs\ups\-=N$. 
In particular, 
\begin{align}
\label{2nd-dressing-cocyclic-diff-ex}
 A^{(\bs\ups, \bs u )}= C(\bs \ups)\- [ \bs\ups^* A^{\bs u}]\, C(\bs \ups) + C(\bs \ups)\- dC(\bs \ups), 
\quad 
F^{(\bs\ups, \bs u )}
=
C(\bs \ups)\-  [ \bs\ups^* F^{\bs u}]\, C(\bs \ups), 
\quad 
\vphi^{(\bs\ups, \bs u )}
=
\rho\big(C(\bs \ups)\big)\-  [ \bs\ups^* \vphi^{\bs u}].
\end{align}
Sections \ref{Cocyclic dressing for Diff(M)} and \ref{Cocyclic dressed projective tractor fields as 1D twistors} will  illustrate  this.
Observe that, here again, comparing \eqref{Diff-inv-dressed-fields} with \eqref{Res-1st-kind-cocyclic-diff-1}, one sees the DFM rule of thumb in application: First compute the local transformations of the fields, then replace the group transformation element by the adequate dressing field.

\subsubsection{Transformations of the second kind and  physical frame covariance}
\label{Transformations of the second kind and  physical frame covariance} 

This topic is not core to the present work, we shall then only say a brief word on it, for the sake of completeness. 
The DFM framework accounts for possible non-uniqueness in the choice (construction) of a dressing field, even when (or especially when) the latter allows a full symmetry reduction, as in \eqref{Dressing-map} of section \ref{Dressing map and relational variables}, or as in \ref{Further symmetry reduction: cocyclic dressing fields}: 
the resulting transformations of the dressed fields are called `transformations of the second kind', distinguishing them from residual transformations of the first kind resulting from partial reduction, as in section \ref{Partial symmetry reduction and residual transformations of the first kind: cocyclic fields}. 
Two  cases arise.

One does when the constructive procedure to build  the dressing fields from the bare fields $\upphi$ depends on some choice made among a continuous spectrum of possibilities: the (sub)group of such transformations of the second kind is $\upphi$-independent (generically), and is noted $\b{ \mathfrak{G}}_{[\emptyset]}$. 
Then,  \emph{a priori}, two possible dressing fields are related as $(\bs \ups', \bs u')  = \big( \bs\ups \circ \upvarphi, \bs u \, \upzeta\big)$, where $\vphi \in \Diff(N)$,
and $\upzeta: M \rarrow {\sf G} \supseteq H$ is s.t.\ $\upzeta^\gamma =\upzeta$ for $\gamma \in \H$. 
The latter maps form a group $\G$ under pointwise product. 
Using a semi-direct action, analogue to the product in $\Diff(M)\ltimes \H$ (above \eqref{right-action-Phi}), this is written as
$(\bs \ups', \bs u') = (\bs\ups, \bs u) \cdot (\upvarphi, \b\upzeta)$, with $\b\upzeta = \bs\ups^*\upzeta: N \rarrow {\sf G} \in \b\G$.
We have then generically $\b{ \mathfrak{G}}_{[\emptyset]} = \Diff(N) \ltimes \b\G$. 
As argued in \cite{Berghofer-et-al2026}, $\b{ \mathfrak{G}}_{[\emptyset]}$, when it arises, encodes incompressible ambiguities of the mathematical formalism, but does not reflect any  physical aspect specific to the dressed formulation -- none that were not already existing in the bare formulation: for example, it may reflect coordinate choices, or the set of homogeneous solutions to a functional equation used to define the dressing fields, etc.\  
See \cite{Berghofer-et-al2026} for a set of such examples, as well as section \ref{Well-definiteness} below.

The other case arises when there are genuinely distinct d.o.f.\ within the collection of fields $\upphi$ that are equally fit to  serve as dressing field: the (sub)group of such transformations of the second kind is \emph{by definition} $\upphi$-dependent, and  noted $\b{ \mathfrak{G}}_{[\upphi]}$.
Indeed, suppose $(\bs \ups, \bs u)[\upphi_1]$ depends on a set of fields or d.o.f.\ $\upphi_1 \subset \upphi$, while the other $(\bs \ups', \bs u')[\upphi_2]$ depends on $\upphi_2 \subset \upphi$ --  
  it is not necessary that $\{\upphi_1, \upphi_2\}=\upphi$, there are \emph{a priori}  other d.o.f.\ so that $\upphi=\{ \upphi', \upphi_1, \upphi_2\}$. 
Then the dressing fields are related, similarly as above, by
$(\bs \ups', \bs u')  = (\bs\ups, \bs u) \cdot (\bs\upvarphi, \b{\bs\upzeta})$, where \emph{by definition} 
$ (\bs\upvarphi, \b{\bs\upzeta})[\upphi]   \defeq (\bs\ups, \bs u)\-  \cdot (\bs \ups', \bs u')\ \in \b{ \mathfrak{G}}_{[\upphi]}$.
The group $\b{ \mathfrak{G}}_{[\upphi]}$ is thus naturally interpreted as representing \emph{changes of physical frames}, and thus implements \emph{physical frame covariance} of the dressed formulation: 
The dressed field $\upphi^{(\bs\ups, \bs u)}$ represents the relational structure among physical d.o.f.\ as `coordinatized' by (as seen from the perspective of) the d.o.f.\ of $\upphi_1$, while $\upphi^{(\bs\ups', \bs u')}$ represents this same physical relational structure\  `coordinatized', or seen, by $\upphi_2$. 
The~element $(\bs\upvarphi, \b{\bs\upzeta}) \in \b{ \mathfrak{G}}_{[\upphi]}$ relates these two invariant relational perspectives, acting on $\upphi^{(\bs\ups, \bs u)}$ to yield $\upphi^{(\bs\ups', \bs u')}$.
In~particular, $\bs\upvarphi: N'=$ Im${\bs\ups'}\- \rarrow N=$ Im$\bs\ups\-$, i.e.\ $\bs\upvarphi \in \Diff(N', N)$,
meaning that $\bs\upvarphi$ maps, relates, the level sets of the spatiotemporal d.o.f.\ of the fields $\upphi_1$ and $\upphi_2$ entering $\bs\ups$ and $\bs \ups'$: it
literally exchanges the physical spatiotemporal frame of reference provided by $\upphi_1$ and $\upphi_2$. 
The same logic applies for $\b{\bs\upzeta}/\bs\upzeta$ that relates the internal d.o.f.\ of the fields $\upphi_1$ and $\upphi_2$ entering $\bs u$ and $\bs u'$, thus exchanging the physical internal reference frames provided by each.

For further discussions, and details, see \cite{JTF-Ravera2024gRGFT} and section 5.4 of \cite{Berghofer-et-al2026}. 
See also \cite{JTF-Ravera2025-AdP} for an application to non-relativistic quantum mechanics.  
An interesting case is to be found in 
 the DFM treatment of non-relativistic particle mechanics \cite{JTF-Ravera-MFS2026}, seen as a 1-dimensional field theory, where  the dressing field is a `clock field' and  $\b{ \mathfrak{G}}_{[\upphi]}$ is thus the group of clock changes. 
Interestingly, the `Mechanical Field Theory' is covariant under a subgroup  $ \G_c \subset \b{ \mathfrak{G}}_{[\upphi]}$ which defines the network of `good clocks' as a subset of the set of all possible clock fields. 
The end of section \ref{Cocyclic dressing for Diff(M)} gives another 1-dimensional illustration, though again it is not our main concern in this paper.
We now turn to another key notion of the DFM-based formulation.

\subsubsection{Dressed BRST algebra and dressed ghosts: the DFM as a ghost-buster}
\label{Dressed BRST framework and dressed ghosts}

Given that the initial  fields $\upphi$ satisfy the 
`bare' BRST algebra \eqref{BRST-bare} reproducing their infinitesimal transformations under $\mathfrak{G}=\Diff(M)\ltimes \H$, with Grassmann odd ghost fields $(\xi, v)$  standing for elements of Lie$\mathfrak{G}=\diff(M) \ltimes \text{Lie}\H$, dressed fields $\upphi^{(\bs \ups, \bs u)}$ \eqref{Dressing-map} satisfy a `dressed' BRST algebra reproducing their infinitesimal residual transformations of the first kind under the group $\mathfrak{J} \subset \mathfrak{G}$ whose Lie algebra elements are encoded by \emph{dressed ghosts fields}:
\begin{equation}
\label{dressed-BRST-alg}
\begin{aligned}
s\upphi^{(\bs \ups, \bs u)} 
&=
s_{\text{\tiny{$\diff$}}} \upphi^{(\bs \ups, \bs u)}\, +\,   s_{\text{\tiny{int}}}\upphi^{(\bs \ups, \bs u)} \\[-1mm]
&=
\mathfrak{L}_{\xi^{\bs \ups}}\, \upphi^{(\bs \ups, \bs u)} \ +\,  (-)^{deg\left(\upphi^{(\bs \ups, \bs u)}\right)} \, \alpha\big(v^{(\bs \ups, \bs u)} \big)\,\upphi^{(\bs \ups, \bs u)},\\[2mm]
  s\big(\xi^{\bs \ups}, v^{(\bs \ups, \bs u)}\big)
&= -\tfrac{1}{2}
\left[\,\big(\xi^{\bs \ups}, v^{(\bs \ups, \bs u)}\big)\,,\ \big(\xi^{\bs \ups}, v^{(\bs \ups, \bs u)}\big) \,\right]
=
\left( -\tfrac{1}{2} \big[\xi^{\bs \ups}, \xi^{\bs \ups}\big]_\diff \,,\ \, 
\mathfrak{L}_{\xi^{\bs \ups}} \,v^{(\bs \ups, \bs u)}  - \tfrac{1}{2}\big[v^{(\bs \ups, \bs u)}, v^{(\bs \ups, \bs u)} \big]  \,\right) \\[-.5mm]
 & \qquad \qquad \ \hookrightarrow \ \ \ 
 =
\big(s \xi^{\bs \ups, } , s v^{(\bs \ups, \bs u)} \big)
 =
\left(\,  s_{\text{\tiny{$\diff$}}} \,\xi^{\bs \ups}\, , \  s_{\text{\tiny{$\diff$}}}  v^{(\bs \ups, \bs u)} +  s_{\text{\tiny{int}}} v^{(\bs \ups, \bs u)}\, \right),
\end{aligned}
\end{equation}
where all brackets are taken in the adequate Lie algebras, and where the dressed ghosts are defined by
\begin{align}
 \label{Dressed-ghost}  
 \big( \, 
 \xi^{\bs \ups}, v^{(\bs \ups, \bs u)}\,
 \big)
 \defeq&\
\left( \,
\bs\upsilon\-_* \xi \circ \bs  \upsilon + \bs\upsilon\-_* s_{\text{\tiny{$\diff$}}} \bs\upsilon\, , \ \,
\upsilon^*(\bs u \- v \bs u + \bs u \- s_{\text{\tiny{int}}} \bs u)\,
\right).
\end{align}
This definition of the dressed ghost requires the object $s_{\text{\tiny{$\diff$}}} \bs\ups$; it can be derived heuristically, but let us mention that it is related to the notion of generalized Lie derivative of a map $f: N \rarrow M$ along vectors $Y \in \Gamma(TN)$ and $X \in \Gamma(TM)$: $\mathfrak{L}_{(Y, X)}f \defeq f_* Y - X \circ f$, which is a map $N \rarrow TM$. By definition,   $\mathfrak{L}_{(Y, X)}=0$ exactly when $X$~and~$Y$~are~$\psi$-related.
We~have then that in \eqref{Dressed-ghost} the dressed $\diff$-ghost is equivalently characterized via   $s_{\text{\tiny{$\diff$}}} \bs\upsilon = \mathfrak{L}_{(\xi^{\bs\ups}, \xi)} \bs\ups$, and $s_{\text{\tiny{$\diff$}}} \bs\ups \neq 0$ in general means that $\xi^{\bs\ups}$ and $\xi$ are not $\bs\ups$-related. 
A more complete mathematical presentation of the dressed BRST algebra and ghosts is given in a forthcoming work \cite{JTF-Ravera2026-RQcompanion}, which we shall allude to again in section  \ref{Conclusion}. 
Now, it is essential to realize that expressing $s_{\text{\tiny{$\diff$}}} \bs\upsilon$  as a generalized Lie derivative, though conceptually and mathematically enlightening,  does not allow to determine $\xi^{\bs \ups}$, which is the \emph{output} of a computation that assumes $s_{\text{\tiny{$\diff$}}} \bs\ups$ can be independently determined. 
Likewise for $s_{\text{\tiny{int}}} \bs u$. 
Both indeed are known, at least partially: the part that is the BRST version of the defining transformation property of dressing fields. 

Suppose indeed we have  full $\mathfrak{G}$-dressing fields given by \eqref{dressing-field-def}; their defining BRST property is 
\begin{align}
\label{Def-BRST-prop-tot-dressing}
s\big(\bs \ups, \bs u  \big)
=
\big( s_{\text{\tiny{$\diff$}}} \bs\ups \,,\ 
s_{\text{\tiny{$\diff$}}} \bs u + s_{\text{\tiny{int}}} \bs u 
\big)
=
\big( 
-\xi \circ \bs \ups\,,\ \mathfrak{L}_\xi \bs u \ -v \bs u 
\big),
\end{align}
where we have  $\mathfrak{L}_\xi \bs u= L_\xi \bs u =\iota_\xi d\bs u= \bs\xi\!\cdot\!\d \bs u$ since \eqref{Dressing-map} assumes $\bs u$  to transform as 0-form under $\Diff(M)$, by $\bs u^\psi=\psi^* \bs u$.

\noindent This~correctly reproduces the dressing fields' $\big(\diff(M)\,\ltimes$ Lie$\H\big)$-transformations, below \eqref{dressing-field-def}. 
Using \eqref{Def-BRST-prop-tot-dressing} into \eqref{Dressed-ghost}, 
we~have that the dressed ghosts vanish identically, and the dressed BRST algebra trivializes:
\begin{align}
\label{Trivial-BRST-alg}
  \big( \, 
 \xi^{\bs \ups}, v^{(\bs \ups, \bs u)}\,
 \big)\equiv 0 
 \qquad \Rightarrow \qquad
 s\upphi^{(\bs \ups, \bs u)} 
\equiv 0, 
\quad \text{and}\quad 
s\big(\xi^{\bs \ups}, v^{(\bs \ups, \bs u)}\big) \equiv 0. 
\end{align}
Which means that, as expected, the dressed fields are $s$-closed, $\upphi^{(\bs \ups, \bs u)} \in Z^0(s)$, and since furthermore they are manifestly not $s$-exact, $\upphi^{(\bs \ups, \bs u)} \notin B^0(s)$, they belong to the BRST cohomology, $\upphi^{(\bs \ups, \bs u)} \in H^0(s)\defeq Z^0(s)/B^0(s)$.
The~vanishing of the ghosts reflects the $\mathfrak{G}$-invariance of the dressed fields given by the dressing map \eqref{Dressing-map}; 
the DFM thus automatically implements a `\emph{ghost-busting mechanism}' (DFM $\Rightarrow$  \ghostbuster). 

Before considering  more subtle illustrations of the dressed BRST algebra, let us observe the following fact:
At a purely formal level, 
given the bare BRST algebra \eqref{BRST-bare}  and a rule to form composite fields $\bs\ups^{(\ups,  u)}\defeq \ups^*(\upphi^{u})$, and remaining agnostic as to wether  $(\ups,  u)$ are dressing fields or elements of $\mathfrak G$ (or Gau$\Phi$), these composites satisfy the new BRST algebra \eqref{dressed-BRST-alg} with `composite ghosts' given by \eqref{Dressed-ghost}.
Assume that $(\ups,  u)=(\psi, \gamma) \in \mathfrak{G}$; 
then their BRST transformations are 
$s(\psi, \gamma) 
=
\big(\,
s_{\text{\tiny{$\diff$}}} \psi \, , \ s_{\text{\tiny{$\diff$}}} \gamma 
+
s_{\text{\tiny{int}}} \gamma\, \big)
=
\big( \,\mathfrak L_{(\xi, \xi)} \psi\, ,\ 
\mathfrak L_\xi \gamma + [\gamma, v]\,\big)
=
\big( \,\psi_* \xi -\xi \circ \psi \, ,\ 
\mathfrak L_\xi \gamma + [\gamma, v]\,\big)
$. 
Using this in \eqref{Dressed-ghost}, one finds that 
$\big( \, 
 \xi^{\psi}, v^{(\psi, \gamma)}\,
 \big) = \big( \xi, \psi^*v  \big)$,
 which are indeed the correct ghosts reproducing the infinitesimal Lie$\mathfrak{G}$-transformations of the $\mathfrak{G}$-transformed fields $\upphi^{(\psi,  \gamma)}\defeq \psi^*(\upphi^{\gamma})$. 
 This shows that the results \eqref{dressed-BRST-alg}-\eqref{Dressed-ghost} are correct, and apply equally well to  dressed fields \eqref{Dressing-map} (as initially intended) and to $\mathfrak{G}$-transformed fields.

\medskip
We now consider what are the dressed BRST algebra and ghosts for Propositions 1, 2, and 3 of section~\ref{Partial symmetry reduction and residual transformations of the first kind: cocyclic fields}.
The common hypothesis to Propositions 1 and 2 is that $\K \triangleleft \H$, and  $\H=\J \ltimes \K$, so the gauge BRST operator and ghost split as 
$s_{\text{\tiny{int}}} = s_{\text{\tiny{$\J$}}} + s_{\text{\tiny{$\K$}}}$
and 
$v = v_{\text{\tiny{$\J$}}} + v_{\text{\tiny{$\K$}}}$.  
The identity satisfied by the ghosts is then
\begin{align}
 \label{Semi-direct-ghost-id}
 s_{\text{\tiny{int}}} v 
 =
 \tfrac{1}{2}[v, v]_{\text{\tiny{Lie$\H$}}} 
 \quad \Rightarrow \quad 
\big(  
s_{\text{\tiny{$\J$}}}  v_{\text{\tiny{$\J$}}}\, ,\ 
s_{\text{\tiny{$\J$}}}  v_{\text{\tiny{$\K$}}} + s_{\text{\tiny{$\K$}}}  v_{\text{\tiny{$\K$}}}
\big)
 =
 \big( 
 -\tfrac{1}{2}[v_{\text{\tiny{$\J$}}}\,, \nu _{\text{\tiny{$\J$}}}]_{\text{\tiny{Lie$\J$}}} \ , \ 
 -[v_{\text{\tiny{$\J$}}}\,, v_{\text{\tiny{$\K$}}}]_{\text{\tiny{Lie$\H$}}} 
 -\tfrac{1}{2}[v_{\text{\tiny{$\K$}}}\,, \ v_{\text{\tiny{$\K$}}}]_{\text{\tiny{Lie$\K$}}} 
 \big),
\end{align}
which just reflects the semi-direct structure of the Lie algebra Lie$\H$. 
The bare fields $\upphi$ satisfy the bare BRST algebra \eqref{BRST-bare} with full ghost field
 $(\,\xi, v_{\text{\tiny{$\J$}}}\! + v_{\text{\tiny{$\K$}}})$ and where \eqref{Semi-direct-ghost-id} holds.
Propositions 1-2 do not consider the presence of $\Diff(M)$-dressing fields  $\bs\ups$, 
 so, as  special case of \eqref{dressed-BRST-alg}-\eqref{Dressed-ghost},
 the dressed $\upphi^{\bs u}$  satisfy the dressed BRST algebra,
\begin{equation}
\label{dressed-BRST-alg-P1-2}
\begin{aligned}
s\upphi^{\bs u} 
&=
s_{\text{\tiny{$\diff$}}} \upphi^{\bs u}\, +\,   s_{\text{\tiny{int}}}\upphi^{\bs u} 
&\ 
s\big(\xi, v^{\bs u}\big)
= -\tfrac{1}{2}
\left[\,\big(\xi, v^{\bs u}\big)\,,\ \big(\xi, v^{\bs u}\big) \,\right]
&=
\left( -\tfrac{1}{2} \big[\xi, \xi\big]_\diff \,,\ \, 
\mathfrak{L}_{\xi} \,v^{\bs u}  - \tfrac{1}{2}\big[v^{\bs u}, v^{\bs u} \big]  \,\right) \quad\\[-.5mm]
&=
\mathfrak{L}_{\xi}\, \upphi^{\bs u} \ +\,  (-)^{deg\left(\upphi^{\bs u}\right)} \, \alpha\big(v^{\bs u} \big)\,\upphi^{\bs u},
 &\   \hookrightarrow \ \ 
 =
\big(s \xi , s v^{\bs u} \big)
& =
\left(\,  s_{\text{\tiny{$\diff$}}} \,\xi\, , \  s_{\text{\tiny{$\diff$}}}  v^{\bs u} +  s_{\text{\tiny{int}}} v^{\bs u}\, \right),
\end{aligned}
\end{equation}
with  dressed ghost fields
\vspace{-2mm}
\begin{align}
\label{dressed-ghost-P1-2}
\big(\xi, v^{\bs u} \big) = (\xi\,,\ \bs u \- v \bs u + \bs u \- s_{\text{\tiny{int}}} \bs u).
\end{align}

\medskip
\noindent  \underline{{\bf \textit{Proposition 1.b}}}: 
In the context of Proposition 1, the  $\K$-dressing field $\bs u$ has BRST transformations
\vspace{-2mm}
\begin{align}
 \label{BRST-res-1s-kind-dressing-standard} s\bs u 
 =
 s_{\text{\tiny{$\diff$}}} \bs u+ 
 s_{\text{\tiny{$\J$}}} \bs u + s_{\text{\tiny{$\K$}}} \bs u
 =
 L_\xi \bs u \, +\, [\bs u, v_{\text{\tiny{$\J$}}}] \, -v_{\text{\tiny{$\K$}}} \bs u.
\end{align}
The third term is just the BRST version of the defining property of the $\K$-dressing field, 
the second and first terms reflect respectively the assumptions 
\eqref{Res-1st-kind-stand-0} on the $\J$-transformation of $\bs u$ and on its $\Diff(M)$-transformation.
Using  \eqref{BRST-res-1s-kind-dressing-standard} in \eqref{dressed-ghost-P1-2}, 
the dressed ghost   is found to be, 
\begin{align}
\label{dressed-ghost-P1}
\big(\,\xi, v^{\bs u} \big) 
=
\big(\, \xi\,,\ \bs u \- (v_{\text{\tiny{$\J$}}} + v_{\text{\tiny{$\K$}}}) \bs u + \bs u \- ([\bs u, v_{\text{\tiny{$\J$}}}] \, -v_{\text{\tiny{$\K$}}} \bs u)\,\big)
=
(\, \xi, v_{\text{\tiny{$\J$}}}). 
\end{align}
This shows clearly that the $\K$-dressing field indeed has `killed' the $\K$-part $v_{\text{\tiny{$\K$}}}$ of the original ghost field $v=v_{\text{\tiny{$\J$}}}+v_{\text{\tiny{$\K$}}}$ 
(implementing a \emph{partial} or \emph{incomplete} \emph{ghost-busting}: DFM $\Rightarrow$ \partialghosbusting).
The BRST algebra \eqref{dressed-BRST-alg-P1-2} with \eqref{dressed-ghost-P1}, $v^{\bs u}=v_{\text{\tiny{$\J$}}}$, then shows the dressed fields
 $\upphi^{\bs u}$ to be \emph{standard} gauge fields under  residual $\big(\Diff(M)\ltimes \J \big)$-transformations.

\medskip
\noindent  \underline{{\bf \textit{Proposition 2.b}}}: 
In the context of Proposition 2, the  $\K$-dressing field $\bs u$ has BRST transformations
\begin{align}
 \label{BRST-res-1s-kind-dressing-cocyclic-J} s\bs u 
 =
 s_{\text{\tiny{$\diff$}}} \bs u+ 
 s_{\text{\tiny{$\J$}}} \bs u + s_{\text{\tiny{$\K$}}} \bs u
 =
 L_\xi \bs u \, +\,\big( -v_{\text{\tiny{$\J$}}}\bs u +  \bs u a(v_{\text{\tiny{$\J$}}})\, \big) \ -v_{\text{\tiny{$\K$}}} \bs u.
\end{align}
The third term is again just the BRST version of the defining property of the $\K$-dressing field. 
The first term  still reflects the assumptions on the $\Diff(M)$-transformation of $\bs u$ (as a standard $0$-form).
The second term reflects the hypothesis 
\eqref{Res-1st-kind-cocyclic-0} on the $\J$-transformation of $\bs u$; here $a : \text{Lie}\J \rarrow C^\infty(\Phi; \LieG)$ is a Lie$\J$-1-cocycle  \eqref{1-cocycle-general-def-gauge-Lie},   linearization of the $C^\infty(\Phi; G)$-valued $\J$-1-cocycle $C$ \eqref{1-cocycle-general-def-gauge}, 
so that $a(v_{\text{\tiny{$\J$}}})$  is a Lie$\J$-\emph{cocyclic ghost field}.

\noindent 
Using  \eqref{BRST-res-1s-kind-dressing-cocyclic-J} in \eqref{dressed-ghost-P1-2}, 
the dressed ghost is 
\begin{align}
\label{dressed-ghost-P2}
\big(\,\xi, v^{\bs u} \big) 
=
\left(\, \xi\,,\ \bs u \- (v_{\text{\tiny{$\J$}}} + v_{\text{\tiny{$\K$}}}) \bs u + \bs u \- \big( -v_{\text{\tiny{$\J$}}}\bs u +  \bs u a(v_{\text{\tiny{$\J$}}})\, \ -v_{\text{\tiny{$\K$}}} \bs u
\big)
\right)
=
\big(\, \xi\,,\ a(v_{\text{\tiny{$\J$}}})
\big),
\end{align}
showing  that the $\K$-dressing field indeed has `killed' the $\K$-part $v_{\text{\tiny{$\K$}}}$ of the original ghost  and `twisted' its $\J$-part via~the 1-cocycle $a$. So the dressing operation has replaced the standard $\H$-ghost field $v$ by a \emph{cocyclic} $\J$-ghost field  
(implementing a \emph{partial twisted ghost-busting}: DFM $\Rightarrow$ \ghostbuster\hspace{0.12em}{\scriptsize$+$}\hspace{0.12em}$a($\ghostplain$)\,$).
The dressed BRST algebra \eqref{dressed-BRST-alg-P1-2} with \eqref{dressed-ghost-P2} is
\begin{equation}
\label{dressed-BRST-alg-P2}
\begin{aligned}
s\upphi^{\bs u} 
&=
s_{\text{\tiny{$\diff$}}} \upphi^{\bs u}\, +\,   s_{\text{\tiny{$\J$}}}\upphi^{\bs u} \\[-.5mm] 
&=
\mathfrak{L}_{\xi}\, \upphi^{\bs u} \ +\,  (-)^{deg\left(\upphi^{\bs u}\right)} \, \alpha\big(a(v_{\text{\tiny{$\J$}}}) \big)\,\upphi^{\bs u}, \\[1.5mm]
s\big(\xi, a(v_{\text{\tiny{$\J$}}})\big)
&= -\tfrac{1}{2}
\left[\,\big(\xi, a(v_{\text{\tiny{$\J$}}})\big)\,,\ \big(\xi, a(v_{\text{\tiny{$\J$}}})\big) \,\right]
=
\left( -\tfrac{1}{2} \big[\xi, \xi\big]_\diff \,,\ \, 
\mathfrak{L}_{\xi} \,a(v{\text{\tiny{$\J$}}})  - \tfrac{1}{2}\big[a(\nu_{\text{\tiny{$\J$}}}), a(v_{\text{\tiny{$\J$}}}) \big]_\LieG  \,\right) \\[.5mm]
&\qquad \qquad  \ \hookrightarrow \ \ 
 =
\big(s \xi , s a(v_{\text{\tiny{$\J$}}}) \big)
 =
\left(\,  s_{\text{\tiny{$\diff$}}} \,\xi\, , \  s_{\text{\tiny{$\diff$}}}  a(v_{\text{\tiny{$\J$}}}) +  s_{\text{\tiny{$\J$}}} a(v_{\text{\tiny{$\J$}}})\, \right),
\end{aligned}
\end{equation}
and shows the dressed fields
 $\upphi^{\bs u}$ to be \emph{cocyclic} $\J$-gauge fields, while still standard fields under $\Diff(M)$. 
 In particular, the first relation reproduces \eqref{Res-1st-kind-cocyclic-3}, as expected. 
We also highlight that, interestingly (yet unsurprisingly), the ghosts relation 
  $s_{\text{\tiny{$\J$}}} a(v_{\text{\tiny{$\J$}}}) 
  =
  -\tfrac{1}{2}\big[a(v_{\text{\tiny{$\J$}}}) , a(v_{\text{\tiny{$\J$}}}) \big]_\LieG$ 
is precisely the BRST encoding of the defining cocyclic property 
 \eqref{1-cocycle-general-def-gauge-Lie} of  $a$. 
\medskip

 Proposition 3 requires to revise a key assumption made to derive 
 \eqref{dressed-BRST-alg}: that $\bs u$  transforms as a 0-form under $\Diff(M)$ as $\bs u^\psi=\psi^* \bs u$, that is under $\diff(M)$ as $\mathfrak{L}_X \bs u = L_X \bs u = \iota_X d\bs u = X(\bs u)$.
 Let us indeed assume instead that  $b(X)\defeq \bs u\-( \mathfrak{L}_X  - L_X) \bs u \neq 0$. 
 Then, for fields $\upphi$ satisfying the bare BRST algebra \eqref{BRST-bare}, the dressed field $\upphi^{\bs u}$ satisfies the dressed BRST algebra 
\begin{equation}
\label{dressed-BRST-alg-for-P3}
\begin{aligned}
s\upphi^{\bs u} 
&=
s_{\text{\tiny{$\diff$}}} \upphi^{\bs u}
\, +\,
s_{\text{\tiny{int}}}\upphi^{\bs u} \\
&=
\left\{
L_{\xi}\, \upphi^{\bs u} \ 
+  (-)^{deg\left(\upphi^{\bs u}\right)} \, \alpha\big(b(\xi) \big)\,\upphi^{\bs u}
\right\}
\ +\  (-)^{deg\left(\upphi^{\bs u}\right)} \, \alpha\big(v^{\bs u} \big)\,\upphi^{\bs u}, \\[1.5mm]
\text{with }\quad 
s\big(\xi, v^{\bs u}\big)
&=
\left(\,  s_{\text{\tiny{$\diff$}}} \,\xi\, , \  s_{\text{\tiny{$\diff$}}}  v^{\bs u} +  s_{\text{\tiny{int}}} v^{\bs u}\, \right)
=
\left( -\tfrac{1}{2} \big[\xi, \xi\big]_\diff \,,\ \, 
{L}_{\xi} \,v^{\bs u}  - \tfrac{1}{2}\big[v^{\bs u}, v^{\bs u} \big]  \,\right),\\[1.5mm]
\text{and } \quad
s\,b(\xi)
&=
 s_{\text{\tiny{$\diff$}}} \, b(\xi) +  s_{\text{\tiny{int}}} \,b(\xi)
=
-\tfrac{1}{2}\big[b(\xi), b(\xi) \big] + L_\xi\, b(\xi) 
\ -\ \big[b(\xi), v^{\bs u} \big],
\end{aligned}
\end{equation}
where  $b(\xi)\defeq \bs u\-( s_{\text{\tiny{$\diff$}}} - L_\xi) \bs u$ and $L_\xi \,b(\xi)=\iota_\xi d \, b(\xi)$, while  
the  dressed ghost fields $\big(s \xi , s v^{\bs u} \big)$ are again given by \eqref{dressed-ghost-P1-2}.
 Remark that \eqref{dressed-BRST-alg-for-P3} can be recast in the form
\begin{equation}
\label{dressed-BRST-alg-for-P3-bis}
\begin{aligned}
s\upphi^{\bs u} 
&=
L_{\xi}\, \upphi^{\bs u} \ 
\ +\  (-)^{deg\left(\upphi^{\bs u}\right)} \, \alpha\big( v_\xi^{\bs u} \big)\,\upphi^{\bs u}, \\[1.5mm]
s\big(\xi,  v_\xi^{\bs u}\big)
&=
\left(\,  s_{\text{\tiny{$\diff$}}} \,\xi\, , \  s v_\xi^{\bs u}\, \right)
=
\left( -\tfrac{1}{2} \big[\xi, \xi\big]_\diff \,,\ \, 
{L}_{\xi} \,  v_\xi^{\bs u}  - \tfrac{1}{2}\big[ v_\xi^{\bs u},  v_\xi^{\bs u} \big]  \,\right), 
\qquad \text{with }\quad
 v_\xi^{\bs u}\defeq v^{\bs u} + b(\xi),
\end{aligned}
\end{equation}
which  stresses the fact that, under the assumption $b(X)\neq 0$, the dressing operation by $\upphi \rarrow \upphi^{\bs u}$ shifts the ghost as
\begin{align}
\label{ghost-shift-dressing}
   \big(\xi, v \big) \mapsto 
   \big( \xi, v^{\bs u} + b(\xi) \big).  
\end{align}
Let us also highlight the interesting fact that, in \eqref{dressed-BRST-alg-for-P3}, the ghost relation
$ s_{\text{\tiny{$\diff$}}} \, b(\xi) 
=
-\tfrac{1}{2}\big[b(\xi), b(\xi) \big] + L_\xi\, b(\xi)
$
is the BRST encoding of the defining property \eqref{1-cocycle-general-def-diff-Lie} of a $\diff(M)$ 1-cocycle; $b(X)$ is thus exactly such a 1-cocycle, 
so that $b(\xi)$ is a  $\diff(M)$-\emph{cocyclic ghost field}.
This  brings us indeed to the BRST version of Proposition 3.

\medskip
\noindent  \underline{{\bf \textit{Proposition 3.b}}}: 
In the context of Proposition 3, the  $\K$-dressing field $\bs u$ has BRST transformations under $\diff(M)$,
\begin{align}
 \label{BRST-res-1s-kind-dressing-cocyclic-diff}
 s_{\text{\tiny{$\diff$}}} \bs u 
 =
 L_\xi \bs u \,+ \,  \bs u a(\xi),
\end{align} 
reflecting  hypothesis \eqref{Res-1st-kind-cocyclic-diff-0} on the $\Diff(M)$-transformation of $\bs u$. 
Here,  $a : \diff(M) \rarrow C^\infty(\Phi; \LieG)$ is a \mbox{$\diff(M)$-1-cocycle}, the  linearization of the $C^\infty(\Phi; G)$-valued $\Diff(M)$-1-cocycle $C$ \eqref{1-cocycle-general-def-diff}.
Thus, $a(\xi)$  is a $\diff(M)$-\emph{cocyclic ghost field}.
By~\eqref{BRST-res-1s-kind-dressing-cocyclic-diff} we have indeed $b(\xi)=a(\xi)$, so that by 
\eqref{ghost-shift-dressing} 
the  ghost for $\diff(M)$ shifts as the dressed ghost, 
\begin{align}
\label{dressed-ghost-P3}
\big(\xi, 0 \big) 
\mapsto 
\big( \xi, a(\xi) \big), 
\end{align}
and, by \eqref{dressed-BRST-alg-for-P3}-\eqref{dressed-BRST-alg-for-P3-bis}, the dressed fields $\upphi^{\bs u}$ satisfy the $\diff(M)$ BRST (sub)algebra
 \begin{equation}
\label{dressed-BRST-alg-P3}
\begin{aligned}
s_{\text{\tiny{$\diff$}}} \upphi^{\bs u} 
&=
L_{\xi}\, \upphi^{\bs u}  
+  
(-)^{deg\left(\upphi^{\bs u}\right)} \, \alpha\big(a(\xi) \big)\,\upphi^{\bs u}, \\[1mm]
s_{\text{\tiny{$\diff$}}} \big(\xi,  a(\xi) \big)
&=
\left( -\tfrac{1}{2} \big[\xi, \xi\big]_\diff \,,\ \, 
{L}_{\xi} \, a(\xi)   - \tfrac{1}{2}\big[ a(\xi),  a(\xi) \big]   \,\right),
\end{aligned}
\end{equation}
 which correctly reproduces 
 \eqref{Res-1st-kind-cocylic-diff-4} as one should expect.
\clearpage

As said at the end of section \ref{Partial symmetry reduction and residual transformations of the first kind: cocyclic fields}, Propositions 1.b, 2.b, and 3.b can be mixed. 
For example, if 1.b and 3.b hold, the dressed ghost is $\big(\xi, v_{\text{\tiny{$\J$}}} + a(\xi)\big)$, showing that $\upphi^{\bs u}$ is standard w.r.t.\  the residual $\J$-transformation but cocyclic w.r.t.\ $\Diff(M)$. 
If 2.b and 3.b hold, the dressed ghost is $\big(\xi, a(v_{\text{\tiny{$\J$}}}) + a(\xi) \big)$, showing  that $\upphi^{\bs u}$ is cocyclic w.r.t.\  \emph{both} residual $\J$-transformations and  $\Diff(M)$. 
Conformal Cartan geometry provides an example of this: The dressed conformal Cartan connection, its curvature, as well as  conformal tractors and their Cartan covariant derivative, are cocyclic under the Weyl gauge group of rescalings ($\J=\W$) \emph{and} under $\Diff(M)$.
This was shown in \cite{FLM2015_II, FLM2016_I, Attard-Francois2016_I, Attard-Francois2016_II}, but these works did not yet have the above general framing.

\paragraph{BRST transformations of the second kind}
For the sake of completeness, we here discuss the  BRST treatment of the transformations of the second kind that arise naturally  in the DFM, and which were discussed in section \ref{Transformations of the second kind and  physical frame covariance}. 
To be more precise, one can give a BRST treatment of the group $\b{ \mathfrak{G}}_{[\emptyset]} = \Diff(N) \ltimes \b\G$, considering its BRST operator 
$\b s 
=
\b s_{\text{\tiny{$\diff$}}} 
+
\b s_{\text{\tiny{int}}}$
and associated ghosts 
$(\zeta, \b c)$ standing for elements of Lie$\b{ \mathfrak{G}}_{[\emptyset]}$. 
The BRST version of the dressing fields' $\b{ \mathfrak{G}}_{[\emptyset]}$-transformation,  $(\bs \ups', \bs u')\defeq (\bs \ups, \bs u)^{(\upvarphi, \b\upzeta)} = (\bs\ups, \bs u) \cdot (\upvarphi, \b\upzeta) = \big(\ups \circ \upvarphi, \bs u \upzeta \big)$ for $(\upvarphi, \b\upzeta) \in \b{ \mathfrak{G}}_{[\emptyset]}$ and $\upzeta ={\bs\ups\-}^* \b\upzeta \in \G$, is 
\begin{align}
\label{2nd-kind-trsf-dressing}
\b s(\bs \ups, \bs u)= \big(\bs\ups_* \zeta, \bs u c \big),
\end{align}
for $c=\bs\ups^{-1*} \b c$  the ghost of $\G$. 
Suppose given the dressing fields $\upphi^{(\bs\ups, \bs u)}\defeq \bs\ups^*(\upphi^{\bs u})=\bs\ups^*\big( {\sf a}(\bs u\-)\ \upphi \big)$, we have that 
\begin{equation}
\label{BRST-alg-2nd-kind-trsf}
\begin{aligned}
\b s \upphi^{(\bs\ups, \bs u)} 
&=
\mathfrak{L}_{\bs\ups\-_*\b s\bs\ups} \upphi^{(\bs\ups, \bs u)}  
+  
(-)^{deg\left(\upphi^{\bs u}\right)} \alpha\big( \bs\ups^*(\bs u\- \b s \bs u)\big)\,  \upphi^{(\bs\ups, \bs u)}
+ 
\bs \ups^* \big({\sf a}(\bs u\-) \, \b s \upphi \big) \\
&=
\mathfrak{L}_{\zeta} \upphi^{(\bs\ups, \bs u)}  
+  
(-)^{deg\left(\upphi^{\bs u}\right)} \alpha\big( \b c\big)\,  \upphi^{(\bs\ups, \bs u)}
+ 
\bs \ups^* \big({\sf a}(\bs u\-) \, \b s \upphi \big),
\end{aligned}
\end{equation}
using \eqref{2nd-kind-trsf-dressing} in the second equality.\footnote{The first equality, we note, has an analogous step in the derivation of the dressed BRST algebra \eqref{dressed-BRST-alg}.}
We have that $\b s^2 =0$ since $\b s \zeta =-\tfrac{1}{2}[\zeta, \zeta]$ and $\b s \b c =-\tfrac{1}{2}[\b c, \b c]$ (and the terms with $\b s\upphi$ cancels). 
From this result, it is clear that two situations present themselves -- which were first highlighted in \cite{JTF-Ravera-MFS2026}, and later in \cite{Berghofer-et-al2026}, though not in the BRST language.

From the above result follows that there are two main cases to be distinguished: 
\begin{align}
\text{No action of} 
 \label{2nd-kind-BRSt-2cases}
\b{\mathfrak{G}}_{[\emptyset]}
\text{ on $\upphi$:} 
\ \ \b s \upphi \equiv 0, 
 \qquad 
 \text{ or } 
 \qquad
\b{\mathfrak{G}}_{[\emptyset]}
\text{ acts on $\upphi$:} 
 \ \  \b s \upphi \neq 0.
\end{align}
In the former case,
the BRST algebra \eqref{BRST-alg-2nd-kind-trsf} for transformations of the second kind 
is clearly formally analogous to the bare BRST algebra \eqref{BRST-bare} satisfied by  $\upphi$. 
In the latter case,
 one has to do a case by case analysis: 
Typically, it may be that $\bs s\upphi_i \neq 0$ for some field(s) $\upphi_i \subset \upphi$, while $\b s\upphi_j =0$ for $\upphi_j= \upphi/\{\upphi_i\}$.
Such cases arise in  special instances of the DFM that one may call ``scalar coordinatization of GR": i.e.\ GR coupled to a set of ($n$) scalar fields $\upphi_{1}$ (in dimension $n$) supplying the $\Diff(M)$-dressing field, or when the metric d.o.f.\ themselves supply such scalars. See e.g.\ 
\cite{JTF-Ravera_NoBdryPb_2025}, as well as our comments at the end of section \ref{Cocyclic dressing for Diff(M)}.
A similar case arises in the DFM treatment of non-relativistic mechanics
\cite{JTF-Ravera-MFS2026},  alluded to at the end of section \ref{Transformations of the second kind and  physical frame covariance},  where a clock field supplies the dressing field.

The result \eqref{BRST-alg-2nd-kind-trsf}  above adapts when the dressed fields are dressed via cocyclic dressing fields for either $\Diff(M)$ or $\H$, or both, so that the dressed BRST algebra ends up involving cocyclic ghosts for either $\Diff(N)$ or $\b \G$, or both: ghosts are then $\big(\zeta, a(\b c) \big)$, $\big(\zeta, a(\zeta)+ \b c \big)$ or $\big(\zeta, a(\zeta) + a(\b c ) \big)$.
The respective dressed BRST algebras then reflect the fact that the dressed fields have cocyclic transformations of the second kind. 
\medskip

We have not commented on BRST version of field-dependent transformations of the second kind given by $\b{ \mathfrak{G}}_{[\upphi]}$: 
The reason is that, as we interpret it, it is a `discrete' group, implementing changes of physical reference frames among a finite set. 
There is thus no linear, infinitesimal, version of this subgroup, so no BRST formulation~of~it. 
A~nice illustration of this is the DFM treatment of multi-particle quantum mechanics \cite{JTF-Ravera2025-AdP}, where the position of any one of $N$ particles furnishes a dressing field w.r.t.\ which all other positions are invariantly given; $\b{ \mathfrak{G}}_{[\upphi]}$ then implements changes among a set of $N$  particle-frames of reference.
\bigskip

This concludes a quite dense review of the DFM. 
We can now, at last, consider how it finds a rich illustration when applied to $1D$
projective Cartan geometry, 
which we present in the next short section.\footnote{The DFM was applied, we note,  to $D>1$ projective Cartan geometry and the associated projective tractors in \cite{Marsot-Lazzarini2024} -- emulating the treatment of conformal Cartan geometry and conformal tractors (and twistors) of \cite{Attard-Francois2016_I} (and \cite{Attard-Francois2016_II}) -- which, like \cite{Lazzarini-Tidei2008}, emphasized the language of 2-frames and jet bundles. 
That is possibly  a reason why key aspects of the (cocyclic) mathematical structure were apparently overlooked. After reading section \ref{Dressing in 1D projective Cartan geometry} which treats the $1D$ case (and Appendix \ref{Appendix A}), it should be relatively straightforward for the reader to emulate our construction for the case $D>1$ which is, counterintuitively, simpler. 
In particular, the associated dressed BRST structure nicely illustrates this very section (\ref{Dressed BRST framework and dressed ghosts}).
Section \ref{Relation to the Bott-Thurston and Gelfand-Fuchs 2-cocycles} also gives further insights for the $D>1$ case. 
}

\clearpage

\section{Projective Cartan geometry}
\label{Projective Cartan geometry}

Here, we shall briefly review the basics of projective Cartan geometry. 
We adapt our presentation from  \cite{Sharpe, Cap-Slovak09}.
The projective Klein geometry, modeling  projective Cartan geometry,
is given by the Lie groups $(G, H)$ where
the principal group is the projective group $G=PS\!L(n+1, \RR)=S\!L(n+1, \RR)/ \pm \id_{n+1}$,\footnote{Following \cite{Sharpe}, note that $PS\!L(n+1, \RR)=S\!L(n+1, \RR)$ for $n+1$ odd. It must be understood that the matrix notation we shall use for group element is defined modulo $\pm \id_{n+1}$ when relevant.  } 
and with  $H \subset G$ the closed parabolic subgroup such that $G/H \simeq \text{P}\RR^n$ is the real projective space in dimension $n$.
It is a semidirect product $H = H_0 \ltimes H_1 \simeq G\!L(n, \RR) \ltimes \RR^{n*}$, whose matrix form we take to be
\begin{align}
\label{H-struct-grp}
H= \left\{ \ 
h=h_0\,h_1
=
\begin{pmatrix} 
S & 0 \\
0 & z       
\end{pmatrix} 
\begin{pmatrix} 
\id_n & 0 \\
r & 1       
\end{pmatrix} 
\in S\!L(n+1) \, \Big|\ r\in \RR^{n*},\, S\!\in G\!L(n) \,\text{ and }\,  z\-\!=\det(S)\ 
\right\}.
\end{align}
The Lie algebra $\LieG$ of $G$ is a 1-graded parabolic algebra, $\LieG= \LieG_{-1} \oplus \LieG_0 \oplus \LieG_1 = \RR^n \oplus \gl(n) \oplus \RR^{n*}$, with graded bracket $[\LieG_i, \LieG_j] \subset \LieG_{i+j}$. 
So, $\LieH= \LieH_0 \oplus \LieH_1=\LieG_0 \oplus \LieG_1 =\gl(n) \oplus \RR^{n*}$, with the graded bracket giving the semi-direct structure. 
The~Klein pair $(\LieG, \LieH)$ is the infinitesimal model.
In matrix form,
\begin{align}
\label{g-Lie-alg}
\LieG = \left\{ \ 
\begin{pmatrix} 
s & \uptau \, \\
\,\rho  & \lambda \,      
\end{pmatrix}\in \gl(n+1) \, 
\Big|
\ \rho\in \RR^{n*},\, s\in \gl(n)\, \text{ and }\,  \lambda= -\Tr(s)\
\right\}
\ \ \supset\ \ 
\LieH = \left\{ \ 
\begin{pmatrix} 
s & 0 \, \\
\,\rho  & \lambda \,      
\end{pmatrix}\in \gl(n+1) \, 
\Big|\,
\ldots\,
\right\}.
\end{align} 

A  projective Cartan geometry is a pair $(\sf P, \varpi)$ where $\sf P$ is a principal bundle with structure group $H$, whose base space is a smooth $n$-dimensional manifold $M={\sf P}/H$, which is locally  isomorphic to  P$\RR^n$. 
Remark that, given \eqref{H-struct-grp}, $\sf P$ is a \emph{second-order structure}, or 2-fibration: 
There is the $H_1\simeq\RR^{n*}$ principal fibration ${\sf P} \rarrow {\sf P}_0$, whose basis is itself an $H_0\simeq G\!L(n)$ principal fibration ${\sf P}_0 \rarrow M$. In the language of higher-order $G$-structures and higher-frame bundles, $\sf P$ is a reduction of the second-order frame bundle, or 2-frame bundle, $L^2M$ of $M$ \cite{Kobayashi-Nagano1964, Ogiue, Kobayashi1972, Francois2014}.
The bundle $\sf P$ is endowed with a Cartan connection $\varpi=\omega +\theta \in \Omega^1({\sf P}, \LieG)$, with 
$\omega \in \Omega^1({\sf P}, \LieH)$ an Ehresmann connection on $\sf P$, 
and $\theta \in \Omega^1({\sf P}, \LieG_{-1})$ is a soldering form on $\sf P$.
The Cartan curvature 2-form is $\bar\Omega \defeq d\varpi +\tfrac{1}{2}[\varpi, \varpi] =\Omega +\Theta \in \Omega^2({\sf P}, \LieG)$, with $\Theta \in \Omega^1({\sf P}, \LieG_{-1})$ the torsion 2-form. 
Observe that the principal group $G$ of the Klein geometry is an $H$-principal bundle over the homogeneous space $G/H \simeq \text{P}\RR^n$.
 The Maurer-Cartan form $\varpi_G \in\Omega^1(G, \LieG)$, satisfying the Maurer-Cartan equation $d\varpi_G+ \tfrac{1}{2}[\varpi_G, \varpi_G]=0$, is a flat Cartan connection on $G$. 
Hence the Klein geometry, which we may write $(G, \varpi_G)$, is a flat limit of the Cartan geometry $(\sf P, \varpi)$ modeled after it.
Cartan flatness thus means that the bundle $\sf P$ becomes (locally) isomorphic to $G$ as a manifold, and that the base manifold $M$ becomes (locally) isomorphic to the  homogeneous space  $G/H$. 
In the projective case, open sets $U \subset M$ are such that $U\simeq$ P$\RR^n$.

The objects featuring in the field theoretic perspective of physics are the local representatives, on $U \subset M$, of the Cartan connection and its curvature.
These are obtained via pullback of $\varpi$ and $\b\Omega$ by a local section $\upsigma:U \rarrow \sf P$, that is $\upvarpi =\upsigma^* \varpi \in \Omega^1(U, \LieG)$ and  $\b\Upomega= \upsigma^*\b\Omega \in \Omega^2(U, \LieG)$, or, in matrix form,
\begin{align}
\label{PCG-bare-fields}
 \upvarpi=
\begin{pmatrix}
A & \uptheta \\
P & a
\end{pmatrix}  
= \upomega + \uptheta
\quad \text{ and }\quad
\b\Upomega
=
d\upvarpi + \upvarpi^2
=
\begin{pmatrix}
dA + A^2 + \uptheta P & d\uptheta + (A-a) \uptheta \\[1mm]
dP+P(A-a) & P \uptheta 
\end{pmatrix}
=
\begin{pmatrix}
F & \Uptheta \\
C & f
\end{pmatrix}
= \Upomega + \Uptheta. 
\end{align}
Here $\uptheta=\upsigma^*\theta \in \Omega^1(U,\LieG_{-1})$ is the vielbein, or co-frame field: in coordinates $\{x^{\,\mu}\}$ on $U$, it is  $\uptheta ={e^a}_\mu\, dx^{\,\mu}$. 
When convenient, we may use an index free notation, writing e.g.\ $\uptheta =\bs e \cdot dx$, i.e.\ the matrix component of $\theta$ is $\bs e = {e^a}_\mu$. 
Remark that $\Upomega = R + \uptheta P \in \Omega(U, \LieH)$ is not the curvature $R=dA + A^2$ of of $A$:
This is typical, it occurs e.g.\ in Cartan-de Sitter geometry (a reductive Cartan geometry) and conformal Cartan geometry (a parabolic Cartan geometry, like projective Cartan geometry) \cite{Wise10, Francois2021_II}.  
The (local) gauge group is (abusing notations slightly, given \eqref{H-struct-grp})
\begin{align}
\label{Proj-gauge-group-n-dim}
\H =\H_0\ltimes \H_1 
=\left\{ 
\gamma=
\gamma_0\gamma_1 = 
\begin{pmatrix}
S & 0 \\ 0 & z
\end{pmatrix}
\begin{pmatrix}
\id_n & 0 \\ r & 1
\end{pmatrix} \in C^\infty(U, H)\, |\, \ldots
\right\}.
\end{align}
It acts on the projective Cartan connection as $\upomega^\gamma = \gamma\- \upomega \gamma + \gamma\- d\gamma$, and separating the actions of the subgroups:
\begin{align}
\label{GT-connection}
\upvarpi^{\gamma_0}
=
\begin{pmatrix}
  S\- A S + S\- d S & zS\- \uptheta \\
  z\- P S & a + z\-dz
\end{pmatrix},
\quad \text{ and } \quad
\upvarpi^{\gamma_1}
=
\begin{pmatrix}
   A  + \uptheta r & \uptheta \\
   P \, + \,dr - r(A -a) \, - r\uptheta r\ &\ a - r \uptheta
\end{pmatrix},
\end{align}
using $\gamma_1\-=\begin{psmallmatrix}
    \id_n & 0 \\ -r &1
\end{psmallmatrix}$ since $\H_1$ is Abelian.
The action of $\H$ on the curvature is similarly easily found via $\Upomega^\gamma =\gamma\- \Upomega \gamma$. 
While $\H_0\simeq \GL(n)$ is the group of linear gauge transformations,  $\H_1$ may be called the group of unipotent gauge transformations -- these are direct analogues of special conformal transformations in conformal Cartan geometry.
Remark that the action of $\H_0$ on $P$ and $\uptheta$ is a weight $|w|=1$ densitized representation of $\GL(n)$, since $z\-=\det(S)$.

Naturally, the field $\upvarpi$ \eqref{PCG-bare-fields} supports the action of $\Diff(M)$: as a differential form it transform as 
$\upvarpi ^\psi \defeq  \psi^*\upvarpi$ (and  correspondingly $\b \Upomega^\psi \defeq \psi^* \b \Upomega$). 
Combined with the gauge transformations \eqref{GT-connection}, this yields an action of the group $\Diff(M)\ltimes \H$: $\upvarpi \mapsto \upvarpi^{(\psi, \gamma)}\defeq \psi^*(\upvarpi^\gamma)$, as in \eqref{right-action-Phi}. 
We remark that $\Diff(M)\ltimes \H$ is just the local expression of the group $\Aut({\sf P})$ of automorphisms of the principal bundle ${\sf P}$ (i.e.\ the subgroup of $H$-equivariant elements of $\Diff({\sf P})$) acting by pullback on $\varpi$.

\subsection{Dimension one: special case}
\label{Dimension one}

A 1-dimensional manifold $M$ accepts exactly three (effective) Cartan geometries \cite{Sharpe}: Euclidean Cartan geometry modeled on $(\RR, 0)$, affine Cartan geometry modeled on $\big(G\!L(1)\ltimes \RR, G\!L(1)\big)$, and projective Cartan geometry, which is the $n=1$ case of the above.
The 1-dimensional projective Cartan geometry $({\sf P}, \varpi)$ is a special case, qualitatively different from  the case $n\geq2$, this is due to a ``degeneracy'' in the sector $H_0$. Indeed the structure group $H$ is now
$H = H_0 \ltimes H_1 \simeq G\!L(1, \RR) \ltimes \RR^{*} = \RR/\{0\}\ltimes \RR^{*}$, in matrix form 
\begin{align}
\label{H-struct-grp-1D}
H= \left\{ \ 
h=h_0\,h_1
=
\begin{pmatrix} 
z\- & 0 \\
0 & z       
\end{pmatrix} 
\begin{pmatrix} 
1 & 0 \\
r & 1       
\end{pmatrix} 
\in S\!L(2) \, \Big|\ r\in \RR^{*}, \text{ and }\,  z\in \RR/\{0\}\ 
\right\}.
\end{align}
The Lie algebra of $G=PS\!L(2, \RR)=S\!L(2, \RR)/\pm \id_2$ is $\LieG= \LieG_{-1} \oplus \LieG_0 \oplus \LieG_1 = \RR \oplus \gl(1) \oplus \RR^* =\RR \oplus \RR \oplus \RR^*$, and $\LieH=\LieH_0 \oplus \LieH_1=\gl(1) \oplus \RR^*$.
In matrix form,
\begin{align}
\label{g-Lie-alg-1D}
\LieG = \left\{ \ 
\begin{pmatrix} 
-\lambda & \uptau \, \\
\,\rho  & \lambda \,      
\end{pmatrix}\in \gl(2) \, 
\Big|
\ \rho\in \RR^*,\, \lambda \in \gl(1)=\RR\,
\right\}
\ \ \supset\ \ 
\LieH = \left\{ \ 
\begin{pmatrix} 
-\lambda & 0 \, \\
\,\rho  & \lambda \,      
\end{pmatrix}\in \gl(2) \, 
\Big|
\ldots\,
\right\}.
\end{align} 
The (local) gauge group is (again abusing slightly our notation),
\begin{align}
\label{Proj-gauge-group-1D}
\H =\H_0\ltimes \H_1 
=\left\{ 
\gamma=
\gamma_0\gamma_1 = 
\begin{pmatrix}
z\- & 0 \\ 0 & z
\end{pmatrix}
\begin{pmatrix}
1 & 0 \\ r & 1
\end{pmatrix} \in C^\infty(U, H)\, |\, \ldots\,
\right\}.
\end{align}
The (local) projective Cartan connection is 
\begin{align}
 \upvarpi=
\begin{pmatrix}
-a & \uptheta \\
P & a
\end{pmatrix}  
= \upomega + \uptheta \ \   \in  \Omega^1(U, \LieG),
\end{align}
and it is flat since its curvature vanishes identically, $\b\Upomega\equiv0$, as any 2-form in $1D$ does.\footnote{One may think that it is true only of the local curvature $\b\Upomega= \s^*\b\Omega$, but that on the bundle ${\sf P}$, which (like $G$) is 3-dimensional -- since dim$M=1$ and dim$H=2$ -- it may be that the global curvature $\b\Omega$ does not vanish identically. 
Actually it does: $\b\Omega \equiv 0$ on ${\sf P}$ because it is a \emph{tensorial} form, so \emph{horizontal}, i.e.\ it vanishes on vertical vector fields (tangent to the $2$-dimensional fibers of ${\sf P}$).
}
This means that $M$ is locally isomorphic to  the 1-dimensional projective line P$\RR^1$, which is the same as the circle $S^1$, that is $U\xhookrightarrow{\simeq}$ P$\RR^1\simeq S^1$. 
The~gauge transformations of the connection are:
\begin{align}
\label{GT-connection-1D}
\upvarpi^{\gamma_0}
=
\begin{pmatrix} 
-a^z & \uptheta^z \\
P^{\,z} & a^z
\end{pmatrix}
=
\begin{pmatrix}
  -a + zdz\- & z^2 \uptheta \\
  z^{-2} P  & a + z\-dz
\end{pmatrix},
\ \ \text{ and } \ \ 
\upvarpi^{\gamma_1}
=
\begin{pmatrix} 
-a^r & \uptheta^r \\
P^{\,r} & a^r
\end{pmatrix}
=
\begin{pmatrix}
   -a + r \uptheta & \uptheta \\
   P \, + \,dr + 2ra \, - \uptheta r^2\ &\ a - r \uptheta
\end{pmatrix}.
\end{align}
For future use, given a coordinate system $\{\tau\}$ on $U\subset M$, we  introduce the notation $\Upsilon(z)\defeq z\-\d_\tau z=\d_\tau \ln z$. 
Then, $z\-dz = z\- d\tau\,\d_\tau z  = d\tau\, \Upsilon(z)$, 
and e.g.\ $a=\bs a\cdot d\tau$ so that  $\bs a^{\,z}=\bs a + \Upsilon(z)$. 
Likewise $\theta = \bs e \cdot dx$ and $\bs e^{\,z}= z^2 \bs e$. 

Again,  $\upvarpi$ as a 1-form also supports the action of $\Diff(M)$, 
$\upvarpi ^\psi \defeq  \psi^*\upvarpi$, 
which combined with  $\H$-transformations \eqref{GT-connection-1D}  yields the action \eqref{right-action-Phi} of $\Diff(M)\ltimes \H$ (local expression of $\Aut({\sf P})$) given by  $\upvarpi \mapsto \upvarpi^{(\psi, \gamma)}\defeq \psi^*(\upvarpi^\gamma)$. 

Observe that the action of  $\H_0$ on $P$ and $\uptheta$, that was a  weight $|w|=1$ densitized action in dimension $n>1$, has become a weight $|w|=2$ scaling action in dimension $n=1$.\footnote{This scaling action is of course first seen in the adjoint action of $G$ on $\LieG$. 
Notice that this is also reflected, in \eqref{GT-connection-1D}, through the covariant derivative term $dr + \underline{2}ra$ featuring in the $\H_1$-transformation of $P$ (and which was $dr - r(A -a)$ for dimension $n>1$ in \eqref{GT-connection}).} 
This is the `degeneracy' mentioned above, specific to the 1-dimensional case, and  a root of Schwarzian geometry. 
In the next section(s) we show how the latter straightforwardly arises through the application of the DFM.

\section{Dressing in 1D projective Cartan geometry and cocyclic fields}
\label{Dressing in 1D projective Cartan geometry}

Given that the projective Cartan geometry is a 2-structure, it is natural to attempt first a reduction of the unipotent gauge group $\H_1$. 
If successful, one effectively ends up on the subbundle ${\sf P}_0 \rarrow M$, so one thus expects the dressed connection to support residual $\H_0$-transformations of the first kind. Their analysis will reveal the dressed connection to be a cocyclic gauge field under $\H_0$. 
It will be possible to pursue the process and further dress to obtain a fully $\H$-invariant field. 
We then analyze the transformation of the dressed connection under $\Diff(M)$, showing that it involves $\Diff(M)$-1-cocycle, and produces the Schwarzian of diffeomorphisms.

\subsection{First dressing: reduction of unipotent gauge transformations}
\label{Dressing1}

To reduce the gauge group $\H_1$, one is looking for a dressing field $\bs u_1: U \rarrow H_1$, in matrix form $\bs u_1 = \begin{psmallmatrix}
 1 & 0 \\ q & 1   
\end{psmallmatrix}$ for $q\in \RR^*$, transforming by definition  as $\bs u_1^{\gamma_1} =\gamma_1\- \bs u_1$. 
Furthermore we do not want to introduce it by \emph{fiat}, as an extra degree of freedom (d.o.f.), but we want it to be field-dependent, i.e.\ built from the connection $\upvarpi$ itself, $\bs u_1 =\bs u_1[\upvarpi]$. 
We achieve this by imposing, on the dressed connection to be, the functional constraint $\mathcal C(\upvarpi^{\bs u_1
})\defeq a^q = a- q\uptheta \equiv 0$.
For any coordinate system $\{\tau\}$ on $U \subset M$, this is $(\bs a - q\bs e) d\tau = 0$, and  solving explicitly for $q$ one gets $q\defeq\bs a \cdot \bs e\-$. 
Checking the $\H_1$-transformation of $q$, using \eqref{GT-connection-1D}, we get $q^r=\bs a^r \cdot (\bs e^r)\- = (\bs a - r\bs e) \bs e\- = q- r$.  
So we  have
\begin{align}
\label{u_1-dressing}
\bs u_1^{\gamma_1} 
=
\begin{pmatrix}
 1 & 0 \\ q^r & 1    
\end{pmatrix}
=
\begin{pmatrix}
   1 & 0 \\ q-r & 1 
\end{pmatrix} =
\begin{pmatrix}
   1 & 0 \\ -r & 1 
\end{pmatrix} 
\begin{pmatrix}
   1 & 0 \\ q & 1 
\end{pmatrix} 
=
\gamma_1\- \bs u_1,
\end{align}
as expected for an $\H_1$-dressing field.
We then obtain immediately the $\H_1$-invariant dressed connection
\begin{equation}
\begin{aligned}
\label{varpi_1}
\upvarpi_1
\defeq&\,  
\upvarpi^{\bs u_1}
 =
 \bs u_1\- \upvarpi \bs u_1 + \bs u_1\- d\bs u_1
 \\
 =&
\begin{pmatrix}
   0 & \uptheta \\
   P_1 & 0
\end{pmatrix} 
 =
 \begin{pmatrix}
   0 & \uptheta \\
   P \, + \,dq + 2qa \, - \uptheta q^2\   & 0
 \end{pmatrix}.
\end{aligned}
\end{equation}
The expression of $P_1$ in terms of $P$ and $q$ (i.e.\ $\bs a$ and $\bs e$) is irrelevant going forward. 
We may stress that \eqref{u_1-dressing} means $\bs u_1 \notin \H_1$, which implies that $\upvarpi_1$ is not an $\H$-connection anymore.
In particular, it is not a gauge-fixed version of the bare Cartan connection $\upvarpi$.\footnote{One may have imposed a gauge-fixing constraint on $\upvarpi$ similar to the one used to build $\bs u_1$, $\mathcal C(\upvarpi^{\gamma_1
})\defeq a^r = a- r\uptheta \equiv 0$, so that $\upvarpi^{\gamma_1
}$ also has $0$ components on the diagonal. 
But due to the $\H_1$-transformation of $\gamma_1$ (or $r$) -- trivial, since the group is Abelian -- the constraint could not be maintained under further $\H_1$-transformations. This is just saying that, obviously, a gauge-fixing slice is not gauge-invariant.}
Notice that the form of $\upvarpi_1$ is consistent with its $\H_1$-invariance: the absence of the diagonal component(s) matches the absence of the group $\H_1$.
In the bare case, using Penrose's heuristic notation, the $\H_1$-group has `dimension' $\infty^1$ matching the `number of d.o.f.'  $\infty^1$ of the 1-form field $a$. 
The number of d.o.f.\ is the same in both cases, reflecting the fact that we performed a \emph{field-dependent} (and invertible) dressing operation.\footnote{Another way to express the above is that the DFM revealed the component $a$ of $\upvarpi$ to be a `Stueckelberg' field for the $\H_1$-gauge group -- although the two mechanisms operate in `opposite' directions: the DFM aims to reduce  symmetries `native' to a theory, whereas the Stueckelberg trick is usually meant to implements/introduces a gauge symmetry into a theory where there was none.
}

\subsubsection{Cocyclic residual $\H_0$-transformations of the first kind}
\label{Cocyclic residual H_0 transformation of the first kind}

The $\H_1$-invariant dressed projective Cartan connection $\upvarpi_1$ is the local representative of a global object living on the subbundle ${\sf P}_0$, with structure group $H_0$. 
We thus expect it to support residual $\H_0$-transformations (of the first kind). 
To determine those, since $\upvarpi^{\gamma_0}$ is known, one needs only find what is $\bs u_1^{\gamma_0}$. It is so because $\upvarpi_1^{\gamma_0}= (\upvarpi^{\bs u_1})^{\gamma_0
} = (\upvarpi^{\gamma_0})^{\bs u_1^{\gamma_0}}$. 
Using \eqref{GT-connection-1D}, we have 
\begin{align}
\label{q-z}
 q^z =\big(\bs a \cdot \bs e\-\big)^z=\bs a^z \cdot (\bs e^z)\-=
\big( \bs a + \Upsilon(z) \big) \cdot \bs e\- z^{-2} 
=
z^{-2} \big(q + \Upsilon(z) \cdot \bs e\- \big)
\rdefeq 
z^{-2} \big(q + \b\Upsilon(z) \big). 
\end{align}
This translates, in matrix form, as the $\H_0$-transformation law for $\bs u_1$:
\begin{align}
\label{H_0-trsf-u_1}
\bs u_1^{\gamma_0}= \gamma_0\- \bs u_1 \,\b C(z) 
= 
\begin{pmatrix}
 z\- &0 \\ 0 & z   
\end{pmatrix}
\begin{pmatrix}
 1 &0 \\ q & 1   
\end{pmatrix}
\begin{pmatrix}
 z\- &0 \\[0.5mm]\, z\- \b\Upsilon(z) & z   
\end{pmatrix}.
\end{align}
For most computations, it will be convenient to write $\gamma_0$ as $Z(z)$, as a direct extension of this notation will be useful. 

\noindent Case in point,  $\b C(z)$ can be written as 
\begin{align}
\label{z-cocycle}
\b C(z)= \b \ell(z) Z(z) \defeq 
\begin{pmatrix}
    1 & 0 \\ \b\Upsilon(z) & 1
\end{pmatrix}
\begin{pmatrix}
    z\- & 0 \\ 0 & z
\end{pmatrix}, 
\end{align}
so the inverse is easily found to be,
\begin{align}
\label{z-cocycle-inverse}
\b C(z)\-= Z(z)\- \b \ell(z)\-
=\begin{pmatrix}
    z & 0 \\ 0 & z\-
\end{pmatrix}
\begin{pmatrix}
    1 & 0 \\ -\b\Upsilon(z) & 1
\end{pmatrix}
=\
\begin{pmatrix}
    z & 0 \\ -z \- \b\Upsilon(z) & z\-
\end{pmatrix}.
\end{align}
One may notice that $\b C(z)\- \neq \b C(z\-)=\b\ell(z\-)Z(z\-)=\b\ell(z)\- Z(z)\- 
= \begin{psmallmatrix}
    z\,&0 \\[.5mm] -z\, \b\Upsilon(z)\, & z\-
\end{psmallmatrix}$,
which indicates that, while
 $\b\ell(z)$ and $Z(z)$ are manifestly group morphisms ($GL(1) \rarrow GL(2)$) -- since in particular $\b\Upsilon(zz')= \d_\tau \ln (zz') \cdot \bs e\- = \d_\tau ( \ln z + \ln z')\cdot \bs e\- = \b \Upsilon(z) + \b \Upsilon(z')$, so that $\b \ell(zz')=\b \ell(z) \b\ell(z')$ -- 
 their product $\b C(z)$ is not. 
 Indeed,  one finds that
\begin{align}
\label{z-cocycle-rule-1}
\b C(zz')&=\b\ell(zz')Z(zz')
=
\b \ell(z) \b\ell(z') Z(z)Z(z')
=
\b \ell(z) Z(z) \ Z(z)\- \b\ell(z') Z(z')\, Z(z)
\rdefeq
\b C(z)\ [Z(z)\- \b C(z') Z(z)],
\end{align}
which allows to recover the formulae for both $\b C(z)\-$ and  $\b C(z\-)$ via
$\b C(zz\-)=\b C(1)=\b C(z\-z)$, since $\b C(1)=\id_2$.
So~indeed $\b C(zz')\neq \b C(z)\b C(z')$.
The object $\b C(z)$ is furthermore \emph{field-dependent}: it depends on $\upvarpi$ via $\bs e$ in $\b\Upsilon(z)$. 
We~may thus write is as 
\begin{align}
\b C(z)=\b C(\upvarpi; z)=\b C(\bs e; z).
\end{align}
It then supports the action of $\H_0$, which we find to be, since $\b\Upsilon (z')^z = \Upsilon(z')\cdot (\bs e^z)\- =  \Upsilon(z')\cdot (z^2\bs e)\- = z^{-2}\b\Upsilon(z')$:
\begin{align}
\b C(z')^z\defeq&\, \b C(\upvarpi^{\gamma_0}; z')
= \b C(\bs e^z; z') \notag \\
=&\, \b \ell(z')^z \ Z(z')^z 
= \b \ell(z')^z\ Z(z')
=
\begin{pmatrix}
    1 & 0 \\ \b\Upsilon(z')^z & 1
\end{pmatrix}
\begin{pmatrix}
    {z'}\- & 0 \\ 0 & z'
\end{pmatrix}
=
\begin{pmatrix}
    1 & 0 \\ z^{-2}\b\Upsilon(z') & 1
\end{pmatrix}
\begin{pmatrix}
    {z'}\- & 0 \\ 0 & z'
\end{pmatrix} \notag \\
=&
\begin{pmatrix}
    {z} & 0 \\ 0 & z\-
\end{pmatrix}
\begin{pmatrix}
    1 & 0 \\ \b\Upsilon(z') & 1
\end{pmatrix}
\begin{pmatrix}
    {z}\- & 0 \\ 0 & z
\end{pmatrix}
\begin{pmatrix}
    {z'}\- & 0 \\ 0 & z'
\end{pmatrix}
= 
Z(z)\- \b\ell(z') Z(z)Z(z')
=
Z(z)\- \b\ell(z') Z(z')Z(z) \notag \\[1mm]
=&\, Z(z)\- \b C(z') Z(z). 
\end{align}
Given  \eqref{z-cocycle-rule-1}, this shows that
 $\b C(z)=\b C(\upvarpi; z)$ is a \emph{1-cocycle} for $\GL(1)$,\footnote{Our situation, \eqref{z-cocycle-rule-1}, is a case of the following general fact: 
Given two group morphisms $\rho_1, \rho_2: H \rarrow G$, one may define the cocycle $c(h)=\rho_1(h)\rho_2(h)^{-1}$, such that
$c(hk)=\rho_1(hk) \rho_2(hk)^{-1}
=\rho_1(h)\rho_1(k) \rho_2(k)^{-1}\rho_2(h)^{-1}
= \rho_1(h)\  \rho_2(h)^{-1}\rho_2(h)\ \rho_1(k) \rho_2(k)^{-1}\rho_2(h)^{-1}
=c(h)\ [\rho_2(h) c(k) \rho_2(h)^{-1}]
\rdefeq c(h) \ \alpha_h[c(k)]$,
defining an action (conjugation) $\alpha$ via $\rho_2$ of $H$ on $G$. 
The same kind of structure appears in conformal Cartan and twistor geometry, whereby after a dressing operation a 1-cocycle on the Weyl group of rescaling emerges \cite{Attard-Francois2016_I, Attard-Francois2016_II, Attard_et_al2017}. 
}
satisfying the defining property
 \begin{align}
\label{z-cocycle-rule-2}
    \b C(zz')= \b C(z)\, \b C(z')^z.
 \end{align}
It follows that the $\H_0$-transformation \eqref{H_0-trsf-u_1} of the dressing field $\bs u_1$  is but an instance of proposition 2 of section~\ref{Dressing map and relational variables}. 
 So, it is immediate that the $\H_1$-invariant dressed connection $\upvarpi_1$ is a \emph{cocyclic gauge field}, transforming under $\H_0$ as
\begin{equation}
\label{H_0-trsf-upvarpi_1}
\begin{aligned}
\upvarpi_1^{\gamma_0}
&=
\b C(z)\- \upvarpi_1 \b C(z) + \b C(z)\-d\b C(z)\\
&=
\begin{pmatrix}
 0 & z^2 \uptheta \\
 z^{-2}\left( P_1 + d \b\Upsilon(z) - \b\Upsilon(z)^2 \uptheta \right) & 0
\end{pmatrix},
\end{aligned}
\end{equation}
using \eqref{varpi_1}, \eqref{z-cocycle}, and \eqref{z-cocycle-inverse} for the explicit matrix computation. 
We see that it yields the quantity 
\begin{align}
\label{Riccati-Miura-form-z}
\b R(z)=\b R(\upvarpi; z) \defeq d \b\Upsilon(z) - \b\Upsilon(z)^2 \uptheta,
\end{align}
featuring in the transformation law of the projective Schouten tensor $P_1 \mapsto z^{-2} \big(P_1 + \b R(z) \big)$.
From $(\upvarpi_1^z)^{z'}=\upvarpi_1^{zz'}$ follows
immediately 
\begin{align}
    (P_1^z)^{z'} 
    &=
    {z'}^{-2}\left( P_1^z + \b R(z') \right)
    =
    {z'}^{-2}\left( z^{-2} (P_1 + \b R(z)) + \b R(z') \right)
    =
    {z'}^{-2}z^{-2} \left( P_1 \ + \ \b R(z) + z^2 \b R(z') \right) \\
    \hookrightarrow &= P_1^{zz'} 
    =
    (zz')^{-2}\left( P_1 + \b R(zz') \right).
\end{align}
From this (and/or $(\upvarpi_1^z)^{z\-}=\upvarpi_1$)  follows
\begin{align}
\label{Ricatti-Miura-trsf}
    \b R(zz')  = \b R(z) + z^2 \b R(z')
    \quad \text{ and } \quad 
    \b R(z\-) = - z^{-2}\b R(z).
\end{align}
We may call \eqref{Riccati-Miura-form-z} a Riccati-Miura 1-form, or curvature, or yet  the Riccati-Miura transform of $\b\Upsilon(z)$, which could be called a Miura `connection'. 
This object, given its transformation properties \eqref{Ricatti-Miura-trsf}, is an \emph{Abelian} 1-cocycle for $\H_0$, taking values in the additive Abelian group $\Omega^1(M)$.
It foreshadows the Schwarzian derivative soon to appear. 
Notice how \eqref{Riccati-Miura-form-z}-\eqref{Ricatti-Miura-trsf} arise from a deeper cocyclic structure determined by \eqref{z-cocycle} and \eqref{z-cocycle-rule-2}: so it is for~the~Schwarzian. 
\medskip

Naturally, $\upvarpi_1$ also supports the action of $\Diff(M)$, which result from the action on $\upvarpi$ and $\bs u_1$: 
\begin{align}
\label{Diff-trsf-upvarpi_1}
(\upvarpi_1)^\psi \defeq (\upvarpi^\psi)^{\bs u_1^\psi}.
\end{align} 
Now, as said at the end of section \ref{Dimension one}, the bare connection $\upvarpi$ transforms via pullback $\upvarpi^\psi=\psi^* \upvarpi$. 
In components, $\upvarpi= \bs\upvarpi d\tau$, for a choice of coordinate $\{\tau\}$ on $U\subset M$, so 
$\psi^* \upvarpi = \psi^*\bs{\upvarpi}\, \psi^*d\tau
 = (\bs{\upvarpi} \circ \psi)\, J\, d\tau'
 \rdefeq \bs{\upvarpi}^\psi d\tau'$, 
 where $J=J(\psi)=\d_{\tau'} \psi$ is the Jacobian of the diffeomorphism $\psi$ s.t.\ $\psi(\tau')=\tau$.
Which give the $\Diff(M)$-transformation of the component $\bs \upvarpi^\psi= (\bs \upvarpi \circ \psi)\, J$, and similarly for the components of any 1-form. 
The $\H_1$-dressing field $\bs u_1$ has matrix component $q=\bs a \cdot \bs e\-$, so  we have  $q^\psi= \bs a^\psi \cdot (\bs e^\psi)\- = (\bs a \circ \psi) J \cdot [(\bs e \circ \psi) J]\- = (\bs a \cdot \bs e\-) \circ \psi =q \circ \psi =\psi^* q$. 
The dressing field thus transforms as matrix-valued 0-form,  $\bs u_1^\psi=\psi^* \bs u_1$. 
It follows that
\begin{align}
\label{Diff-trsf-upvarpi_1-bis}
(\upvarpi_1)^\psi 
\defeq
(\upvarpi^\psi)^{\bs u_1^\psi}
=
(\psi^*\upvarpi)^{\psi^* \bs u_1}
= \psi^* \upvarpi_1.
\end{align} 
The dressed field $\upvarpi_1$ is thus standard for $\Diff(M)$ yet cocyclic for $\H_0$: this is a case of Proposition 2 of section~\ref{Partial symmetry reduction and residual transformations of the first kind: cocyclic fields}. 

The  combined transformations \eqref{Diff-trsf-upvarpi_1-bis} and \eqref{H_0-trsf-upvarpi_1}, giving the residual $\Diff(M) \ltimes \H_0$ transformations of $\upvarpi_1$, show that we are now with dressed fields reflecting the \emph{cocyclic} geometry of the  $H_0$-subbundle ${\sf P}_0 \rarrow M$ and its  automorphism group $\Aut({\sf P}_0)$, a first-order substructure of the initial projective Cartan second-order structure ${\sf P} \rarrow M$.

\subsection{Second dressing: complete gauge invariance}\label{Dressing2}

Having achieved $\H_1$-invariance and having the cocyclic $\H_0$-residual transformations of $\varpi_1$ under control, we may now wonder if there is another field-dependent dressing field $\bs u_0$, to further reduce  the $\H_0$ gauge group. 
As a matter of fact, such a dressing field is easily identified: 
Given $\bs e^z =z^2 \bs e$ and $\bs e^r =\bs e$, the field 
\begin{align}
\label{H_0-dressing-field}
\bs u_0\defeq \bs e^{-\sfrac{1}{2}} 
\quad \text{is such that } \quad
\bs u_0^z=z\- \bs u_0
\quad \text{ and } \quad
\bs u_0^r=\bs u_0,
\end{align}
and is thus an $\H_0$-dressing field satisfying the adequate compatibility condition, i.e.\ $\H_1$-invariance so as to not spoil the invariance of $\upvarpi_1$. 
Since $\H_0\simeq\GL(1)$ is a scaling gauge group, the dressing field $\bs u_0$ is a dilaton-type field. 
To~reflect this, and for convenience, in the following we shall denote $\bs u_0=\bs u_0[\upvarpi]$ by $\bs \s$.

The compatibility condition, importantly, carries over to the \emph{cocyclic} $\H_0$-dressing field defined as
\begin{align}
\label{z-cocyclic-dressing}
\b C(\bs\s)\defeq \b\ell(\bs\s)\, Z(\bs\s) 
=
\begin{pmatrix}
    1 & 0 \\ \b\Upsilon(\bs\s) & 1
\end{pmatrix}
\begin{pmatrix}
    \bs\s\- & 0 \\ 0 & \bs\s
\end{pmatrix}
=
\begin{pmatrix}
   \bs\s\- & 0 \\[1mm]
   \bs\s\- \b\Upsilon(\bs\s) & \bs\s
\end{pmatrix},
\end{align}
since indeed $\b \Upsilon(\bs\s)=\Upsilon(\bs\s)\cdot \bs e\-$, we have $\b\Upsilon(\bs\s)^r=\Upsilon(\bs\s^r)\cdot (\bs e^r)\- = \b\Upsilon(\bs\s)$ and 
$\b\ell(\bs\s)^r = \b\ell(\bs\s)$, so that  
\begin{align}
\label{comp-cond-bis}
\b C(\bs\s)^{\gamma_1}=\b C(\bs\s)^r=\b C(\bs\s).
\end{align}
This may be seen from the alternative simplified  form 
$\b C(\bs\s)=\begin{psmallmatrix}
   \bs\s\- & 0 \\   \d\bs\s & \bs\s
\end{psmallmatrix}$, where $\d\bs\s =\d_\tau \bs\s$. 
Remark that it is a pure functional of the soldering part of the projective Cartan connection, $\b C(\bs\s)=\b C(\upvarpi; \bs\s)=\b C(\bs e; \bs\s)$.
Similarly, one checks via \eqref{z-cocyclic-dressing} the $\H_0$-transformation  $\b C(\bs\s)^z=\b\ell(\bs\s)^z\, Z(\bs\s)^z=\b\ell(\bs\s)^z\, Z(\bs\s^z)$. 
Using
$Z(\bs\s^z)=Z(z\-\bs\s)=Z(z\-)Z(\bs\s)$,
and  noticing that
$\b\Upsilon(\bs\s)^z= \Upsilon(\bs\s^z)\cdot (\bs e^z)\- = z^{-2}\b\Upsilon(z\-\bs\s)=
z^{-2}\big( \b\Upsilon(\bs\s) - \b\Upsilon(z) \big)$ -- 
same as for $q^z$, by \eqref{q-z},  interestingly --
implies 
\begin{align}
\b\ell(\bs\s)^z
&=
\begin{pmatrix}
  1 & 0 \\
  \b\Upsilon(\bs\s)^z & 1
\end{pmatrix}
=
\begin{pmatrix}
  1 & 0 \\
  z^{-2}\big( \b\Upsilon(\bs\s) - \b\Upsilon(z) \big) & 1
\end{pmatrix}
=
\begin{pmatrix}
   z & 0 \\ 0 & z\- 
\end{pmatrix}
\begin{pmatrix}
   1 & 0 \\ -\b\Upsilon(z) & 1 
\end{pmatrix}
\begin{pmatrix}
   1 & 0 \\ \b\Upsilon(\bs\s) & 1 
\end{pmatrix}
\begin{pmatrix}
   z\- & 0 \\ 0 & z
\end{pmatrix} \notag\\[2mm]
&=
Z(z)\- \b\ell(z)\- \b\ell(\bs\s)Z(z)
=
\b C(z)\- \b\ell(\bs\s)Z(z),
\end{align}
It follows that $\b C(\bs\s)$ satisfies the defining transformation property of a \emph{cocyclic} $\H_0$-\emph{dressing field},
\begin{align}
 \label{z-cocyclic-dressing-bis}  
 \b C(\bs\s)^{\gamma_0}=\b C(\bs\s)^z= \b C(z)\- \b C(\bs\s).
\end{align}
We therefore get the $\H_1$- and $\H_0$-invariant dressed connection, 
\begin{align}
 \label{final-dressed-connection}
 (\upvarpi_1)^{\b C(\bs\s)}
 \defeq
 \b C(\bs\s)\- \varpi_1 \b C(\bs\s) + \b C(\bs\s)\- d\b C(\bs\s)
 =
 \begin{pmatrix}
  0 & \bs \s^2 \uptheta \\
  \bs\s^{-2}\big(P_1 +\b R(\bs\s) \big) & 0
 \end{pmatrix}
 \rdefeq 
 \begin{pmatrix}
    0 & d\tau \\
    \b P & 0
 \end{pmatrix}.
\end{align}
All the  d.o.f.\ of the dressed  Cartan connection are thus now concentrated in $\b P$.
We remark that one may verify that $\b P^{\,z} =\b P$ by checking that the $\H_0$-transformation of the `dressing Riccati-Miura 1-form' $\b R(\bs\s)\defeq d\b\Upsilon(\bs\s) - \b\Upsilon(\bs\s)^2 \uptheta$ is $\b R(\bs\s)^z = z^{-2}\big( \b R(\bs\s) - \b R(z) \big)$. 
Or, conversely, one could derive the latter from the knowledge, guaranteed by the dressed field \eqref{final-dressed-connection}, that $\b P^{\,z} =\b P$.

\smallskip

As per the discussion of section \ref{Further symmetry reduction: cocyclic dressing fields}, the two dressing fields may be combined into a single one,
\begin{align}
\label{total-dressing}
\bs u = \bs u[\upvarpi]
\defeq 
\bs u_1 \b C(\bs\s) 
= \begin{pmatrix}
    \bs\s\- & 0 \\
    \bs\s\-\big(q+ \b\Upsilon(\bs\s)\big) & \bs\s
\end{pmatrix},
\end{align}
which by \eqref{u_1-dressing}-\eqref{comp-cond-bis} and \eqref{H_0-trsf-u_1}-\eqref{z-cocyclic-dressing-bis} -- the dressings defining transformations and compatibility conditions --   satisfies
\begin{equation}
\begin{aligned}
\label{total-dressing-trsf}
\bs u^{\gamma_1}&= \bs u_1^{\gamma_1} \b C(\bs\s
)^{\gamma_1}
= \gamma_1\- \bs u_1  \b C(\bs\s)
= \gamma_1\- \bs u, \\
\bs u^{\gamma_0}&= \bs u_1^{\gamma_0} \b C(\bs\s
)^{\gamma_0}
= \gamma_0\- \bs u_1 \b C(z)\ \, \b C(z)\-\b C(\bs\s)
=\gamma_0\- \bs u_1 \b C(\bs\s)
= \gamma_0\- \bs u,
\end{aligned}
\end{equation}
 making it an $\H$-dressing field. The transformation properties above can also be checked directly from the form \eqref{total-dressing} of $\bs u$, knowing the $\H_1$- and $\H_0$-transformations of $\bs\s$, $\b\Upsilon(\bs\s)$, and $q$. 
The $\H$-invariant dressed projective Cartan connection \eqref{final-dressed-connection} can thus be written as
\vspace{-1.5mm}
\begin{align}
 \label{final-dressed-connection-bis}
 \upvarpi^{\bs u}
 =
 \bs u\- \upvarpi\, \bs u + \bs u \- d\bs u
 =
 \begin{pmatrix}
    0 & d\tau \\
    \b P & 0
 \end{pmatrix}
 =
 \begin{pmatrix}
     0 & 1 \\ 
     \bar {\bs P} & 0
 \end{pmatrix} \, d\tau.
\end{align}

To~echo again the general discussion of section \ref{The Dressing Field Method and relational formulation}, we stress that \eqref{total-dressing-trsf} implies $\bs u \notin \H$, so that  $\upvarpi^{\bs u}$ is not a gauge fixing of the projective Cartan connection, nor is it an $\H$-gauge field anymore. 
Notice that the elimination of the independent d.o.f.\ in the soldering $\uptheta$, now simply $d\tau$, matches the absence of the group $\H_0$.
Using again Penrose's heuristic notation, the  gauge group $\H=\H_0\ltimes \H_1$ has `dimension' $\infty^2$, while the bare field $\upvarpi$ has a priori $\infty^3$ d.o.f., leaving $\infty^1$ `true' d.o.f.; this matches the $\infty^1$ d.o.f.\ of the $\H$-invariant dressed 1-form $\upvarpi^{\bs u} \sim \b P=\bar {\bs P}\cdot d\tau$.

Though the precise expression of $\b P$ in terms of $P_1$ and $\bs\s$, i.e.\ in terms of the bare fields $P$,  $\bs a$, and $\bs e$,  is  irrelevant going forward,
it is important to stress that there \emph{is} such an expression: 
It means that, as its notation suggests,  $\upvarpi^{\bs u}=\upvarpi^{\bs u[\upvarpi]}$ is a \emph{relational variable}, representing the $\H$-invariant relations among the d.o.f.\ of the bare Cartan connection $\upvarpi$: 
Or stating it more precisely, inspecting the precise dressing mechanics, the d.o.f.\ of $a$ dressed those of $P$, to give $P_{\!\!1}$, then the d.o.f.\ of $\uptheta$ dressed $P_1$ to give $\b P$ which is the single (physical) $\H$-invariant d.o.f.\ of 
$\upvarpi^{\bs u}$.

\medskip

Eqs.\ \eqref{final-dressed-connection}-\eqref{final-dressed-connection-bis} are one of our key results.
It reproduces the `partial gauge fixing' of the `$S\!L(2, \RR)$ gauge field' by Polyakov, eq.\ (2.1) in \cite{Polyakov1989}, where   $\uptheta \rarrow d\tau$ is heuristically interpreted having ``\emph{soldered  isotopic} [internal] \emph{space and $x$ }[here $\tau$] \emph{space}''.  
The truth behind it is that since $\upvarpi$ is a Cartan connection, $\uptheta$ is indeed a soldering form. 
A~fact independent of any gauge fixing though. 
Yet \cite{Lazzarini-Tidei2008}, which  first stressed the importance of the Cartan geometric picture (and 2nd-order frame bundles) for \cite{Polyakov1989}, still called it the `\emph{Polyakov soldering}', and  referred to the form \eqref{final-dressed-connection-bis} -- their eqs.\ (11)-(12) -- as the `\emph{natural gauge}' for $\upvarpi$.  

Obtaining  \eqref{final-dressed-connection}-\eqref{final-dressed-connection-bis} via DFM shows, given our observation above, 
that  no gauge fixing is involved,  the desired form resulting from two successive dressing operations. 
The intermediate first dressing operation is instructive in this regards, in revealing $\upvarpi_1$ to be a $\H_0$-cocyclic gauge field, and thus manifestly not a standard projective Cartan connection anymore, hence not a gauge-fixed version of $\upvarpi$. Nor can be $\upvarpi^{\bs u}=(\upvarpi_1)^{C(\bs \s)}$, consequently.

For  \cite{Polyakov1989}, what made the specific form interesting is the `\emph{geometrical surprise}' that its transformation under residual infinitesimal `internal gauge translations' constrained to preserve it, looks like the action of the Virasoro algebra 
(the central extension of the algebra of vector fields of $S^1$).\footnote{Let us note that a distinct benefit of Cartan geometry as the geometric foundation of gauge theories of gravity, is that `internal gauge translations' never arise. See e.g.\ \cite{JTF-Ravera2024review} and references therein, as well as \cite{JTF-RaveraMAG2025} for discussion of metric-affine and Poincaré gravity.}
That, for Polyakov, is a surprise since ``\emph{[i]t~is know that the Virasoro group is not a subgroup of $\widehat{S\!L}(2, \RR)$}" (the central extension of $S\!L(2, \RR)$) so that ``\emph{any attempts to constrain parameters of $\widehat{S\!L}(2, \RR)$ is not supposed to lead to Virasoro}.''\footnote{
Polyakov stresses, in addition to his `soldering' idea, that ``\emph{the key point is that the constraint (2.4)}'' (meaning the infinitesimal translation gauge parameters) ``\emph{are field-dependent}''.  }
The DFM does allow to find the $\Diff(M)$-transformation of the $\H$-invariant field $\upvarpi^{\bs u}$ from first principles, as we show next in section \ref{Cocyclic transformation under Diff(M)} -- which in turn happens to reveal the key to the true mathematical origin of the connection between the projective group $S\!L(2, \RR)$ and the Virasoro group, or algebra, as we shall see in section \ref{Relation to the Bott-Thurston and Gelfand-Fuchs 2-cocycles}.

Before considering this, let us first close this section by addressing the question of how well-defined is the dressing procedure we have been using to find \eqref{varpi_1} and/or \eqref{final-dressed-connection}-\eqref{final-dressed-connection-bis}.

\subsubsection{Well-definiteness of the dressing procedure}
\label{Well-definiteness}

The DFM-based procedure we just detailed relied on two arbitrary choices: 
The first is a \emph{choice of local section}  $\s:U \rarrow {\sf P}_{|U}$, allowing to work with a local representative $\upvarpi=\s^*\varpi \in \Omega^1(U, \LieG)$ of the global  Cartan connection $\varpi \in \Omega_\text{eq}^1({\sf P}, \LieG)$, supporting the action of the local gauge group $\H$.\footnote{The `global' gauge group $\H({\sf P})$  primarily defined on $\sf P$  is isomorphic to (is generating) the group of vertical automorphisms $\Aut_v({\sf P})$. 
An element  $\upgamma \in \H({\sf P})$  has the local representative $\gamma\defeq \s^*\upgamma \in \H$. By definition we have $\upvarpi^\gamma \defeq \s^*(\varpi^\upgamma)$.  } 
That is, it allows to work field theoretically.
The~second is a \emph{choice of local coordinate system} $\{\tau\}$ on $U\subset M$, necessary to write 1-forms in components, and needed for the constructive procedure yielding the $\upvarpi$-dependent dressing field $\bs u=\bs u[\upvarpi]$.\footnote{
We remark that, since a local section $\s$ is equivalent to a trivialisation $ {\sf P}\xrarrow{\simeq} U \times H$, 
a.k.a.\ bundle chart or bundle coordinate, both choices boil down to a choice of general coordinates on the Cartan bundle ${\sf P}$.}
One may then wonder if our procedure is well-defined and robust, i.e.\ wether the result achieved \eqref{final-dressed-connection-bis} is independent of such choices, and, if not, 
whether its dependence on them is meaningful and under control.

It is a structural feature that 
the final dressed 1-form (and relational variable) $\upvarpi^{\bs u}$ on $U \subset M$ does not depend on the choice of local section $\s$.
Being $\H$-invariant, i.e.\ invariant under (local) \emph{active gauge transformation}, it is also automatically invariant under \emph{passive gauge transformation}, i.e.\ `gluings' allowing to change local section $\s':U' \rarrow {\sf P}_{|U'}$ via $\s'=\s \h$ for $\h:U\cap U' \rarrow H$ a gluing function. 
Had we used $\upvarpi'\defeq {\s'}^* \varpi$ over $U' \subset M$, we would have extracted $\bs u =\bs u[\upvarpi'
]$, and  obtained ${\upvarpi'}^{\bs u[\upvarpi']}$ on $U'\subset M$. 
But then, since on $U\cap U'$ we have $\upvarpi' =\h\- \upvarpi \h + \h\-d\h$, it holds that   ${\upvarpi'}^{\bs u[\upvarpi']}=\upvarpi^{\bs u[\upvarpi]}$ (by the same formal reasons yielding the $\H$-invariance of $\upvarpi^{\bs u}$).
The dressed field \eqref{final-dressed-connection-bis} is thus well-defined across $M$, independently of any choice of local section. 

Let us stress that
invariance under active and passive gauge transformations are features of local representatives of \emph{basic} forms on ${\sf P}$: $\upvarpi^{\bs u}$ is thus the local field (bundle coordinate) representative of a globally (intrinsically) defined basic 1-form on ${\sf P}$.

The issue of the second choice, coordinate changes,  is fully  accounted for via transformations of the second kind discussed in section \ref{Transformations of the second kind and  physical frame covariance}. 
We could give a systematic account. 
But since  coordinate changes are closely related to $\Diff(M)$ -- the former being still sometimes called `passive diffeomorphisms', the latter then being referred to as `active diffeomorphisms' -- it would be somewhat redundant with the following section, where we derive the expected `residual' $\Diff(M)$-transformations (`of the first kind') of the 
 $\H$-invariant dressed field $\upvarpi^{\bs u}$.

\subsection{Cocyclic transformation under $\Diff(M)$: Schwarzian of diffeomorphisms}
\label{Cocyclic transformation under Diff(M)}

Remind our convention for the $\Diff(M)$ action on field space (here  differential forms) is a right action via pullback: 
We have $\psi: \tau' \mapsto \tau =\psi(\tau')$, so that 
$\psi^*: T^*_\tau M \rarrow T^*_{\tau'}M$.
The action on the 1-form basis $d\tau$ is then 
$\psi^*d\tau = d\psi = \tfrac{\d\psi}{\d\tau'} d\tau' \rdefeq J\, d\tau'$,    
where $J=J(\psi)=\d_{\tau'} \psi$ is the Jacobian of the diffeomorphism $\psi$. 
Upon iteration, with $\tau'' \mapsto \tau'=\psi'(\tau'') \mapsto \tau = \psi(\tau')=\psi \circ \psi'(\tau'')$, we have ${\psi'}^*: T^*_{\tau'}M \rarrow T^*_{\tau''}M$ and ${\psi'}^*\psi^*=(\psi \circ \psi')^*: T^*_\tau M \rarrow T^*_{\tau''}M$. 
On the basis 1-form, ${\psi'}^*\psi^*d\tau = (\psi \circ \psi')^*d\tau$ yields the well-known  property of the Jacobian (a.k.a. the `chain rule'): 
\begin{align}
\label{Jacobian-cocycle}
J(\psi \circ \psi')=[J(\psi)\circ \psi']\, J(\psi') = [{\psi'}^* J(\psi)]\, J(\psi').
\end{align}
This, importantly, 
highlights that the Jacobian  $J: \Diff(M) \rarrow C^\infty\big(M, GL(n)\big)$, $\psi \mapsto J(\psi)$, is not a simple morphism  but a \emph{crossed homomorphism} -- the bracketed term shows the morphism structure to be twisted by the action of $\Diff(M)$ on $C^\infty\big(M, GL(n)\big)$ --  i.e.\ a special case of group 1-cocycle: 
As a matter of fact, the Jacobian is the primary, fundamental, case of $\Diff(M)$-1-cocycle satisfying  \eqref{1-cocycle-general-def-diff}. 
This elementary fact will be important in what follows.
\medskip

As usual, the $\Diff(M)$-transformation of the $\H$-invariant dressed $\upvarpi^{\bs u}$ depends on that of the bare connection $\upvarpi$ and of the dressing field $\bs u=\bs u_1 \b C(\bs\s)$, or, equivalently, on that of $\upvarpi_1$ and of $C(\bs\s)$:
\begin{equation}
\label{Diff-trsf-varpi-1-generic}
\begin{aligned}
(\upvarpi^{\bs u})^\psi
&=
\big(\upvarpi^\psi\big)^{\bs u^\psi}
=
\big(\upvarpi^\psi\big)^{\bs u_1^\psi \b C(\bs\s)^\psi}. \\
\hookrightarrow\, &=
\big(\upvarpi_1^\psi\big)^{\b C(\bs\s)^\psi}.
\end{aligned}
\end{equation}
We may use the result \eqref{Diff-trsf-upvarpi_1-bis}, whereby $\upvarpi_1^\psi = \psi^* \upvarpi_1$, to get directly
\begin{align}
(\upvarpi^{\bs u})^\psi
=
(\psi^* \upvarpi_1)^{\b C(\bs\s)^\psi}.
\end{align}
The key is thus the $\Diff(M)$-transformation of the cocyclic dressing field $\b C(\bs \s)$, the computation of which is most easy  using the form given below eq.\ \eqref{comp-cond-bis},
\begin{align}
\b C(\bs\s)^\psi=\begin{pmatrix}
   (\bs\s^\psi)\- & 0 \\[1mm]   (\d\bs\s)^\psi & \bs\s^\psi
\end{pmatrix}.
\end{align}
Reminding that $\bs \s =\bs e^{-\sfrac{1}{2}}$ and using that $\bs e^\psi =(\bs e \circ \psi)\, J$, we have 
$\bs \s^\psi = (\bs e^\psi)^{-\sfrac{1}{2}}
=(\bs e^{-\sfrac{1}{2}} \circ \psi) \, J^{-\sfrac{1}{2}} \rdefeq (\bs \s \circ \psi)\, \j\-$,
where, for convenience, we define a notation for the square root of the Jacobian $J=J(\psi)$. 
From this we find 
\begin{align}
 (\d \s)^\psi = \d\left[ (\bs \s \circ \psi)\, \j\-\right]
 =
 \d (\bs \s \circ \psi) \ \j\- + (\bs \s\circ \psi) \d\j\-
 &=
 (\d\bs\s \circ\psi) \d\psi\, \j\- 
 -
 (\bs \s \circ \psi) \j^{-2} \d \j \notag\\
 &=
 (\d \bs\s \circ \psi) \j - (\bs\s \circ \psi) \j\- 
\Upsilon (\j),
\end{align}
where we have used $\d\psi =J(\psi)=J=\j^2$ and defined $\Upsilon(\j) \defeq \j\-\d\j =\d \ln \j$.
It follows that
\begin{align}
\label{Diff-trsf-cocyclic-dress-field}
\b C(\bs\s)^\psi
&=
\begin{pmatrix}
(\bs \s\- \circ \psi)\, \j & 0 \\[1mm]   (\d \bs\s \circ \psi) \j - (\bs\s \circ \psi) \j\- 
\Upsilon (\j) & (\bs \s \circ \psi)\, \j\-
\end{pmatrix}  \notag\\[1mm]
&=
\begin{pmatrix}
   \bs\s\- & 0 \\[1mm] \d\bs\s & \bs\s
\end{pmatrix}\circ \psi \ 
\begin{pmatrix}
  \j & 0 \\
  -\j\- \Upsilon(\j) & \j\-
\end{pmatrix} 
\rdefeq
\big[\b C(\s) \circ \psi \big]\, C(\j)\- 
=
\big[\psi^* \b C(\s)\big] \, C(\j),
\end{align}
where we define the map $C:\Diff(M) \rarrow C^\infty\big(M,  H\big)$ $\left(\subset C^\infty\big(M,  S\!L(2, \RR)\big)\, \right)$, $\psi \mapsto C(\j)=C\big( \j(\psi)\big)$,  with matrix form
\begin{align}
\label{Diff-cocycle}
C(\j) 
=
\begin{pmatrix}
 \j & 0 \\ 0 & \j\-   
\end{pmatrix}
\begin{pmatrix}
 1 & 0 \\ -\Upsilon(\j) & 1   
\end{pmatrix} 
\rdefeq Z(\j)\- \ell(\j)\-
=
\big(\ell(\j) Z(\j) \big)\-,
\end{align}
whose inverse is thus
$C(\j)\-
=
\ell(\j)\,Z(\j) 
=
\begin{psmallmatrix}
  1 & 0 \, \\
  \Upsilon(\j) & 1
\end{psmallmatrix}
\begin{psmallmatrix}
  \j\- & 0\, \\
  0 & \j
\end{psmallmatrix}
=
\begin{psmallmatrix}
  \j\- & 0\, \\
  \, \j\-\Upsilon(\j) & \j
\end{psmallmatrix}$.
This map is not a group morphism, $C\big(\j(\psi \circ \psi')\big)\neq C\big(\j(\psi'))\, C\big(\j(\psi)\big)$, but rather a 1-cocycle for $\Diff(M)$, 
as we now prove.
For~convenience, let us write $\j(\psi)=\j$ and $\j(\psi')=\j'$.
Then the Jacobian identity \eqref{Jacobian-cocycle} implies 
\begin{align}
\label{Z-comp-diff}
Z\big(\j(\psi \circ \psi')\big)
=
[\psi'^*Z(\j)]\, Z(\j')
=
Z(\j')\, [\psi'^*Z(\j)].
\end{align}
It also implies that 
$\Upsilon\big(\j(\psi \circ \psi')\big)=\j'^2[\psi'^* \Upsilon(\j)] + \Upsilon(\j')$, from which follows the matrix equality 
\begin{align}
\label{ell-comp-diff}
\ell \big( \j(\psi \circ \psi') \big)
=
\ell(\j')\ \,  Z(\j')[\psi'^* \ell(\j)]\,Z(\j')\-
=
C(\j')\, [\psi'^* \ell(\j)]\,Z(\j')\-.
\end{align}
Using \eqref{Z-comp-diff}-\eqref{ell-comp-diff}, we find immediately
\begin{align}
 \label{Diff-cocycle-relation}
 C \big( \j(\psi \circ \psi') \big)
 &=
 \left( \,\ell \big( \j(\psi \circ \psi') \big)\ Z\big( \j(\psi \circ \psi') \big)\,
 \right)\-
 =
 \left(\,
 C(\j') \, \psi'^* [\ell(\j)\,Z(\j)] \, \right)\-    \notag\\
 &=
 [\psi'^* C(\j)]\,  C(\j'),
\end{align}
which is an instance of the property \eqref{1-cocycle-general-def-diff}, 
 showing  $C(\j)=C\big( \j(\psi) \big)$ to be indeed  a 1-cocycle for $\Diff(M)$. 
This should not be so surprising since it is built from $\j=J^{\sfrac{1}{2}}$ which, as we noted earlier, is  the fundamental  $\Diff(M)$-1-cocycle.
For $\psi'=\psi\-$, the identity \eqref{Diff-cocycle-relation} 
yields the inverse relation $C\big(\j(\psi\-) \big) = \psi^{-1*}C\big(\j(\psi) \big)\-$.

By \eqref{Diff-trsf-cocyclic-dress-field}, the $\Diff(M)$-transformation of $\upvarpi^{\bs u}$ is
\begin{align}
\label{Diff-cocyclic-trsf-varpi-u}
(\upvarpi^{\bs u})^\psi
&=
(\psi^* \upvarpi_1)^{\b C(\bs\s)^\psi}
=
(\psi^* \upvarpi_1)^{\psi^* \b C(\s)\ \, C(\j)}
=
\Big[\psi^*\Big(\upvarpi_1^{\b C(\bs\s)}\Big)\Big]^{C(\j)}
=
\big(\psi^* \upvarpi^{\bs u} \big)^{C(\j)},
\end{align}
meaning, by  \eqref{Diff-cocycle-relation}, that the $\H$-invariant dressed field  $\upvarpi^{\bs u}$ is a \emph{cocyclic $\Diff(M)$-connection}.
Explicitly, 
\begin{equation}
\label{Diff-cocyclic-trsf-varpi-u-bis}
\begin{aligned}
(\upvarpi^{\bs u})^\psi
&=
C(\j)\- \big( \psi^* \upvarpi^{\bs u} \big)\, C(\j) + C(\j)\- d C(\j), \\[1mm]
\begin{pmatrix}
    0 & {d\tau}^{\psi} \\[1mm]
  \  \b P^{\,\psi} & 0
\end{pmatrix}
&=
\begin{pmatrix}
  0 & d\tau' \ \\[1mm]
  \ \j^2\, (\psi^*\b P) - d\Upsilon(\j) + \Upsilon(\j)^2d\tau'\  & 0 
\end{pmatrix}.
\end{aligned}
\end{equation}
Now, the transformation of the projective Schouten tensor $\b P$ features a Riccati-Miura 1-form for $\Diff(M)$,
\begin{equation}
\label{Riccati-Miura-form-diff}
\begin{aligned}
 R(J)= R(\upvarpi^{\bs u}; J) 
 \defeq&\, d \Upsilon(\j) - \Upsilon(\j)^2 d\tau' 
  =\tfrac{1}{2} \Big( d \Upsilon(J) - \tfrac{1}{2}\Upsilon(J)^2 d\tau' \Big),
\end{aligned}
\end{equation}
using $\Upsilon(\j)= \tfrac{1}{2}\Upsilon(J)$, since $\j =J^{\sfrac{1}{2}}$.
It encodes the \emph{Schwarzian derivative of the diffeomorphism} $\psi(\tau')=\tau$, with Jacobian $J = \tfrac{\d\tau}{\d\tau'}=\d_{\tau'} \psi = \dot \psi$.
Indeed, since $\Upsilon(J)= J\- \d_{\tau'} J=\frac{\dot J}{J}$, we have $\d_{\tau'} \Upsilon(J)= \frac{\ddot{J}}{J} - \left( \frac{\dot J}{J}\right)^2$, so that 
\begin{equation}
\label{Riccati-Miura-form-diff-2}
\begin{aligned}
 R(J)= 
 \tfrac{1}{2}  \Big( \d_{\tau'} \Upsilon(J) - \tfrac{1}{2} \Upsilon(J)^2\Big)\,d\tau'
 &=
 \tfrac{1}{2}  \left( 
 \frac{\ddot J}{J} - \tfrac{3}{2}\left(\frac{\dot J}{J}\right)^2
 \right)\,d\tau' \\
& =
  \tfrac{1}{2}  \left( 
 \frac{\dddot \psi}{\dot \psi} - \tfrac{3}{2}\left(\frac{\ddot \psi}{\dot \psi}\right)^2
 \right)\,d\tau'
 \rdefeq 
 \tfrac{1}{2} \text{Sch}(\psi; \tau') \, d\tau'
 =
 \tfrac{1}{2} \text{Sch}(\psi).
\end{aligned}
\end{equation}
The Riccati-Miura 1-form $R(J)$ for $\Diff(M)$  is thus  exactly the Schwarzian 1-form $\tfrac{1}{2} \text{Sch}(\psi)$ of diffeomorphisms.
The $\Diff(M)$-transformations of  $\upvarpi^{\bs u}$ then reads
\begin{equation}
\label{Diff-cocyclic-trsf-varpi-u-2}
\begin{aligned}
\big(\upvarpi^{\bs u} \big)^{\psi}
&=
 C(\j)\- \big( \psi^* \upvarpi^{\bs u} \big)\, C(\j) +  C(\j)\-d C(\j),\\[1mm]
\begin{pmatrix}
    0 & {d\tau}^{\psi} \\[1mm]
    \,{\b P}^{\,\psi} & 0
\end{pmatrix}
&=
\begin{pmatrix}
 0 &  d\tau' \ \\[1mm]
 \, \dot{\psi}\, (\psi^* \b P) - \tfrac{1}{2} \text{Sch}(\psi) & 0
\end{pmatrix}.
\end{aligned}
\end{equation}
Eqs.\ \eqref{Diff-cocyclic-trsf-varpi-u}-\eqref{Diff-cocyclic-trsf-varpi-u-2} are  one of our key results.
Writing in components, for $\b P =\b{\bs{P}}(\tau) \, d\tau$, one has $\psi^*\b P = (\b{\bs{P}}\circ \psi)\, \dot\psi d\tau'$ and  $\b P^{\,\psi} = \b{\bs{P}}^{\,\psi}\!(\tau')\, d\tau'$, so the above yields
\begin{align}
\label{Diff-trsf-Schouten}
\b{\bs{P}}^{\,\psi}\!(\tau') = \dot\psi^2 \big(\b{\bs{P}} \circ \psi\big) (\tau') -\tfrac{1}{2}\text{Sch}(\psi; \tau').
\end{align}
The first piece in the transformation shows that $\b{\bs P}(\tau)$  could be understood as the  component of a `pseudo quadratic form' $\b Q =\b{\bs P}(\tau)\, (d\tau)^2$ on $M$,  transforming under $\Diff(M)$ as 
\begin{align}
\label{Pseudo-quadratic-form}
\b Q^{\,\psi}=\b{\bs P}^{\,\psi}(\tau')\, (d\tau')^2 = \psi^*\b Q - \tfrac{1}{2} \text{Sch}(\psi ;\tau') \, (d\tau')^2.
\end{align}
This is indeed a standard viewpoint on the geometric origin of the Schwarzian, see as a $\Diff(M)$-1-cocycle with values in quadratic forms, which also relates to the the intertwining of the actions of $\Diff(M)$ and of Sturm-Liouville operators $\d_\tau^2 - \b Q$ on $\sfrac{1}{2}$-tensor densities on $M$. See e.g.\ \cite{Ovsienko-Tabachnikov2004, Ovsienko2006}. 
In section \ref{Sturm-Liouville operator and  standard tractor calculus} we will show how Sturm-Liouville operators are recovered in our approach.
For now, let us say that here we may frame the above in terms of the general fact that \emph{(cocyclic) connections form an affine space modeled on the vector space of (cocyclic) tensorial 1-forms}. 
It means, in the case at hand, that given two cocyclic (Cartan) connections $\t\upvarpi^{\bs u}$ and $\upvarpi^{\bs u}$, their difference is $\beta=\t\upvarpi^{\bs u} - \upvarpi^{\bs u} =\begin{psmallmatrix}
   0 & 0 \\ \rho & 0 
\end{psmallmatrix}
=
\begin{psmallmatrix}
   0 & 0 \\ \rho(\tau) & 0 
\end{psmallmatrix} \, d\tau
\in \Omega^1(U, C)$
transforming in a cocyclic tensorial way under $\Diff(M)$, i.e.
\begin{equation}
\label{Diff-cocyclic-tensorial-1-form}
\begin{aligned}
  \beta^{\,\psi} 
  &=
  C(\j)\- \psi^*\beta\, C(\j), \\[1mm]
\begin{pmatrix}
    0 & 0\ \\ \,\rho^\psi(\tau')\, d\tau' & 0
\end{pmatrix}
  &=
\begin{pmatrix}
    0 & 0 \ \\ \,\j^2 ( \psi^*\rho) & 0
\end{pmatrix}
=
\begin{pmatrix}
    0 & 0 \ \\ \, \dot\psi \big(\rho  \circ \psi\big)(\tau) \, \, \dot\psi\,d\tau'& 0
\end{pmatrix},
\end{aligned}
\end{equation}
 implying $\rho^\psi(\tau')=\dot{\psi}^2 \big(\rho \circ\psi\big)(\tau)$.
 It means that $\rho(\tau)$ is the component of a (true) quadratic form $Q=\rho(\tau)\, (d\tau)^2$, which in dimension 1 is equivalent to a symmetric bilinear 2-form (covariant 2-tensor)   $B=\rho(\tau) \, d\tau \otimes d\tau \in \Gamma(T^*M)$. 
The space of $\Diff(M)$-cocyclic connections \eqref{Diff-cocyclic-trsf-varpi-u-bis}-\eqref{Diff-cocyclic-trsf-varpi-u-2} is affine over the vector space of $\Diff(M)$-cocyclic tensorial 1-forms $\beta$,  isomorphic to the space of quadratic forms on $M$, and to its space of symmetric covariant 2-tensors.

In \eqref{Diff-cocyclic-trsf-varpi-u-2} one may be surprised to notice that  ${d\tau}^{\psi}= {d\tau'}$, 
instead of ${d\tau}^{\psi}=\psi^* d\tau = J(\psi) d\tau'$.
The explicit matrix computation gives: ${d\tau}^{\psi}=\j^{-2} (\psi^* d\tau)=J\- Jd\tau'=d\tau'$.
In other words, $d\tau$ 
is `invariant' under $\Diff(M)$. 
But this is actually expected: indeed $d\tau$ is the (local representative of the) soldering part of the (dressed) Cartan connection, its `invariance' is a reflection of the fact that the canonical soldering form $\theta$ on the frame bundle $LM\rarrow M$ is invariant under the group of automorphisms $\Aut(LM)$ \cite{Trautman1980}, which locally is the semi-direct product $\Diff(M)\ltimes \GL(n)$ (for us $n=1)$.
To~see this, remind that a frame at $x\in M$ is a linear map $u_{|x}: \RR^n \rarrow T_xM$,  the canonical projection is $\pi: LM \rarrow M$, $u_{|x} \mapsto x$, and its pushforward is $\pi_*: T_uLM \rarrow T_xM$.
A frame field is a section $u: M \rarrow LM$ s.t.\ $\pi\circ u=\id_M$. 
An automorphisms $\Xi \in \Aut(LM)$ by definition covers a diffeomorphisms $\psi \in \Diff(M)$ s.t.\ $\pi \circ \Xi = \psi \circ\pi$, 
from which follows $\pi_* \Xi_* = \psi_* \pi_*$,
and acts on $LM$ as $\Xi(u)\defeq u'_{|\psi(x)}=\psi_* \circ u_{|x}$.
Now, the canonical solder 1-form is by definition 
$\theta_{|u} \defeq u\-_{|x} \circ \pi_*$, where $u\-: T_xM \rarrow \RR^n$, so that $\theta \in\Omega^1(LM, \RR^n)$ (see \cite{Kob-NomI, Kobayashi1961}). 
Since $\Aut(LM)$ acts on $\Omega^\bullet(LM)$ by pullback, the soldering form transforms as $\Xi^*\theta$, and
given a vector field $\mathfrak X \in \Gamma(TLM)$ we have 
\begin{align}
 \label{Aut-inv-solder-form}   
 \Xi^*\theta_{|u}(\mathfrak X_u)
 =
 \theta_{|\Xi(u)}\big(\Xi_* \mathfrak X_{|u} \big)
\defeq
u'_{|\psi(x)} \circ \pi_* \Xi_* (\mathfrak X_{|u})
=
u_{|x}\- \circ \psi\-_* \circ \psi_* \pi_* (\mathfrak X_{|u}) 
=
u_{|x}\- \circ \pi_* (\mathfrak X_{|u}) 
\rdefeq 
\theta_{|u} (\mathfrak X_{|u}).
\end{align}
This is independent of the choice of frame $u \in LM$, proving the $\Aut(LM)$-invariance of the soldering form $\Xi^* \theta=\theta$. 
Infinitesimally, this is $\mathcal L_{\mathcal X} \theta =0$, for $\mathcal X \in \aut(LM)$ a vector field generating an $\Xi \in \Aut(LM)$.

\medskip

Iterated $\Diff(M)$-transformations are taken care of by the cocyclic structure: 
we have, by \eqref{Diff-cocyclic-trsf-varpi-u-bis},
\begin{equation}
\begin{aligned}
\left(
\big(\upvarpi^{\bs u} \big)^\psi
\right)^{\psi'}\!
&=
 C(\j')\-  \psi'^*\Big[\big(\upvarpi^{\bs u} \big)^\psi\Big]\,  C(\j') +  C(\j')\-d C(\j') \\
&=
 C(\j')\-  \psi'^*\Big[
C(\j)\- \big( \psi^* \upvarpi^{\bs u} \big)\, C(\j) + C(\j)\- d C(\j)
 \Big]\,  C(\j') +  C(\j')\-d C(\j') \\
 &=
 C(\j')\-  \psi'^*
C(\j)\- \big[\psi'^* \psi^* \upvarpi^{\bs u} \big]\, \psi'^*C(\j)\, C(\j') 
+
C(\j')\- \psi'^*
C(\j)\- d \big[ \psi'^* C(\j) \, C(\j')  \big] \\
 &=
 C\big(\j(\psi\circ\psi')\big)\- \big[ (\psi\circ\psi')^*\upvarpi^{\bs u}\big] \ C\big(\j(\psi\circ\psi')\big)  
 +
 C\big(\j(\psi\circ\psi')\big)\- d C\big(\j(\psi\circ\psi')\big) \\
 &=
 \big(\upvarpi^{\bs u} \big)^{\psi\circ\psi'},
\end{aligned}
\end{equation}
where the cocyclic property  \eqref{Diff-cocycle-relation} is essential. 
This shows that the action of $\Diff(M)$ on $\upvarpi^{\bs u}$ is indeed a right action. 
Explicit matrix results are, by \eqref{Diff-cocyclic-trsf-varpi-u-bis} and \eqref{Riccati-Miura-form-diff}, on the one hand, 
\begin{align}
\big(\upvarpi^{\bs u} \big)^{\psi\circ\psi'}
=
 C\big(\j(\psi\circ\psi')\big)\- \Big[ (\psi\circ\psi')^* \upvarpi^{\bs u} + d \Big] C\big(\j(\psi\circ\psi')\big)
=
\begin{pmatrix}
 0 & d\tau'' \ \\[1mm]
 \, J(\psi \circ \psi') \big[(\psi\circ \psi ')^*\b P \big]- R \big(J(\psi \circ \psi') \big) & 0
\end{pmatrix},
\end{align}
and, on the other hand,
\begin{equation}
\begin{aligned}
\left(
\big(\upvarpi^{\bs u} \big)^\psi
\right)^{\psi'}
=
 C(\j')\-  \psi'^*\Big[\big(\upvarpi^{\bs u} \big)^\psi\Big]\,  C(\j') +  C(\j')\-d C(\j')
&=
\begin{pmatrix}
 0 & J' \, \psi'^*(d\tau^\psi) \ \\[1mm]
 \, J' \,\psi'^*(\b P^{\,\psi}) - R(J')\,  & 0
\end{pmatrix}\\
&=
\begin{pmatrix}
 0 & J'\psi'^*\big( J\, \psi^* d\tau) \ \\[1mm]
 \, J' \,\psi'^*\big[J\, (\psi^*\b P) - R(J)\big] - R(J')\,  & 0
\end{pmatrix}.
\end{aligned}
\end{equation}
This shows that, as one might expect, the  Riccati-Miura 1-form is a 1-cocycle for $\Diff(M)$ with values in $\Omega^1(M)$ seen as an (additive) Abelian group.  
 So is, by \eqref{Riccati-Miura-form-diff-2}, the Schwarzian 1-form:
\begin{align}
 \label{RM-form-JJ'-Schw}
R \big(J(\psi \circ \psi') \big)
=
R(J') + J'\, \psi'^* R(J)
\qquad  \Rightarrow  \qquad 
\text{Sch}(\psi \circ \psi') = \text{Sch}(\psi') + \dot{\psi'}^{\,2}\, \text{Sch}(\psi)\circ \psi'.
\end{align}
The  special case $R\big(J(\psi\circ \psi\-) \big)=0$, also arising from $\big(
\big(\upvarpi^{\bs u} \big)^\psi 
\big)^{\psi\-}\!=\upvarpi^{\bs u}$,
gives the relation for the inverse,
\begin{equation} 
\label{RM-form-JJ'-Schw-inverse}
\begin{aligned}
 R\big(J(\psi\-)\big)&
 =
 - J(\psi\-)\,  \psi^{-1*} R\big(J(\psi) \big)
\qquad  \Rightarrow  \qquad 
\text{Sch}(\psi\-) 
=
- \big[\,{\dot \psi}^{\,-2}\, \text{Sch}(\psi)\, \big]  \circ \psi\-.\\
&= -\psi^{-1*} \big[\, J(\psi)\- R\big(J(\psi) \big)\, \big]
\end{aligned}
\end{equation}
The fact that \eqref{RM-form-JJ'-Schw}-\eqref{RM-form-JJ'-Schw-inverse} arise, through \eqref{Diff-cocyclic-trsf-varpi-u-bis}-\eqref{Diff-cocyclic-trsf-varpi-u-2}, from the  $\Diff(M)$ 1-cocycle  \eqref{Diff-cocycle}, satisfying \eqref{Diff-cocycle-relation}, may be encapsulated by the slogan  that ``$C(\j)$ is the `square root' of  $\text{Sch}(\psi)$".
It is only a loose way of speaking of course. 
\medskip

\paragraph{Linearization and $\diff(M)$ transformations:}

The linearization of the Jacobian $\Diff(M)$-1-cocycle 
\eqref{Jacobian-cocycle} is  the fundamental $\diff(M)$-1-cocycle 
$\t a : \diff(M) \rarrow \ C^\infty\big(M, \gl(n)\,\big)$, $X \mapsto \t a(X)=\partial \bs X$, for  $X =\tfrac{d}{ds} \psi_s\big|_{s=0} \in \diff(M)$ the vector field generating the diffeomorphism $\psi_s$ s.t.\ $\psi_{s=0}=\id_M$, which  as a derivation of the algebra of functions  $C^\infty(M)$ is in components $X=\bs X^\mu\d_\mu=\bs X\d$. 
Using that $[X, X'] = \big(\bs{X} \d\, \bs{Y} - \bs{Y} \d \, \bs X \ \big)\partial$, it is easily verified that $\t a(X)$ indeed satisfies the defining 1-cocycle property \eqref{1-cocycle-general-def-diff-Lie}:
$\t a([X, X']) 
= \bs X\d\, \t a(X') - \bs{X}'\d \, \t a(X) 
-[\t a(X), \t a(X')]$.
Specializing to  1 dimension we have $X=\bs X(\tau)\d_\tau=\bs X\d$, and  $\t a(X)=\partial \bs X = \dot X$. 

The latter is involved in the linearization  of $C(\j)$: 
for
$\j_s=J_s^{\sfrac{1}{2}} = \dot{(\psi_s)}^{\sfrac{1}{2}}$ s.t.\ $\j_{0}=1$, giving $\Upsilon(\j_0)=0$, 
we have $\tfrac{d}{ds} \j_s\big|_{s=0}= \tfrac{1}{2} \dot{\bs X}$, 
and 
$\tfrac{d}{ds} \Upsilon(\j_s)\big|_{s=0}=\tfrac{d}{ds}\,  \j_s\-\d \j_s\,  \big|_{s=0}=\tfrac{1}{2}\d \dot {\bs X} =\tfrac{1}{2}\ddot X$.
We then define the non-Abelian $\diff(M)$-1-cocycle  $a: \diff(M) \rarrow C^\infty \big(M, \LieH\,\! \big)\, \left( \subset C^\infty \big(M, \sl(2, \RR)\,\! \big)\right)$ by
\begin{align}
\label{diff-cocycle}
a(X)
\defeq&\,
\tfrac{d}{ds} \, C(\j_s)\, \big|_{s=0}
=
\tfrac{d}{ds}
\begin{pmatrix}
  \j_s & 0 \\[1mm]
  -\,\j_s\-\Upsilon(\j_s) & \j_s\-
\end{pmatrix}
\big|_{s=0}\         \notag \\
=&\,
\tfrac{d}{ds}\,  Z(\j_s)\-\ell (\j_s)\- \big|_{s=0}
=
\tfrac{d}{ds}\, Z(\j_s)\- \big|_{s=0}\,  \ell (\j_0)\-  
+
Z(\j_0)\- \tfrac{d}{ds}\,  \ell (\j_s\, )\- \big|_{s=0}
=
\tfrac{1}{2}
\begin{pmatrix}
\dot{\bs X} & 0 \\ \,-\d\dot{\bs X} & 
-\dot{\bs X}   
\end{pmatrix},
\end{align}
which satisfies the defining 1-cocycle property \eqref{1-cocycle-general-def-diff-Lie},
\begin{equation}
\label{a-cocycle-rule-Diff}
\begin{aligned}
a([\bs X, \bs X'])
=
\mathfrak{L}_X \,a(\bs X') - \mathfrak{L}_{X'}\,
a(\bs X) - [a(\bs X), a(\bs X')]
= 
\bs X\d \,a(\bs X') - \bs X'\!\d\,
a(\bs X) - [a(\bs X), a(\bs X')],
\end{aligned}
\end{equation}
as can be checked by direct computation.
The infinitesimal version of \eqref{Diff-cocyclic-trsf-varpi-u-bis}, the $\diff(M)$-transformation of $\upvarpi^{\bs u}$, is given by its Lie derivative, which is thus found to be:
\begin{align}
\label{diff-transf-varpi-u}
\mathcal L_X \upvarpi^{\bs u}
=
\tfrac{d}{ds}\,  (\upvarpi^{\bs u})^{\psi_s}  \,\big|_{s=0} 
&=
\tfrac{d}{ds}\,  \psi_s^*(\upvarpi^{\bs u})  \,\big|_{s=0} 
\ - \ 
a(X)\, \upvarpi^{\bs u} + \upvarpi^{\bs u} a(x) + da(X)    \notag\\
&=
L_X \upvarpi^{\bs u} + D^{\upvarpi^{\bs u}}a(X)  \notag\\
&=
\begin{pmatrix}
  0 & L_X d\tau\,  \\ \, L_X \b P & 0  
\end{pmatrix}
+
\begin{pmatrix}
  0 & -\dot{\bs X} d\tau \,\\
  \, \dot{\bs X} \b P  -\tfrac{1}{2} d(\d \dot{\bs X}) & 0\,
\end{pmatrix} , \notag\\
\hookrightarrow\ \,
\begin{pmatrix}
    0 & \mathcal L_X d\tau\, \\
    \, \mathcal L_X \b P & 0 
\end{pmatrix}
&=
\begin{pmatrix}
 0 & 0 \, \\
\, L_X \b P + \dot{\bs X} \b P   -\tfrac{1}{2} d(\d \dot{\bs X}) & 0 \,
\end{pmatrix},
\end{align}
where $L_X \,\beta = \tfrac{d}{ds}\,  \psi_s^* \, \beta\,  \big|_{s=0}$ is the Lie derivative of a form $\beta$ along $X$, also given by the Cartan formula $L_X = \iota_X d + d\iota_X$. 
So, indeed, $L_X d\tau = d\iota_X d\tau = d {\bs X}=\d {\bs X} d\tau= \dot{\bs X} d \tau$, resulting in $\mathcal L_X d\tau =0$, i.e.\ the invariance of the soldering form, reminiscent of  \eqref{Aut-inv-solder-form}.
In components, the only non-zero entry above is
\begin{equation}
\begin{aligned}
\mathcal L_X \b P &= (\mathcal L_X  \b{\bs P})\, d\tau + \b {\bs P} \cancel{(\mathcal L_X d\tau)}  \\
\hookrightarrow&= (L_X \b{\bs P})\, d\tau + \b{\bs P} L_X d\tau 
\, + \,
\dot{\bs X} \b{\bs P}\, d\tau  - \tfrac{1}{2}\d^2 \dot{\bs X} \, d\tau
=
\iota_X d \b{\bs P}\, d\tau + 2\dot{\bs X} \b{\bs P}\, d\tau  - \tfrac{1}{2}\d^2 \dot{\bs X} \, d\tau,
\end{aligned}
\end{equation}
which gives
\begin{align}
 \label{diff-P-infinitesimal}   
 \mathcal L_X  \b{\bs P}
 =
 {\bs X}\d \b{\bs P} + 2\b{\bs P} \d {\bs X} - \tfrac{1}{2}\d^3 {\bs X}.
\end{align}
 In section  \ref{Dressed BRST structure} below, the result \eqref{diff-transf-varpi-u} will be reproduced via the dressed BRST framework of section \ref{Dressed BRST framework and dressed ghosts}.
 \smallskip
 
 Remark that  in \eqref{diff-transf-varpi-u} the term
 $\tfrac{1}{2}d\d \dot{\bs{X}} = \tfrac{1}{2}\d^3\bs{X} d\tau$ is an Abelian $\diff(M)$-1-cocycle  (with values in the additive group $\Omega^1(M)$), as it is the linearization of the Riccati-Miura/Schwarzian 1-form $R(J)=d\Upsilon(j) -\Upsilon(\j)^2d\tau' =\tfrac{1}{2}\text{Sch}(\psi)$ which is an Abelian $\Diff(M)$-1-cocycle. 
 But while the former comes entirely from the inhomogeneous term $da(X)$, the latter does not come solely from the inhomogeneous term $C(\j)\-dC(\j)$ in \eqref{Diff-cocyclic-trsf-varpi-u-2} as the term  $C(\j)\-\upvarpi^{\bs u} C(\j)$ is  contributing essentially to the quadratic term $\Upsilon(\j)^2 d\tau'$. 
 This is one reason why, having only the linear component picture, i.e.\ the infinitesimal transformation  \eqref{diff-P-infinitesimal}  of $\b P$, it would be non-trivial to `integrate' the $\diff(M)$ cocycle $\tfrac{1}{2}\d^3\bs{X}$ into the $\Diff(M)$  cocycle $R(J)=\tfrac{1}{2}\text{Sch}(\psi)$. 
 A fortiori, it would be close to impossible to recover the  non-Abelian 1-cocycle $C(\j)$, whose key role will shall stress in section \ref{Relation to the Bott-Thurston and Gelfand-Fuchs 2-cocycles}. 

The transformation \eqref{diff-P-infinitesimal} is essentially what Polyakov found in \cite{Polyakov1989}, to his surprise, as it is known to be the form of the $\Diff(M)$-transformation of the energy-momentum tensor of CFT.
Let us then comment on this next.  


\subsubsection{CFT energy-momentum tensors as cocyclic dressed projective Cartan connections}
\label{CFT energy-momentum tensors as cocyclic dressed projective Cartan connections}

Let us compare \eqref{diff-P-infinitesimal} to the  $\diff(M)$-transformation of the chiral (holomorphic) component of the energy-momentum (EM) tensor $T(z)$ in $2D$ CFT, 
where $z=x+ i t$ is the Wick rotated coordinate $x^+=x+t$ for the left branch of the lightcone of the $(1+1)$-dimensional spacetime of the CFT.  
In the CFT literature one usually  works at the linear level, deriving (via OPE computations) only  infinitesimal transformation, 
e.g.\ \cite{Nishimori-Ortiz2011} derives 
(eq.\ (6.48), p.\ 137)
\begin{align}
\label{T-CFT-infinitesimal-diff}
\delta_{\bs X} T(z) 
=
\bs X \d_z T(z) + 2 (\d_z\bs X) T(z) +\tfrac{c}{12} \d_z^3 \bs X,
\end{align}
with $\bs X$ the component of $X=\bs X(z) \partial_z\in \diff(M)$, generating vector field of an a (holomorphic) diffeomorphism $\psi$ with 
Jacobian $J$.
The parameter $c$, called the central charge (for reasons that we shall comment on in section \ref{Relation to the Bott-Thurston and Gelfand-Fuchs 2-cocycles}) depends on the field content of the CFT.
A similar relation holds for the independent component $\b T(\b z)$ on the right branch of the lightcone, with \emph{a priori} different central charge $\b c \neq c$, unless the CFT is chiral,~$\b c = c$. 

The comparison of \eqref{T-CFT-infinitesimal-diff} with \eqref{diff-P-infinitesimal} tells us that the $\H$-invariant $\Diff(M)$-cocyclic connection $\upvarpi^{\bs u}$  \eqref{Diff-cocyclic-trsf-varpi-u-bis}-\eqref{Diff-cocyclic-trsf-varpi-u-2} gives the `universal structure' for CFT EM tensors. 
This is not so surprising since the two branches of the lightcone are 1-dimensional,\footnote{Lightcones are not \emph{smooth} submanifolds but  stratified singular hypersurfaces,  their vertex being the 0-dimensional strata. The latter removed,  the punctured lightcone is, in $D>2$, a disconnected smooth submanifold with two components, the future and past (punctured) lightcones, each diffeomorphic to $\RR_{>0} \times S^{D-2}$. In $D=2$, $S^0$ has two disconnected components, so the puncture lightcone has 4 disconnected components, each isomorphic to $\RR_{>0} $. There one can thus meaningfully consider independent `left' and `right' components.} and as we observed earlier a $1D$ manifold  supports only three Cartan geometries: Euclidean, affine, and projective. 
Furthermore, in $D=1$ the conformal and projective structures are the same.  
Said otherwise, any CFT EM tensor could be understood as a `theory ($c$) -dependent' cocyclic connection $ \upvarpi_c^{\bs u}$ (`left-moving'), 
\begin{align}
 \label{dressed-connection-c}
 \upvarpi_c^{\bs u}
 =
 \begin{pmatrix}
    0 & \tfrac{-c}{6}dz \\[.5mm]
    T & 0
 \end{pmatrix}
 =
 \begin{pmatrix}
     0 & -\tfrac{c}{6} \\[.5mm]
      T(z) & 0
 \end{pmatrix} \, dz,
\end{align}
Similarly, one would define a `right-moving' cocyclic connection $\b \upvarpi^{\bs u}_{\b c}$. 
By \eqref{diff-transf-varpi-u},
its $\diff(M)$-transformation is,
\begin{align}
\label{diff-trsf-CFT-varpi-u-c}
\mathcal L_X \upvarpi^{\bs u}_c &= L_X \upvarpi^{\bs u}_c  - \tfrac{c}{6}   D^{\upvarpi^{\bs u}_c} a(X), \\[.5mm]
\begin{pmatrix}
    0 & - \tfrac{c}{6} \mathcal L_X dz\  \notag\\[.5mm]
    \, \mathcal L_X T & 0 \
\end{pmatrix}
&=
\begin{pmatrix}
 0 & 0 \, \\[.5mm]
\, L_X T + \dot{\bs X} T   +\tfrac{c}{12} d(\d \dot{\bs X}) & 0 \,
\end{pmatrix},
\end{align}
where $D^{\upvarpi^{\bs u}_c} a(X)=da(X) -\tfrac{6}{c}[\upvarpi^{\bs u}_c, a(X)]$.
This flows from the  $\Diff(M)$-transformation, adapting \eqref{Diff-cocyclic-trsf-varpi-u-bis}-\eqref{Diff-cocyclic-trsf-varpi-u-2},  
\begin{equation}
\label{Diff-cocyclic-trsf-varpi_u_c}
\begin{aligned}
\big(\upvarpi_c^{\bs u} \big)^\psi
&=
 C(\j)\- \upvarpi_c^{\bs u}\,  C(\j)  -\tfrac{c}{6}  C(\j)\-d C(\j),\\[1mm]
\begin{pmatrix}
    0 & - \tfrac{c}{6}\,dz^\psi\  \\[1mm]
    \, T^{\,\psi} & 0
\end{pmatrix}
&=
\begin{pmatrix}
 0 & -\tfrac{c}{6}\,dz' \ \\[1mm]
 \, J\,(\psi^* T)  + \tfrac{c}{6} R(J) & 0
\end{pmatrix} 
=
\begin{pmatrix}
 0 & -\tfrac{c}{6}\,dz' \ \\[1mm]
 \, \dot\psi\,(\psi^* T) + \tfrac{c}{12} \text{Sch}(\psi) & 0
\end{pmatrix},
\end{aligned}
\end{equation}
with $\j^2=J=\dot \psi$ Jacobian of  $\psi(z')=z$. 
Which yields, adapting  \eqref{Diff-trsf-Schouten}, the finite transformation of~the~EM~tensor:
\begin{align}
\label{T-CFT-Diff}
T^{\,\psi}(z') 
=
T'(z')
=\dot\psi^2 \big(T \circ \psi\big) (z') + \tfrac{c}{12}\text{Sch}(\psi; z').
\end{align}
which is precisely the expected result, as given e.g.\ by \cite{Nishimori-Ortiz2011}  
(eq.\ (6.49), p.\ 138).

As alluded to at the end of the previous section,
integrating  \eqref{T-CFT-infinitesimal-diff} into a finite transformation law for $T(z)$
is considered quite non-trivial: 
 \cite{DiFrancesco-et-al1997}, a key reference on CFT, states
``\emph{This induction is far from obvious and we shall be content in verifying it [...]}", i.e.\ showing that the linearization of \eqref{T-CFT-Diff} gives \eqref{T-CFT-infinitesimal-diff}. Mathematically, this is indeed the difficult problem of integrating  a Lie algebra cocycle into a Lie group cocycle.  
This makes one appreciates how straightforwardly \eqref{Diff-cocyclic-trsf-varpi_u_c}-\eqref{T-CFT-Diff}, \emph{then}  \eqref{diff-trsf-CFT-varpi-u-c}-\eqref{T-CFT-infinitesimal-diff}, flows from the DFM framework. 

It is intriguing to observe that in \eqref{Diff-cocyclic-trsf-varpi_u_c} above, the central charge $c$ plays a role analogous to a coupling constant $\sf g$ in gauge field theory, where one has a gauge potential $A$ gauge transforming as $A^\gamma =\gamma\- A \gamma +\tfrac{1}{\sf{g}} \gamma\-d\gamma$.\footnote{This, interestingly, resonates with the treatment of Kirillov \cite{Kirillov1982} of   the co-adjoint actions of central extensions of the infinite-dimensional groups $\Diff(S^1)$ and of the current group $C^\infty(S^1, H)$, for $H$ a Lie group. We also revisit this in section \ref{Relation to the Bott-Thurston and Gelfand-Fuchs 2-cocycles}.}
The~limit $c \rarrow 0$ shows  $\upvarpi^{\bs u}_0$ to be a $\Diff(M)$-cocyclic tensorial 1-form, like \eqref{Diff-cocyclic-tensorial-1-form}, i.e.\ a non-anomalous EM tensor transforming as $T'(z')=\dot\psi^2 \big(T \circ \psi\big)(z')$. 
This is reminiscent of the affine structure of the space of $\Diff(M)$-cocyclic connections  discussed earlier, translating here as the space of anomalous CFT EM tensors being affine over the vector space of non-anomalous EM tensors.
In the concluding section~\ref{Conclusion},
we will make additional  remarks  about the relation of our results with CFT, pertaining to our broader DFM-based program of \emph{relational quantization}. 
For~now, to conclude this section, in light of \eqref{Diff-cocycle}, \eqref{Diff-cocyclic-trsf-varpi-u-bis}, and \eqref{Diff-cocyclic-trsf-varpi-u-2}, 
we can discuss how to dress for $\Diff(M)$.

\subsubsection{Cocyclic dressing for Diff(M) and full invariance}
\label{Cocyclic dressing for Diff(M)}

Having achieved $\H$-invariance of the relational variable $\upvarpi^{\bs u}$ via the dressing field $\bs u=\bs u[\upvarpi]$, and having derived above 
its $\Diff(M)$-transformations, it is straightforward to follow the DFM and write down what a $\Diff(M)$-dressed variable $(\upvarpi^{\bs u})^{\bs \ups}=: \upvarpi^{(\bs \ups, \bs u)}$ should look like given a $\Diff(M)$-dressing field $\bs\ups$, which, together with $\bs u$, constitutes a full $(\Diff(M)\ltimes \H)$-dressing field $(\bs \ups, \bs u)$, as described extensively in \cite{JTF-Ravera2024gRGFT} and reviewed in section \ref{The Dressing Field Method and relational formulation}. 

Suppose given a dressing field for $\Diff(M)$, i.e.\ an $\H$-invariant smooth map 
\begin{align}
 \label{Diff-dressing-ups}   
 \bs\ups : N \rarrow M,
 \quad \text{s.t.} \quad
 \bs\ups^\psi := \psi\- \circ \bs\ups, 
  \quad \text{and} \quad \bs\ups^\gamma =\bs\ups.
\end{align}
For coordinate $\{\b\tau\}$ on the $1D$ manifold $N$, 
its  Jacobian  $J(\bs\ups)=\d_{\b \tau} \ups$   satisfies  $J(\bs\ups)^\gamma= J(\bs\ups)$ and, by \eqref{Jacobian-cocycle},
\begin{align}
 \label{Diff-trsf-Jacobian-ups}
 J(\bs\ups)^\psi 
 \defeq 
 J(\bs\ups^\psi)
 =
 J(\psi\- \circ \bs\ups)
 =
 \big[\bs\ups^* J(\psi\-)\big]\, J(\bs\ups)
 =
 \big[\bs\ups^* \psi^{-1*}J(\psi)\-\big]\, J(\bs\ups)
=
\big[ 
(\bs\ups^\psi)^*(J(\psi)\-  
\big]\, J(\bs\ups).
\end{align}
Meaning that, as per \eqref{2nd-J-dressing-cocyclic-diff} of section \ref{Further symmetry reduction: cocyclic dressing fields},  the Jacobian $J(\bs\ups)$ is a \emph{cocyclic} $\Diff(M)$-\emph{dressing field}.
We next define 
\begin{align}
 \label{Cocyclic-diff-dressing}
 C\big( \j(\bs\ups) \big)
 \defeq
 \begin{pmatrix}
  \j(\bs\ups) & 0 \\[1mm]
  -\,\j(\bs\ups)\- \Upsilon\big( \j(\bs\ups)\big) & \j(\bs\ups)\-
 \end{pmatrix},
\end{align}
which, by the cocyclic defining property \eqref{Diff-cocycle-relation} and the inversion relation $C\big(\j(\psi\-) \big) = \psi^{-1*}C\big(\j(\psi) \big)\-$,  transforms  as 
\begin{align}
\label{Diff-trsf-cocyclic-dressing}    
C\big(\j(\bs\ups) \big)^\psi
\defeq
C\big(\j(\psi\- \circ \bs\ups) \big)
=
\bs\ups^* C\big(\j(\psi\-) \big)\, 
C\big(\j(\bs\ups) \big)
=
(\bs\ups^\psi)^* C\big(\j(\psi) \big)\-
C\big(\j(\bs\ups) \big),
\end{align}
as one may expect from \eqref{Diff-trsf-Jacobian-ups}, i.e.\ it is a \emph{cocyclic} $\Diff(M)$-\emph{dressing field}
And of course is s.t.\ $C\big(\j(\bs\ups) \big)^\gamma=C\big(\j(\bs\ups) \big)$.

We then define the dressed field $\upvarpi^{(\bs\ups, \bs u)}\defeq (\upvarpi^{\bs u})^{\bs \ups} = (\upvarpi^{\bs \ups})^{\bs u^{\bs\ups}}$: Computations analogous to those involved in  $(\upvarpi^{\bs u})^{\psi}$ yield, for $\upvarpi^{\bs\ups}\defeq\bs\ups^* \upvarpi$, that $\bs u_1^{\bs\ups}=\bs\ups^* \bs u_1$ and  $\b C(\s)^{\bs\ups}=\bs\ups^* \b C(\s)\, C\big(\j(\bs\ups)\big)$ similarly to \eqref{Diff-trsf-cocyclic-dress-field}, so that 
$\bs u^{\bs\ups}= \bs\ups^* \bs u\, C(\j(\bs\ups))\-$. 
Thus we find, explicitly,
\begin{equation}
\label{Diff-dressed-final-connection}
\begin{aligned}
\upvarpi^{(\bs\ups, \bs u)}=(\upvarpi^{\bs u})^{\bs \ups} 
&=
C\big(\j(\bs\ups)\big)\-
\left( \bs\ups^* \upvarpi^{\bs u}\right)\,C\big(\j(\bs\ups)\big) + C\big(\j(\bs\ups)\big)\- d C\big(\j(\bs\ups)\big), \\[1.5mm]
\hookrightarrow\ \, \begin{pmatrix}
0 & d\tau^{\bs\ups} \\
\b P^{\bs \ups} & 0
\end{pmatrix}
&=
\begin{pmatrix}
  0 & J(\bs\ups) (\bs\ups^*d\tau)\, \\[1mm]
  \, J(\bs\ups)\,\big(\bs\ups^* \b P \big) - R\big(J(\bs\ups) \big) & 0
\end{pmatrix}\\
&=
\begin{pmatrix}
  0 & d\b \tau \,\\[1mm]
  \,J(\bs\ups)\, \big(\bs\ups^* \b P \big) - \tfrac{1}{2}  \text{Sch}(\bs\ups) & 0
\end{pmatrix},
\end{aligned}
\end{equation}
The  $\Diff(M)$-invariance of $\upvarpi^{(\bs\ups, \bs u)}$ is clear by \eqref{Diff-trsf-cocyclic-dressing}.
The form \eqref{Diff-dressed-final-connection} illustrates the `DFM rule of thumb': it can be found using the $\Diff(M)$-transformation \eqref{Diff-cocyclic-trsf-varpi-u-bis}-\eqref{Diff-cocyclic-trsf-varpi-u-2} of $\upvarpi^{\bs u}$ and substituting $\psi$ by $\ups$. 
Writing in components, with
$\bs\ups^*\b P = (\b{\bs{P}}\circ \bs\ups)\, J(\bs\ups)\, d\b\tau$ and  $\b P^{\bs\ups} = \b{\bs{P}}^{\bs\ups}\!(\b\tau)\, d\b\tau$,  the above yields
\begin{align}
\label{Diff-dress-Schouten}
\b{\bs{P}}^{\bs\ups}\!(\b\tau) 
=
J(\bs\ups)^2 \big(\b{\bs{P}} \circ \bs\ups \big) (\b\tau) -\tfrac{1}{2}\text{Sch}(\bs\ups; \b\tau).
\end{align}
This immediately suggests, given our discussion of the previous section, that one may define a $\Diff(M)$-invariant EM tensor $T$ in CFT, encoded as the (`left-moving') dressed cocyclic connection 
\begin{equation}
\label{Diff-dressed-varpi_u_c}
\begin{aligned}
\upvarpi_c^{(\bs\ups, \bs u)}
&=
 C\big(\j(\bs\ups)\big)\-
\left( \bs\ups^* \upvarpi_c^{\bs u}\right)\,C\big(\j(\bs\ups)\big) -\tfrac{c}{6}C\big(\j(\bs\ups)\big)\- d C\big(\j(\bs\ups)\big), \\[1.5mm]
\begin{pmatrix}
    0 & - \tfrac{c}{6}\,d\tau^{\bs\ups}\  \\[1mm]
    \, T^{\bs\ups} & 0
\end{pmatrix}
&=
\begin{pmatrix}
 0 & -\tfrac{c}{6}\,d\b\tau \ \\[1mm]
 \, J(\bs\ups)\,(\bs\ups^* T)  + \tfrac{c}{6} R\big(J(\bs\ups) \big) & 0
\end{pmatrix} 
=
\begin{pmatrix}
 0 & -\tfrac{c}{6}\,d\b\tau \ \\[1mm]
 \, J(\bs\ups)\,(\bs\ups^* T)  + \tfrac{c}{12} \text{Sch}(\bs\ups) & 0
\end{pmatrix},
\end{aligned}
\end{equation}
yielding the $\Diff(M)$-invariant dressed EM tensor component
\begin{align}
\label{Diff-dress-T}
{\bs{T}}^{\bs\ups}\!(\b\tau) 
=
J(\bs\ups)^2 \big({\bs{T}} \circ \bs\ups \big) (\b\tau) + \tfrac{c}{12}\text{Sch}(\bs\ups; \b\tau).
\end{align} 
Similarly, a `right-moving' invariant dressed EM tensor is similarly defined via  $\b \upvarpi^{\bs u}_{\b c}$.\footnote{We remark that  \eqref{Diff-dress-T} reproduces (5.33) of \cite{Freidel-Kirklin2026} (up to a normalization change $c \mapsto \tfrac{-c\hbar}{2\pi}$) for their `covariantly normal ordered radiative stress tensor' on a $1D$ null ray $\mathcal I$ within a $D$-dimensional spacetime $(M, g)$. The dressing field $\bs\ups$ is called ``dressing time" and noted $X=V^{-1}$.} 

From the form \eqref{Diff-dressed-final-connection}, we notice that we obtain 
the \emph{Riccati-Miura/Schwarzian dressing 1-form}  for $\Diff(M)$,
\begin{align}
\label{RM/S-dressing-1-form-ups}
R\big(J(\bs\ups) \big) 
\defeq 
d\Upsilon\big(\j(\bs\ups) \big) - \Upsilon\big(\j(\bs\ups)\big)^2d\b\tau 
=
\tfrac{1}{2}
\left( d\Upsilon\big(J(\bs\ups) \big) - \Upsilon\big(J(\bs\ups)\big)^2d\b\tau  \right)
=
\tfrac{1}{2}\text{Sch}(\bs\ups; \b\tau)\, d\b\tau
\rdefeq 
\tfrac{1}{2}\text{Sch}(\bs\ups),
\end{align}
which, from the automatic $\Diff(M)$-invariance of $\upvarpi^{(\bs\ups, \bs u)}$, is found to
 transform under $\Diff(M)$ as
 \begin{equation}
 \label{RM/S-dressing-1-form} 
\begin{aligned}  
R\big( J(\bs\ups)\big)^\psi 
&=
R\big( J(\bs\ups)\big) - J(\bs\ups)^\psi\, (\bs\ups^\psi)^*R\big( J(\bs\ups)\big) \\
&=
R\big( J(\bs\ups)\big) - J(\bs\ups)\, (\bs\ups^\psi)^*\big[J(\psi)\- R\big( J(\bs\ups)\big) \big] \\
&= 
R\big( J(\bs\ups)\big) + J(\bs\ups)\, \bs\ups^* R\big( J(\psi\-)\big) 
=
R\big( J(\psi\- \circ \bs\ups)\big),
\end{aligned}
\end{equation}
the third line showing that the result is also checked by direct computation using \eqref{RM-form-JJ'-Schw-inverse}. 
To some extent, this could be seen as an instance of `higher dressing field': the latter is an extension of the DFM to higher-form symmetries appearing in higher gauge theory \cite{Baez-Huerta2011}. See \cite{JTF-Ravera2026-higherDFM} for the first instance of higher DFM applied to $4D$ topological BF theory, and to the reduction of its 1-form shift symmetry. 
The higher DFM indeed allows for an $n$-form 
used in the dressing procedure
to be a  functional of an $(n-1)$-form dressing field, similarly to here where the 1-form 
$R\big( J(\bs\ups)\big)$ is  defined as a functional of the 0-form dressing field $\bs\ups$.

So, given a dressing field $\bs\ups$, one obtains a fully $\big(\!\Diff(M)\ltimes \H\big)$-invariant field $\upvarpi^{(\bs\ups, \bs u)}$, \eqref{Diff-dressed-final-connection}, whose $\Diff(M)$-invariance can be understood as it being a field defined on the source space Im$\bs\ups\-$(i.e.\ $N$), not on $M$. 
It is thus integrated over $\Diff(M)$-invariant dressed regions $U^{\bs\ups}\defeq \bs\ups\-(U)$, for $U\subset M$, forming the dressed space $M^{\bs\ups}$.

\medskip
The question, of course, is which d.o.f.\ are susceptible to supply a $\Diff(M)$-dressing field $\bs\ups$. 
The $\H$-dressing field $\bs u=\bs u[\upvarpi]$ was built from $\upvarpi$'s own d.o.f., so that the $\H$-invariant field $\upvarpi^{\bs u}$ \eqref{final-dressed-connection-bis} is `self-dressed' -- which is another way to say it is a relational variable, remember our comments before section \ref{Well-definiteness}. 
But then this field, 
$
 \upvarpi^{\bs u}
 =
 \bs u\- \upvarpi\, \bs u + \bs u \- d\bs u
 =
 \begin{psmallmatrix}
    0 & d\tau \\
    \b P & 0
 \end{psmallmatrix}
$, 
s.t.\ \eqref{Diff-cocyclic-trsf-varpi-u-bis}-\eqref{Diff-cocyclic-trsf-varpi-u-2}, has manifestly no d.o.f.\ that~could supply a $\Diff(M)$-dressing field. 
So the d.o.f.\ entering $\bs \ups$ cannot come from the projective Cartan connection $\upvarpi$, it has to come from elsewhere. 

A principled approach, from the DFM standpoint, is to extract such d.o.f.\ from a geometrically or physically meaningful field.\footnote{Indeed, if it is introduced for the \emph{sole purpose} of making one's life convenient by assuming the role of a dressing field, but otherwise has no clear autonomous dynamics of its own, then we would write $\bs \ups=\ups$ to make clear that is does not depend on any original field, and call it an \emph{ad hoc} dressing field. 
Instances of \emph{ad hoc} dressing fields are the well-known Stueckelberg fields, or the so-called `edge modes' as introduced in \cite{DonnellyFreidel2016} -- see \cite{Francois2021, Francois2021_II} as well as section 5.2.5 of \cite{JTF-Ravera2024gRGFT}.
For example, we note that the ``dressing time" of \cite{Freidel-Kirklin2026} is implicitly built (via a differential equation) from a set of scalar fields $\phi^i$ and gravitational d.o.f., i.e.\ a metric ${ g}$ and possibly an independent linear connection $\Gamma$, 
so that  $\bs\ups=\bs\ups[\phi^i, {g}, \Gamma]$, in line with the DFM prescription.}
Suppose, for instance, one were to consider a theory on $M$ where, in addition to the bare field $\upvarpi$, there is an $\H$-invariant (nowhere vanishing) dynamical scalar field $\upphi \in \Omega^0(M, \RR)$,  thus transforming as $\upphi^\psi = \psi^* \upphi = \upphi \circ \psi$.
Writing $N=$ Im$\upphi$ the value (or `level') set of this field, we see that $\bs\ups \defeq \upphi\-: N \rarrow M$ is a $\Diff(M)$-dressing field. 
Then, the $\big(\!\Diff(M)\ltimes \H\big)$-invariant field $\upvarpi^{(\bs\ups, \bs u)}$ given by \eqref{Diff-dressed-final-connection} is transparently interpreted as
 the field $\upvarpi^{\bs u}$ written in the physical coordinate frame of $\upphi$ -- as is also seen from considering that a $\Diff(M)$-invariant physical dressed region is a subset of the value set of $\upphi$, $U^\upsilon \subset M^{\bs\ups}=N$.\footnote{ 
Yet another way to say it is that the  d.o.f.\ of $\upphi$ serves as (dynamical) physical frame, coordinatizing the d.o.f.\ of $\upvarpi^{\bs u}$.} 
Meanwhile, $\upphi^{\bs\ups}=\id_N$, a self-dressed field, is the scalar field’s representation of
itself in its own frame, i.e.\ at `rest'.
Then,~$\upvarpi^{(\bs\ups, \bs u)}$~is a  \emph{relational variable}:   
it represents the $\Diff(M)$-invariant \emph{relations} between the (`spatial') d.o.f.\ of $\upphi$ and $\upvarpi^{\bs u}$, thus technically implementing Einstein's point-coincidence (PC) argument \cite{JTF-Ravera-Foundation2025, Berghofer-et-al2026}.\footnote{The PC argument even stresses that the very \emph{definition} of the physical `space (manifold) of physical events'  is \emph{defined} by this invariant relational network of coincidental values of fields, here jointly represented by $\upvarpi^{(\bs\ups, \bs u)}$ and $M^{\bs\ups}$  --
the mathematical manifold $M$ being entirely unphysical (just a `scaffold'). 
So, in the absence of fields, there remains, in Einstein's words, ``\emph{absolutely} nothing, \emph{and also no ‘topological space’}", 
meaning both that ``\emph{There is
no such thing as an empty space, i.e.\ a space without field. Space-time does not claim existence on its
own, but only as a structural quality of the field}" and that  
``\emph{Physical objects [fields] are not in space, but
 [...] are spatially extended}" \cite{Einstein1952-EINRTS-3}.
}

Let us add that if the theory contains another  scalar $\upphi'$, with level set Im$\upphi'=N'$, supplying another dressing field $\bs\ups'$, then the two are connected via  $\bs\ups' = \bs\ups \circ \bs\upzeta$, with, by definition, $\bs\upzeta=\bs\upzeta[\upphi, \upphi']=\bs\ups\- \circ \bs\ups: N \rarrow N'$ mapping (relating) the level sets of the two scalars, and thus implementing a \emph{physical frame transformation}. 
In particular, since $\bs\upzeta$ has no action on $\upvarpi$, thus none on $\upvarpi^{\bs u}$, the DFM immediately prescribes that
\begin{equation}
\label{phys-frame-covariance}
\begin{aligned}
\upvarpi^{(\bs\ups', \bs u)}
=
\big[\upvarpi^{(\bs\ups, \bs u)}\big]^{\bs\upzeta}
&=
C\big(\j(\bs\upzeta)\big)\-
\left( \bs\upzeta^* \upvarpi^{(\bs \ups, \bs u)}\right)\,C\big(\j(\bs\upzeta)\big) + C\big(\j(\bs\upzeta)\big)\- d C\big(\j(\bs\upzeta)\big), \\[1.5mm]
\hookrightarrow\ \, \begin{pmatrix}
0 & d\b\tau^{\bs\upzeta} \\
\big[\b P^{\bs \ups}\big]^{\bs\upzeta} & 0
\end{pmatrix}
&=
\begin{pmatrix}
  0 & J(\bs\upzeta) (\bs\upzeta^*d\b\tau)\, \\[1mm]
  \, J(\bs\upzeta)\,\big(\bs\upzeta^* \b P^{\bs\ups} \big) - R\big(J(\bs\upzeta) \big) & 0 
\end{pmatrix}
=
\begin{pmatrix}
  0 & d\b \tau' \,\\[1mm]
  \,J(\bs\upzeta)\, \big(\bs\upzeta^* \b P^{\bs\ups}\big) - \tfrac{1}{2}  \text{Sch}(\bs\upzeta) & 0
\end{pmatrix},
\end{aligned}
\end{equation}
which showcases the  \emph{physical frame covariance} seen in section \ref{Transformations of the second kind and  physical frame covariance}. 
See \cite{JTF-Ravera2024gRGFT} or section 5.4 of \cite{Berghofer-et-al2026} for details.
\clearpage

The above scenario is a $1D$ version of what one may call `scalar coordinatizations in GR', all fitting the DFM framework \cite{JTF-Ravera_NoBdryPb_2025}: 
e.g.\ the Kretschmann-Komar approach \cite{Komar1958} where $\bs\ups=\bs\ups[{ g}]$, and the dressed metric field ${ g}^{\bs\ups[{g}]}$ is a case of self-dressing; or the approach of DeWitt \cite{DeWitt1960}  and Brown-Kucha\v{r} \cite{Brown-Kuchar1995}, where $\bs\ups=\bs\ups[\vphi]$, and $\vphi$ is an effective dust scalar field so that ${g}^{\bs\ups[\vphi]}$ is the metric as seen in the ``coordinate system" provided by the dust field, which is also the viewpoint of \cite{Rovelli1991, Rovelli2002b}, and one  applied e.g.\ to cosmology by \cite{Giesel-et-al2010}. 
As already mentioned at the end of section \ref{Transformations of the second kind and  physical frame covariance},
another $1D$ theory that also has an exactly analogous DFM treatment is point-particle mechanics~\cite{JTF-Ravera-MFS2026}, where $\bs\ups=\bs\ups[t]\defeq t\-$ is none other than a `clock field', and where elements like $\bs\upzeta$ implement `clock change covariance',  which also allows  to define an invariant, physical notion of (a network of) `good clocks'.

The scalars postulated above may feature in well-motivated physical models, though they are not intrinsically part of the projective Cartan geometry. 
In the next section, we focus back on a canonical structure of this geometry,  its $\H$-dressing, as well as its $\Diff(M)$-transformations. 

\subsection{Cocyclic dressed projective tractor fields...}
\label{Cocyclic dressed projective tractor fields as 1D twistors}

Strictly speaking, projective Cartan geometry is the pair $({\sf{P}, \varpi})$, and until now we have focused on the  projective Cartan connection $\varpi$, i.e.\ its local version $\upvarpi$.
Yet, the latter is not a canonical structure on ${\sf P}$, a connection on a principal bundle (generically) never is.\footnote{
The space of all Cartan connections on $\sf P$ is an affine space $\mathcal C$ modeled on the vector space $\Omega^1_\text{tens}({\sf P}, \LieG)$ of tensorial $\LieG$-valued forms on ${\sf P}$.
}
A structure canonically associated to the projective Cartan bundle ${\sf P}$ is the \emph{standard tractor bundle} $\mathcal T = {\sf P} \times_H \RR^2$, with $\RR^2$ the defining representation space of the principal group $G \supset H$. 
An~element of the space of sections $\Gamma(\mathcal{T})$ is called a (standard) \emph{tractor}. 
Tractors exist in all Cartan geometries~\cite{Cap-Slovak09}.
By a standard theorem of bundle geometry, the space of sections $\Gamma(E)$ of associated bundles $E$ with fiber $V$ is isomorphic to the space $\Omega^0_\text{tens}({\sf P}, V)$ of tensorial $V$-valued 0-forms on $\sf P$ (equivariant $V$-valued functions).
So, the space of projective tractors is equivalently defined as $\Omega^0_\text{tens}({\sf P}, \RR^2)$. 
The Cartan connection then induces a covariant derivative on tractors, $D\defeq d\, +\varpi : \Omega^0_\text{tens}({\sf P}, \RR^2) \rarrow \Omega^1_\text{tens}({\sf P}, \RR^2)$, 
the action of $\LieG$ on $\RR^2$ being implied. 

Adopting a field-theoretic perspective, 
working locally on $U\subset M$, and using the section $\upsigma: U \rarrow {\sf P}$ via which we defined $\upvarpi \defeq \upsigma^*\varpi$, the projective tractor $\sf T$ has  local representative 
${\sf t} \defeq\upsigma^*{\sf T} \in \Omega^0(U, \RR^2)$ with 
 components 
${\sf t}=\begin{psmallmatrix}
    \phi \\[.5mm] \varphi
\end{psmallmatrix}$.
Its $\H_0$- and $\H_1$-transformations are given by 
\begin{align}
\label{GT-tractor}
{\sf t}^{\gamma_0}=Z(z)\- {\sf t} 
= 
\begin{pmatrix}
z\,\phi \\[1mm] \,z\- \vphi\,
\end{pmatrix}
\quad \text{and} \quad 
{\sf t}^{\gamma_1} = \gamma_1\- {\sf t}
=
\begin{pmatrix}
\phi  \\ \, \vphi - r\phi\,
\end{pmatrix}.
\end{align}
\vspace{-2mm}
Its covariant derivative is 
\vspace{-2mm}
\begin{align}
\label{bare-cov-deriv}
D\,{\sf t} 
= 
d \,{\sf t} + \upvarpi {\sf t}
=
\begin{pmatrix}
\,  d\phi -a \phi \, +\uptheta \vphi\, \\[.5mm]
 \, d\vphi +a \vphi\, + P \phi\,
\end{pmatrix},
\end{align}
and $\H$-transforms like $\sf t$ by construction, as can be checked directly from and \eqref{GT-connection-1D} and \eqref{GT-tractor}.
Now, thanks to the work done in previous sections, it is straightforward to write down the dressings of the projective tractor field $\sf t$. 

First, using the $\H_1$-dressing $\bs u_1=\bs u_1[\upvarpi]$ given by \eqref{u_1-dressing}, we define the $\H_1$-invariant field
\begin{equation}
 \label{H_1-dressed-t}
\begin{aligned}
{\sf t}_1 \defeq&\,  {\sf t}^{\bs u_1}
 =
 \bs u_1\- {\sf t} 
 \quad \rightarrow \quad 
 \begin{pmatrix}
     \phi_1 \\ \vphi_1
 \end{pmatrix}
 =
 \begin{pmatrix}
  \, \phi \\ \vphi - q\phi  \,
 \end{pmatrix}.
\end{aligned}
\end{equation}
Is is a partially relational variable, encoding the $\H_1$-invariant relations between the d.o.f.\ of $\sf t$ and $\upvarpi$.
Since the dressing field $\bs u_1$ transforms under $\H_0$ by \eqref{H_0-trsf-u_1}, the $\H_1$-invariant field ${\sf t_1}$ is a cocyclic $\H_0$-field transforming via the 1-cocycle \eqref{z-cocycle} as
\begin{equation}
\label{H_0-trsf-t-1}
 \begin{aligned}
{{\sf t}_1}^{\!\gamma_0}
 = \b C(z)\- {\sf t}_1
 =
 \begin{pmatrix}
     z \,\phi_1 \\
     \, z\-\big(\vphi - \b\Upsilon(z)\, \phi_1 \big)\, 
 \end{pmatrix}.
 \end{aligned}   
\end{equation}
Since the dressed field $\upvarpi_1$ given by \eqref{varpi_1} is likewise a cocyclic $\H_0$-connection transforming by \eqref{H_0-trsf-upvarpi_1}, it induces a $\H_0$-cocyclic covariant derivative
\begin{equation}
\label{H-0-Cocyclic-D-on-t}
\begin{aligned}
 D_1 \, {\sf t}_1  
\defeq
d  \,{\sf t}_1  + \upvarpi_1 \, {\sf t}_1
=
\begin{pmatrix}
  d\phi_1 + \uptheta\, \vphi_1 \\[1mm]
  \, d\vphi_1 +  P_{\!1} \phi_1\,
\end{pmatrix}
\qquad \Rightarrow \quad
\big(D_1\, {\sf t}_1 \big)^{\, \gamma_0}
=
C(z)\- D_1 \, {\sf t}_1.
\end{aligned}
\end{equation}
In a gauge-theoretic language, it describes the `minimal coupling' of ${\sf t}_1$ and $\upvarpi_1$.

Next, using the cocyclic $\H_0$-dressing field $\b C(\s)$ given by \eqref{z-cocyclic-dressing} and satisfying \eqref{z-cocyclic-dressing-bis}, we  dress ${\sf t}_1$ as $\b{\sf t} \defeq ({\sf t}_1)^{\b C(\s)}$. 
And~since $\bs u_1$ and $\b C(\s)$ combine into a single $\H$-dressing field $\bs u = \bs u[\upvarpi]$ given by \eqref{total-dressing}, satisfying \eqref{total-dressing-trsf}, we can write the $\H$-invariant dressed tractor 
directly as
\begin{align}
 {\sf t}^{\,\bs u} \defeq \bs u\- {\sf t} 
 =
 \begin{pmatrix}
   \b\phi \\ \, \b\vphi\,   
 \end{pmatrix},
\end{align}
which is manifestly a relational variables: it is  $\sf t$ dressed with the d.o.f.\ of $\upvarpi$, through $\bs u$, and thus represents the $\H$-invariant relations between their respective d.o.f.\

Finally, per  section \ref{Cocyclic transformation under Diff(M)}, we easily derive the $\Diff(M)$-transformation of ${\sf t}^{\,\bs u}$.
Since the bare tractor transforms as ${\sf t}^\psi=\psi^*{\sf t}$, the $\H_1$-dressing field transforms as $\bs u_1^\psi =\psi^*\bs u_1$, and the cocyclic $\H_0$-dressing field $\b C(\s)$ transforms by \eqref{Diff-trsf-cocyclic-dress-field}, which involves the $\Diff(M)$-1-cocycle $C(\j)$ given by \eqref{Diff-cocycle} with $\j=J^{\sfrac{1}{2}}$ and $J=J(\psi)$ the Jacobian of $\psi\in \Diff(M)$, we have
\begin{align}
\label{Diff-trsf-t-u}
\big({\sf t}^{\,\bs u}\big)^\psi
=
C(\j)\- \psi^*{\sf t}^{\,\bs u}
=
\begin{pmatrix}
  \j\- & 0 \\[1mm]
  \,\j\-\Upsilon(\j) &  \j\, 
\end{pmatrix}\, \psi^*
\begin{pmatrix}
    \b\phi \\\, \b\vphi\,
\end{pmatrix}
=
\begin{pmatrix}
 \j\- \psi^* \b\phi \\[1mm]
 \, \j \, \psi^*\b\vphi +  \j\-\Upsilon(\j)\, \psi^* \b\phi\, 
\end{pmatrix},
\end{align}
which shows that  ${\sf t}^{\,\bs u}$ is a cocyclic field under $\Diff(M)$.
And indeed so is $\upvarpi^{\bs u}$,  transforming~as~\eqref{Diff-cocyclic-trsf-varpi-u-bis}-\eqref{Diff-cocyclic-trsf-varpi-u-2}, 
which then induces the $\Diff(M)$-cocyclic covariant derivative, 
\begin{equation}
\label{Diff-Cocyclic-D-on-t}
\begin{aligned}
 D^{\,\bs u} \, {\sf t}^{\,\bs u}  
\defeq
d  \,{\sf t}^{\bs u}  + \upvarpi^{\bs u} \, {\sf t}^{\,\bs u}
=
\begin{pmatrix}
  d\b\phi + d\tau\, \b\vphi  \\[1mm]
  d\b\vphi + \b P\, \b\phi
\end{pmatrix}
\qquad \Rightarrow \quad
\big(D^{\,\bs u} \, {\sf t}^{\,\bs u} \big)^{\, \psi}
=
C(\j)\- \psi^* \big(D^{\,\bs u} \, {\sf t}^{\,\bs u} \big).
\end{aligned}
\end{equation}

For the sake of completeness, suppose also given a $\Diff(M)$-dressing field $\bs\ups$.\footnote{A non \emph{ad hoc} one, e.g.\ built from a scalar $\upphi$ as in the scenario discussed at the end of section \ref{Cocyclic transformation under Diff(M)}, or like the `dressing time' of \cite{Freidel-Kirklin2026}.}
Then, using the cocyclic $\Diff(M)$-dressing field \eqref{Cocyclic-diff-dressing}, we may define the fully $(\Diff(M)\ltimes \H)$-invariant field 
\begin{equation}
\label{Full-dressing-t}
\begin{aligned}
 {\sf t}^{(\bs\ups, \bs u)}
 = 
 \big({\sf t}^{\bs u} \big)^{\bs \ups}
 \defeq &\,
 C\big(\j(\bs\ups) \big)\- \bs\ups^*{\sf t}^{\bs u}, \\
 \hookrightarrow\ \ \begin{pmatrix}
     \,\b\phi^{\bs \ups} \\
    \, \b\vphi^{\bs\ups}
 \end{pmatrix}
 =&\,\begin{pmatrix}
 \j(\bs\ups)\- \bs\ups^* \b\phi \\[1mm]
 \, \j({\bs\ups}) \, \bs\ups^*\b\vphi +  \j(\bs\ups)\-\Upsilon\big(\j(\bs\ups)\big)\, \bs\ups^* \b\phi\, 
\end{pmatrix}.
\end{aligned}
\end{equation}
The totally invariant field $\upvarpi^{(\bs\ups, \bs u)}$ given by \eqref{Diff-dressed-final-connection} induces the \emph{invariant} derivative $D^{(\bs\ups, \bs u)}\,  {\sf t}^{(\bs\ups, \bs u)}= d \,{\sf t}^{(\bs\ups, \bs u)} + \upvarpi^{(\bs\ups, \bs u)} \, {\sf t}^{(\bs\ups, \bs u)}$, which represents the `minimal coupling' between the fully relational variables ${\sf t}^{(\bs\ups, \bs u)}$ and $\upvarpi^{(\bs\ups, \bs u)}$.\footnote{As a conceptual aside: Notice that this kind of invariant  derivative between invariant fields, that the DFM yields, stress tests Rovelli's claim \cite{Rovelli2014} that gauge/local symmetries are necessary for the `coupling' of fields or subsystems; that gauge/redundant d.o.f.\ are `handles' by which such coupling is at all possible. The DFM thus precisely instantiates a suggestion by Teh \cite{Teh2015}, that invariant formulation should provide such a test for Rovelli's idea: ``\emph{Perhaps a true advance in this direction can only be achieved [...] by finding a manifestly gauge-invariant way of formulating [a] theory and its observables}.''}

Let us now get a closer look at the dressed tractor we obtained, as they  are closely related  to twistor theory, and bridge the Sturm-Liouville operator picture and projective tractor calculus.  


\subsubsection{... as $1D$ twistors} 
\label{... as $1D$ twistors}

The $\H_0$-transformation \eqref{H_0-trsf-t-1} of ${\sf t}_1$ is strikingly similar to the Weyl conformal rescaling of a (local) twistor in $4D$. 
To~remind it, a local twistor on a $4D$ conformal manifold $M$ is ${\sf Z}: M \rarrow \CC^4$, i.e.\ a bispinor ${\sf Z}=\begin{psmallmatrix}
    \omega \\ \pi
\end{psmallmatrix}$
in the fundamental representation of $S\!U(2,2)= $Spin$(2, 4)$, the spin group of the conformal group $S\!O(2, 4)$. 
Considering the Abelian group of Weyl rescaling  $\mathcal W \defeq \{z: M \rarrow \RR/\{0\}\, |\, z^{z'}=z \}$, acting on the metric field as ${ g}^{\, z} = z^2 { g}$,
the~(standard) twistor field $\mathcal W$-transforms as
\begin{equation}
 \label{Weyl-trsf-Z}
\begin{aligned}
 {\sf Z}^{\,z}& = C(z)\- {\sf Z}, \\[-.5mm]
  \hookrightarrow\ \ \begin{pmatrix}
     \omega^z \\ \pi^z
 \end{pmatrix}
 &=
 \begin{pmatrix}
  z^{\sfrac{1}{2}} & 0 \\
  \, i\, z^{-\sfrac{1}{2}} \b\Upsilon(z) & z^{-\sfrac{1}{2}} 
 \end{pmatrix}
 \begin{pmatrix}
     \omega \\ \pi
 \end{pmatrix}
 =
 \begin{pmatrix}
     z^{\sfrac{1}{2}} \omega \\
     \, z^{-\sfrac{1}{2}} \big( \pi + i \, \b\Upsilon(z) \omega \big)\,
 \end{pmatrix},
\end{aligned}
\end{equation}
with $\b \Upsilon(z)= ({\b e})\-\cdot \partial \ln z= (e\-)^{\,\mu}_{AA'}\,\partial_\mu \ln z$, with $\b e = {e^a}_\mu  \upsigma_a= {e^{\,AA'}}_{\!\mu}: M \rarrow$ Herm$(2, \CC)$ the tetrad field  mapped into Hermitian matrices via the Pauli matrices $\upsigma_a={\upsigma_a}^{AA'}$. 
The object $C(z)$ is a 1-cocycle for the Weyl group $\mathcal W$, so that twistors are cocyclic fields. 
The twistors connection 1-form 
$\b\upvarpi 
= \begin{psmallmatrix}
A^* & i \, \b\theta \\
-i\, \b P & A
\end{psmallmatrix}$ is $\su(2,2)$-valued,
with $A$ the $\sl(2, \CC)$-valued spin connection, $A^*$ its complex conjugate, while $\b\theta$ and $\b P$ are the complexified soldering form and Schouten 1-form, both Herm$(2, \CC)$-valued. 

\clearpage
The twistor connection 1-form transforms as a cocyclic connection under $\mathcal W$, via $C(z)$, and thus 
induces a covariant derivative
$D{\sf Z} = d{\sf Z} + \b \upvarpi \, {\sf Z}$,
a.k.a.\ `local twistor transport', in the terminology of Penrose-Rindler \cite{Penrose-Rindler-vol1, Penrose-Rindler-vol2}.
Twistors~are the spin  version of the  \emph{standard conformal  tractors} $\mathcal T$, that are in the fundamental representation of $S\!O(2,4)$. They obey a transformation rule under Weyl rescaling $\mathcal W$ analogous to \eqref{Weyl-trsf-Z}, and are thus cocyclic $\mathcal W$-fields. The normal conformal Cartan connection $\upvarpi$ is  $\so(2,4)$-valued, and induces the covariant derivative  $D\mathcal T= d\mathcal{T} + \upvarpi \mathcal{T}$, a.k.a.\ the `conformal tractor connection' in the terminology of \cite{Bailey-et-al94}, which details the basic idea of conformal and projective \emph{tractor calculus}. We shall come back to the latter in the next section.
As a matter of fact, it was shown in \cite{Attard-Francois2016_I, Attard-Francois2016_II} that  tractors and twistors geometries can be derived from the conformal Cartan geometry (and its spin version) via the DFM, thereby highlighting their cocyclic nature w.r.t.\ to $\mathcal W$. See also \cite{Francois2019_II}.\footnote{Comparing \eqref{Weyl-trsf-Z}, or similar in \cite{Attard-Francois2016_I, Attard-Francois2016_II}, with the twistors and conformal tractors transformations of \cite{Penrose-Rindler-vol1, Penrose-Rindler-vol2} and \cite{Bailey-et-al94}, be aware that the latter use a convention whereby the rescaled components noted with a `hat' are meant to include a conformal weight factor, e.g.\ $\hat \omega= z^{-\sfrac{1}{2}} \omega^z$ and $\hat \pi= z^{\sfrac{1}{2}} \pi^z$ for the component of $\hat {\sf Z}$, i.e.\ $\hat{\sf Z}=Z(z)\,{\sf Z}^z =\begin{psmallmatrix}
    z^{-\sfrac{1}{2}} & 0 \\ 0 & z^{\sfrac{1}{2}}
\end{psmallmatrix}\,  {\sf Z}^z$. With this convention, the transformation rules seem given  simply by a representations of $\mathcal W$, hiding the cocyclic structure: e.g.,  for a twistor, using our notations, we get  $\hat {\sf Z}= \b\ell(z)^{-1} {\sf Z}$, with $\b\ell(z)=\begin{psmallmatrix}
    1 & 0 \\[.5mm] -i\,\b\Upsilon(z) & 1
\end{psmallmatrix}$. }

Indeed, the group $\H_0\simeq \GL(1)=\mathcal{CO}(1)$ is the analogue of the group $\SL(2, \CC) \times \mathcal W$ in conformal Cartan (spin) geometry. 
By~the $\H_0$-transformation of $\varpi_1$, given by \eqref{H_0-trsf-upvarpi_1}, we see that the soldering form rescales as $\uptheta^z =z^2 \uptheta$. 
Given the symmetric bilinear form $\eta$ on $\LieG_{-1}\simeq \RR$, the target space of $\uptheta$, a metric is induced on $TM$ via 
${ g}\defeq \eta \circ \uptheta$, i.e.\ ${g}(X, Y)\defeq \eta\big(\uptheta(X), \uptheta(Y) \big)$, but it rescales under the action of $\H_0$ as ${g}^z = z^4 {g}$. So $\upvarpi_1$ induces a `conformal' metric. 
Comparing  with  standard conformal transformations, we see that the projective rescaling is the square of the usual conformal rescaling, so the match between \eqref{H_0-trsf-t-1} and \eqref{Weyl-trsf-Z} is almost perfect. 

Interestingly, the $\Diff(M)$-transformation \eqref{Diff-trsf-t-u}  of ${\sf t}^{\bs u}$ also has a striking resemblance to \eqref{Weyl-trsf-Z}. 
We may remark that since $\upvarpi^{\bs u}$ is $\H$-invariant, its soldering part $d\tau$ induces an $\H$-invariant metric $\b {g} =\eta \circ d\tau$, which is the `canonical' (or natural) choice of metric on $M$.
Yet,  the $\Diff(M)$-transformation \eqref{Diff-cocyclic-trsf-varpi-u-bis}-\eqref{Diff-cocyclic-trsf-varpi-u-2}, of $\upvarpi^{\bs u}$,  
 yields $d\tau^\psi =d\tau'$, so that since $\psi^*d\tau= J\, d\tau'$ by definition of the Jacobian $J=J(\psi)$, the  $\Diff(M)$-transformation of the metric is $\b{g}^\psi=\eta \circ d\tau'= J^{-2} \, \psi^*\b{g}$.  
This shows indeed that, as expected in $1D$, every diffeomorphism is conformal and the Jacobian $J$ plays the role of a Weyl conformal rescaling $z$, and $\j\- =J^{-\sfrac{1}{2}}$ in \eqref{Diff-trsf-t-u} matches  the weighted rescaling $z^{\sfrac{1}{2}}$ in \eqref{Weyl-trsf-Z}.

Given the above, one may suggest that the dressed projective tractors ${\sf t}^{\,\bs u}$ are 1-dimensional twistors, 
and that correspondingly the dressed projective Cartan connection $\upvarpi^{\bs u}$ is a $1D$ twistor connection, with the induced covariant derivative \eqref{Diff-Cocyclic-D-on-t} seen as  a $1D$ `local twistor transport'.
Arguably, an even closer analogy would be to view ${\sf t}^{\,\bs u}$~and~$\upvarpi^{\bs u}$ 
to be  $1D$ projective tractors and projective tractor connections, respectively, \emph{precisely as understood in the framework of tractor calculus}  developed in \cite{Bailey-et-al94}. 
Which is a segue to our next section.

\subsubsection{Sturm-Liouville-Hill operators and  standard tractor calculus}
\label{Sturm-Liouville operator and  standard tractor calculus}

At the end of section \ref{Cocyclic transformation under Diff(M)}, near eq.\  \eqref{Pseudo-quadratic-form}, we mentioned the fact that a standard viewpoint on the geometric origin of the Schwarzian  is tied to the action of Sturm-Liouville-Hill operators on $\sfrac{-1}{2}$-tensorial densities on a $1D$ manifold $M$, or on $M=S^1$. 
Generally,  $\lambda$-tensor densities $\phi =\bs \phi\, (d\tau)^\lambda$ are defined by their transformation under  $\Diff(M)$; $\psi^*\phi \defeq [\bs\phi \circ \psi]\,  (\psi^*d\tau)^\lambda = [\bs\phi \circ \psi]  J(\psi)^\lambda (d\tau')^\lambda \rdefeq \bs\phi^\psi (d\tau')^\lambda$, the density transformation being often just given in component as $\bs\phi^\psi = J(\psi)^\lambda\,  \psi^* \bs\phi$ (see e.g.\ \cite{Ovsienko-Tabachnikov2004, Ovsienko2006}). 
Denoting $\mathcal{F}_\lambda$ the space of $\lambda$-tensor-densities on $M$, 
the Sturm-Liouville-Hill operator $L=\d_\tau^2 - {\sf u}$, with `potential' ${\sf u}$, is a map $L: \mathcal{F}_{-1/2} \rarrow \mathcal{F}_{3/2}$. 
The Sturm-Liouville-Hill equation is $L \bs\phi =\d_\tau^2 \bs\phi- {\sf u} \bs\phi=0$. 
The space of Sturm-Liouville-Hill operators is a $\Diff(M)$-module, $L \mapsto L^\psi =\d_{\tau'}^2 - {\sf u}^\psi$, with the transformed potential ${\sf u}^\psi = J(\psi)^2\, \psi^*{\sf u} - \tfrac{1}{2}\text{Sch}(\psi)$. 
Compare  this to the $\Diff(M)$-transformation \eqref{Diff-trsf-Schouten} of $\b{\bs P}$, and notice from \eqref{Diff-trsf-t-u} that the component $\b \phi$ of the fully dressed projective tractor $\b{\sf t}$ is a $\sfrac{-1}{2}$-density.  
It is clear then how our approach should be related to this standard viewpoint. 
The link is actually straightforwardly provided by the covariant derivative \eqref{Diff-Cocyclic-D-on-t}, simply considering covariantly constant cocyclic dressed field ${\sf t}^{\bs u}$, i.e.\ solutions to 
\begin{align}
\label{Covariantly-cst-t-u}
 D^{\,\bs u} \, {\sf t}^{\,\bs u}  
=
d  \,{\sf t}^{\bs u}  + \upvarpi^{\bs u} \, {\sf t}^{\,\bs u} 
=
\begin{pmatrix}
  d\b\phi + d\tau\, \b\vphi  \\[1mm]
  d\b\vphi + \b P\, \b\phi
\end{pmatrix}
=0.
\end{align}
From the first equation one gets that $\b\vphi = -\partial \b\phi = - \partial_\tau\, \b\phi$, which plugged into the second equation yields
\begin{equation}
\label{SL-equation}
d\partial \b\phi - \b{P}\, \b\vphi =0, 
\quad\text{i.e., in components,} \quad
\partial_\tau^2 \b\phi - \b{\bs P}\, \b\phi =0,
\end{equation}
which is exactly the Sturm-Liouville equation, with potential ${\sf u}=\b{\bs P}$ the (dressed) projective Schouten tensor. 
Thus, solutions of the Sturm-Liouville equation are exactly covariantly constant dressed projective tractors ${\sf t}^{\bs u}$. 

We observe that this is the exact inverse of the construction of standard conformal and projective tractor
calculi developed by \cite{Bailey-et-al94}, or in the construction of local twistor calculus by \cite{Penrose-Rindler-vol1, Penrose-Rindler-vol2}. 
There, one starts with a $2^{\text{nd}}$-order differential equation: the almost-Einstein equation in the conformal case, the twistor equation in the local twistor case, or, indeed, the above Sturm-Liouville-Hill equation in the projective case. 
One then prolongs it into a system of  $1^{\text{st}}$-order coupled differential equations by defining auxiliary variables; for the Sturm-Liouville-Hill equation, that would mean defining the auxiliary variable $\b \vphi\defeq - \partial \b\phi$, thus getting the system \eqref{Covariantly-cst-t-u}. 
Then, one interprets the multiplet of variables as a multi-component field, i.e.\ as a section of some vector bundle; a local twistor field, a `standard conformal tractor', or a `standard projective tractor'. 
One then checks how these sections change under conformal Weyl rescaling or projective transformations respectively, finding the transformation rules for twistors, standard conformal, and projective tractors. 
One then verifies that the same transformation rule applies to the  system of $1^{\text{st}}$-order equations, which allows its interpretation as a covariant derivative acting on covariantly constant sections.
By relaxing the covariant constancy constraint one simply declares that the covariant derivative acts on any section (whose components are then no longer related) changing by the same rule as their covariantly constant precursors, thereby defining a vector bundle and its covariant derivative: 
the twistor bundle and connection, the standard conformal and projective bundles and their connections. 
Sections of these bundles, we stress, are \emph{cocyclic} fields \cite{Francois2019_II} since their transformations involve 1-cocycles, as in  \eqref{Weyl-trsf-Z} for conformal twistors ${\sf Z}$, and   \eqref{Diff-trsf-t-u}  for ${\sf t}^{\, \bs u}$.

This approach of construction of vector bundles and connection by prolongation of a $2^{\text{nd}}$-order differential equation may be called a `bottom-up' approach -- though it as a natural interpretation in the global framework of higher jet bundles and higher frame bundles.
The approach that starts from the Cartan geometric picture and applies the DFM may be called a `top-down approach'. 
As already mentioned, conformal tractors and twistors were built via the DFM from conformal Cartan (spin) geometry in \cite{Attard-Francois2016_I, Attard-Francois2016_II}. 
Here we have shown that the same approach applies to $1D$ projective Cartan geometry, yielding naturally what may be called either $1D$ twistors or $1D$ `standard' projective tractors ${\sf t}^{\,\bs u}$ with their connection $\upvarpi^{\bs u}$. 
\medskip

Finally, let us observe that  \cite{Ovsienko-Tabachnikov2004, Ovsienko2006} stress that the transformations of the potential ${\sf u}$ of the Sturm-Liouville-Hill operator coincides with the expression of the coadjoint representation of the Bott-Thurston group, the central extension of the group $\Diff(S^1)$,  
so that the space of Sturm-Liouville-Hill operators and the  coadjoint representation are declared isomorphic as $\Diff(S^1)$-modules.
From \eqref{Diff-cocyclic-trsf-varpi-u-bis}-\eqref{Diff-cocyclic-trsf-varpi-u-2} and \eqref{Diff-trsf-Schouten}, we see that a more general statement is true: the space of dressed projective Cartan connection $\upvarpi^{\bs u}$ realizes the coadjoint representation of $\Diff(M)$. 
More on this in section \ref{Relation to the Bott-Thurston and Gelfand-Fuchs 2-cocycles}.
Next we turn to the dressed BRST structure associated to  
$\upvarpi^{\bs u}$ and ${\sf t}^{\,\bs u}$.

\subsection{Dressed BRST structure of the $1D$ projective Cartan geometry}
\label{Dressed BRST structure}

This section uses the framework of section \ref{Dressed BRST framework and dressed ghosts}. 
Though we could go directly to the final dressed BRST algebra resulting from the dressing by $\bs u$ (and even $\bs \ups$), to illustrate this framework and  showcase in particular the mechanics of dressing ghost fields, we shall consider in turn the dressed BRST algebras resulting from each dressing operation: first via the dressing $\bs u_1$, then via the cocyclic dressing $C(\bs u_0)=C(\bs\s)$. 
\enlargethispage{.5\baselineskip}
To begin with, the bare fields are $\upphi=\{\upvarpi, {\sf t}\}$ and satisfy a bare BRST algebra \eqref{BRST-bare}, 
\begin{equation}
\label{BRST-bare-Projective-diff}
\begin{aligned}
&s\upvarpi 
= s_{\text{\tiny{$\diff$}}} \upvarpi + s_{\text{\tiny{int}}} \upvarpi 
= L_\xi \upvarpi  \, -Dv, 
    \quad
s{\sf t} 
= s_{\text{\tiny{$\diff$}}} {\sf t} + s_{\text{\tiny{int}}} {\sf t} 
= L_\xi {\sf t}  \, -v {\sf t}, \\
&\text{and }\quad 
s(\xi, v)
= \big(s_{\text{\tiny{$\diff$}}} \xi\,, \ s_{\text{\tiny{$\diff$}}} v + s_{\text{\tiny{int}}} v \big) 
= \big( -\tfrac{1}{2}[\xi, \xi]_{\text{\tiny$\diff$}}\, , \ 
L_\xi v - \tfrac{1}{2}[v,v]_\LieH
\big),
\end{aligned}
\end{equation}
with $\Diff(M)\ltimes \H$  ghost fields $(\xi, v)$  where the projective ghost is $v= v_0 + v_1$, as $\H =\H_0 \ltimes \H_1$, with   matrix~form, 
\begin{align}
\label{proj-ghost}
v=v_0 + v_1= 
\begin{pmatrix} 
-\epsilon & 0\, \\
0  & \epsilon \,      
\end{pmatrix}
+
\begin{pmatrix} 
0& 0\, \\
\,\uprho  & 0\,      
\end{pmatrix}.
\end{align}
The operator $s_{\text{\tiny{int}}}$, s.t.\ $s_{\text{\tiny{int}}}^2\equiv0$,
thus splits as $s_{\text{\tiny{int}}}=s_0 + s_1$, with  $s_i^2\equiv0$ and $[s_0,s_1]=0$. 
The BRST $\H$-subalgebra is 
\vspace{-1mm}
\begin{equation}
\label{BRST-alg-proj-bare}
\begin{aligned}
&s_{\text{\tiny{int}}}\upvarpi = -Dv= -dv -[\upvarpi, v] 
=\begin{pmatrix}
 -d\epsilon +\uptheta \uprho & 2\epsilon \uptheta \\
\,-2\epsilon P- d\uprho -2a\uprho  & d\epsilon - \uprho\theta\,
\end{pmatrix}, 
\quad 
s_{\text{\tiny{int}}}{\sf t}=-v {\sf t} 
=\begin{pmatrix}
   \epsilon \phi \\[.5mm] 
   -\epsilon \varphi + \uprho \phi
\end{pmatrix}, \\[-1.5mm]
&\text{ and }  \ 
s_{\text{\tiny{int}}}v=-v^2
=
\begin{pmatrix}
0 & 0 \,\\ - 2\epsilon \uprho & 0\,
\end{pmatrix}.
\end{aligned}
\end{equation}
It is easily specialized to either sectors $(s_i, v_i)$, and reproduces the linear version of the $\H$-transformations \eqref{GT-connection-1D} and 
\eqref{GT-tractor} of the projective Cartan connection $\upvarpi$ and projective tractor field ${\sf t}$. 
\medskip

Now, to know the form of the BRST algebra satisfied by the $\H_1$-invariant dressed fields $\upphi_1\defeq \upphi^{\bs u_1}= \{ \upvarpi_1, {\sf t}_1 \}$, one needs only determine the BRST form of the $\Diff(M)$ and $\H_0$-residual transformations of the dressing field $\bs u_1$.  
Its  $\H_1$-transformation is known by definition to be \eqref{u_1-dressing}, while it was established below \eqref{Diff-trsf-varpi-1-generic} that $\bs u_1$ transforms as a 0-form under $\Diff(M)$, i.e.\ $\bs u_1^\psi = \psi^* \bs u_1$, and its $\H_0$-transformation is given by \eqref{H_0-trsf-u_1}. 
Its BRST transformations is
\begin{align}
 \label{BRST-u_1} 
 s\bs u_1 
 =
s_{\text{\tiny{$\diff$}}} \bs u_1  
  + 
s_{\text{\tiny{int}}} \bs u_1
 =
 s_{\text{\tiny{$\diff$}}} \bs u_1 
 + 
 s_0 \bs u_1 + s_1 \bs u_1
 =
 L_\xi \bs u_1 \, +\,\big( -v_0\bs u_1 +  \bs u \b a(\epsilon)\, \big) \ -v_1 \bs u_1, 
\end{align}
 where 
 $\b a$ is the linearization of the $\H_0$-1-cocycle $\b C(z)$ \eqref{z-cocycle}, so that $\b a(\epsilon)$ is a $\H_0$-\emph{cocyclic ghost field}
 with matrix form
 \begin{align}
 \label{BRST-z-cocycle}
\b a(\epsilon)
=
\begin{pmatrix}
   -\epsilon & 0\,\\
    \,  \d \epsilon \cdot \bs e\- & \epsilon\,
\end{pmatrix}.
\end{align}
We are thus precisely in the case \eqref{BRST-res-1s-kind-dressing-cocyclic-J} of 
Proposition 2.b  of section \ref{Dressed BRST framework and dressed ghosts}. 
It follows that the first dressed ghost is 
\begin{align}
  \label{v_1}
  \big(\,\xi\,, v^{\bs u_1} \big) 
\defeq
\big(\,\xi\,,\ \bs u_1\- v \,\bs u_1 + \bs u\- s\bs u_1  \big) 
= 
\left(\, \xi\,,\ \bs u \- (v_0 + v_1) \bs u + \bs u \- \big( -v_0\bs u +  \bs u \b a(\epsilon)\, \ -v_1 \bs u
\big)
\right)
=
\big(\, \xi\,,\ \b a (\epsilon)\,
\big),
  \end{align}
and the first dressed BRST algebra is encoding the residual $\Diff(M) \ltimes \H_0$ transformations of $\upphi^{\bs u_1}$ is
\begin{equation}
\label{BRST_1}
\begin{aligned}
&s\upvarpi_1
= s_{\text{\tiny{$\diff$}}} \upvarpi_1 + s_0 \upvarpi 
= L_\xi \upvarpi_1  \, -D_1 \b a(\epsilon), 
    \quad
s{\sf t}_1 
= s_{\text{\tiny{$\diff$}}} {\sf t}_1 + s_0 {\sf t}_1 
= L_\xi {\sf t}_1  \, -\b a(\epsilon) {\sf t}_1, \\
&\text{and }\quad 
s\big(\,\xi, \b a(\epsilon)\, \big)
= 
\big(s_{\text{\tiny{$\diff$}}} \xi\ , \ s_{\text{\tiny{$\diff$}}} \b a(\epsilon) + s_0 \,\b a(\epsilon)\, \big) 
= \big( -\tfrac{1}{2}[\xi, \xi]\, , \ 
L_\xi \b a (\epsilon) - \b a (\epsilon)^2
\big).
\end{aligned}
\end{equation}
In particular, the residual $\H_0$ BRST subalgebra straightforwardly yields
\begin{align}
\label{BRST_1-sub}
&s_0\upvarpi_1 = -D_1\b a(\epsilon)
=
-d \b a(\epsilon) -[\upvarpi_1, \b a(\epsilon)] 
=\begin{pmatrix}
 0 & 2\epsilon \uptheta\, \\
\,-2\epsilon P_1 - d(\d\epsilon\cdot \bs e\-)  & 0\,
\end{pmatrix}, 
\quad 
s_0{\sf t}_1=-\b a(\epsilon) {\sf t}_1 
=\begin{pmatrix}
   \epsilon \phi_1 \\[.5mm] 
   -\epsilon \varphi_1 + (\d\epsilon\cdot \bs e\-)  \phi_1
\end{pmatrix}, \notag \\
&\text{ and }  \quad
s_0\, \b a(\epsilon)=-\b a(\epsilon)^2
=
\begin{pmatrix}
0 & 0 \,\\ - 2\epsilon \d \epsilon \cdot \bs e\- & 0\,
\end{pmatrix}.
\end{align}
This correctly reproduces the linear version
of the 
$\H_0$-transformations of $\upvarpi_1$ \eqref{H_0-trsf-upvarpi_1} and ${\sf t_1}$ \eqref{H_0-trsf-t-1} (and thus of  $D_1{\sf t}_1$ \eqref{H-0-Cocyclic-D-on-t} by immediate extension).
In particular $d(\d\epsilon\cdot \bs e\-)$ is the BRST version of the Riccati-Miura 1-form $\b R(z)$ \eqref{Riccati-Miura-form-z}, which we noted at the end of section \ref{Cocyclic residual H_0 transformation of the first kind} is an Abelian $\H_0$-1-cocycle: likewise $d(\d\epsilon\cdot \bs e\-)$ is a Lie$\H_0$-1-cocycle with values in the Abelian group $\Omega^1(M)$. 
But notice how it arises from a deeper cocyclic structure, the cocyclic ghost $\b a(\epsilon)$ \eqref{BRST-z-cocycle},
whose  ghost relation $s_0 \,\b a (\epsilon)$ clearly encodes the defining Lie$\H_0$-1-cocycle property \eqref{1-cocycle-general-def-gauge-Lie}:
\begin{align}
\label{Lie-H_0-cocycle-prop}
\b a([\lambda, \lambda']) + \delta_\lambda \b a (\lambda') - \delta_{\lambda'} \b a (\lambda)
= 
\begin{pmatrix}
  0 & 0 \\
  -2\big(\lambda \d \lambda'  - \lambda' \d \lambda   \big)\cdot \bs e\- & 0
\end{pmatrix}
=
-\big[\b a(\lambda), \b a(\lambda')\big],
\end{align}
for $\lambda, \lambda' \in \gl(1) \simeq  \text{Lie}\H_0$, as is  checked using that $\H_0$ is  Abelian, so that $\delta_\lambda \lambda'=[\lambda' , \lambda]=0$, as well as $\delta_\lambda \bs e= -2\lambda \bs e$.  
Remark also that the cocyclic structure comes entirely here from the field-dependence of $\b a (\lambda)= \b a(\lambda; \upvarpi)=\b a(\lambda; \bs e)$. 

Comparing \eqref{proj-ghost} with \eqref{BRST-z-cocycle}-\eqref{v_1}, notice the interesting phenomenon whereby, after dressing, the $\H_1$-ghost $\uprho$ is  replaced by  the  1-jet $\d\epsilon$ of the $\H_0$-ghost. 
This clearly points towards the jet (or higher frame) bundle structure underlying the dressed geometry, and connects to our discussion in section \ref{Sturm-Liouville operator and  standard tractor calculus}.
\medskip

Next, to get the BRST algebra satisfied by the $\H$-invariant fields $\upphi^{\bs u}\defeq (\upphi_1)^{C(\bs \s)}= \{\upvarpi^{\bs u}, {\sf t}^{\bs u}\}$, one only needs to know the $\H_1$ and $\Diff(M)$ transformations of the cocyclic $\H_0$-dressing field $C(\bs \s)$, whose $\H_0$-transformation is known to be \eqref{z-cocyclic-dressing-bis}, as it should be by definition.
The $\H_1$-invariance of $C(\bs \s)$ was established by \eqref{comp-cond-bis} and ensures that the $\H_1$-invariance obtained by the first dressing operation is preserved. 
This gives the BRST transformation
\begin{align}
 \label{BRST-int-C(s)} 
 s_{\text{\tiny{int}}} C(\bs\s)
 = 
 s_0 \bs C(\bs \s) + \cancel{s_1 C(\bs \s)}
 =
 -\b a(\epsilon)\,C(\bs \s).
\end{align}
The new dressed `internal' ghost $v^{\bs u}\defeq \bs u\- v \bs u + \bs u\- s_{\text{\tiny{int}}}\bs u$, with $\bs u\defeq \bs u_1C(\bs \s)$, is then found to be
\begin{align}
\label{v_z}
v^{\bs u}
\defeq 
(v^{\bs u_1})^{C(\bs \s)}  
\defeq&\, 
 \bs C(\bs \s) \- v^{\bs u_1} C(\bs \s)  + C(\bs \s) \- s_{\text{\tiny{int}}} C(\bs \s) 
=
C(\bs \s) \- \b a(\epsilon)\, C(\bs \s) + C(\bs \s)\- \big( -\b a(\epsilon)\, C(\bs \s)
\big)=0.
\end{align}
The final dressed internal BRST subalgebra thus trivializes, encoding the $\H$-invariance of the dressed fields $\upphi^{\bs u}$:
\begin{align}
 \label{final-dressed-BRST-int}
 &s_{\text{\tiny{int}}} \upvarpi^{\bs u}
 =
 s_{\text{\tiny{int}}}\begin{pmatrix}
    0 & d\tau \\
    \b P & 0
 \end{pmatrix}
 =
 \begin{pmatrix}
     0 & 1 \\ 
    s_{\text{\tiny{int}}}  \bar {\bs P} & 0
 \end{pmatrix} \, d\tau
 =0,
 \qquad  \text{and} \qquad 
 s_{\text{\tiny{int}}} {\sf t}^{\bs u}
 =
 s_{\text{\tiny{int}}}
 \begin{pmatrix}
   \b\phi \\ \, \b\vphi\,   
 \end{pmatrix}
 =0,
\end{align}
which is an instance of \eqref{Trivial-BRST-alg}, and (neglecting $\Diff(M)$ a moment) reflects the fact that the dressing map $F_{\bs u} : \upphi  \mapsto \upphi^{\bs u}$ realizes a field-dependent coordinatization of the points of the moduli space (the $\H$-orbits) $\{\upphi\}= (\{\upvarpi\}, \{{\sf t}\}) \in \M$. 
Meanwhile the $\Diff(M)$-transformation of $C(\bs \s)$ is given by \eqref{Diff-trsf-cocyclic-dress-field}, whose  BRST version is then
\begin{align}
 \label{BRST-diff-C(s)} 
s_{\text{\tiny{$\diff$}}} C(\bs \s) 
=
L_\xi C(\bs \s) \, - C(\bs \s) \,a\big(\j(\xi)\big), 
\end{align}
with $\xi =\bs\xi(\tau) \d_\tau = \bs \xi \d$ the ghost vector field, i.e.\ the ghost of $\diff(M)$, and where $a$ is the $\diff(M)$ 1-cocycle  \eqref{diff-cocycle},  linearization of the $\Diff(M)$-1-cocycle $C(\j)$ \eqref{Diff-cocycle}, so that $a(\xi)$ is a  $\diff(M)$-\emph{cocyclic ghost field} with matrix form
\begin{align}
 \label{BRST-diff-cocycle}
 a(\xi)
=
\tfrac{1}{2}
\begin{pmatrix}
   \dot{\bs\xi}
   & 0\,\\[1mm]
    \,  -\d  \dot{\bs\xi}   & -\dot{\bs\xi}\,
\end{pmatrix}
=
\tfrac{1}{2}
\begin{pmatrix}
   \d{\bs\xi}
   & 0\,\\[1mm]
    \,  -\d^2{\bs\xi}   & -\d{\bs\xi}\,
\end{pmatrix}.
\end{align}
We are thus in a variant of the case \eqref{BRST-res-1s-kind-dressing-cocyclic-diff} of
Proposition 3.b  of section \ref{Dressed BRST framework and dressed ghosts}, or even of  \eqref{dressed-BRST-alg-for-P3}-\eqref{ghost-shift-dressing}  more generally:
we~have $b(\xi)\defeq C(\bs \s)\-\big(s_{\text{\tiny{$\diff$}}} -L_\xi \big) C(\bs \s) = a(\xi)$.
It~follows that the new complete dressed ghost is, by \eqref{ghost-shift-dressing}-\eqref{dressed-ghost-P3}, 
\begin{align}
\label{v_z_bis}
\left(\,\xi\, ,\ (v^{\bs u_1})^{C(\bs \s)} + b(\xi)\,\right) 
=
\left(\,\xi\, ,\  v^{\bs u}
 +  b(\xi)\, \right)
= 
\left(\, \xi\,,\ 0
 +   a(\xi)\,
\right)
=
\big(\, \xi\,,\  a (\xi)\,
\big).
  \end{align}
The new dressed BRST algebra encodes the residual $\Diff(M)$-transformation; per Proposition 3.b 
\eqref{dressed-BRST-alg-P3} it is
\begin{align}
\label{BRST-Diff-final}
&s_{\text{\tiny{$\diff$}}} \upvarpi^{\bs u} =L_\xi \upvarpi^{\bs u} - D^{\upvarpi^{\bs u}}\! a(\xi)
=
\begin{pmatrix}
 0 & 0 \ \, \\[1mm]
 \, L_\xi \b P + \dot{\bs \xi} \b P + \tfrac{1}{2}d\d \dot{\bs \xi} & 0\ 
\end{pmatrix},
\qquad
s_{\text{\tiny{$\diff$}}} {\sf t}^{\bs u} = L_\xi {\sf t}^{\bs u} - a(\xi)\, {\sf t}^{\bs u}
=
\begin{pmatrix}
   \,  L_\xi \b \phi -\tfrac{1}{2}\dot{\bs\xi} \b \phi \,\\[1.5mm]
   \,  L_\xi \b \vphi + \tfrac{1}{2}\dot{\bs\xi} \b\vphi  +\tfrac{1}{2} \d\dot{\bs\xi}\, \b\phi\ 
\end{pmatrix}, \notag
  \\[2mm]
&s_{\text{\tiny{$\diff$}}} \big(\xi,  a(\xi) \big)
=
\left( -\tfrac{1}{2} \big[\xi, \xi\big]_\diff \,,\ \, 
{L}_{\xi} \, a(\xi)   - \tfrac{1}{2}\big[ a(\xi),  a(\xi) \big]   \,\right), \notag \\[1mm]
&\text{with } \quad 
s_{\text{\tiny{$\diff$}}} a(\xi) = L_\xi a(\xi) -a(\xi)^2 
=
\tfrac{1}{2}
\begin{pmatrix}
    \bs\xi \d \dot{\bs\xi} & 0 \\[1mm]
   \, - \bs \xi \d (\d\dot{\bs\xi}) - \dot{\bs\xi} (\d \dot{\bs\xi})  & - \bs \xi \d \dot{\bs\xi}\, 
\end{pmatrix}
=\mathcal L_\xi a(\xi).
\end{align}
This correctly reproduces $\diff(M)$-transformations of  $\upvarpi^{\bs u}$ \eqref{diff-transf-varpi-u}, and of  ${\sf t}^{\bs u}$ \eqref{Diff-trsf-t-u} (as well as $D^{\bs u}{\sf t}^{\bs u}$ \eqref{Diff-Cocyclic-D-on-t} by  extension).

Comparing \eqref{BRST-z-cocycle}-\eqref{v_1} with  \eqref{BRST-diff-cocycle}-\eqref{v_z_bis} notice how, after the second dressing operation, the $\H_0$-ghost $\epsilon$ has been replaced by the 1-jet $\partial \xi$ of the ghost of $\Diff(M)$, 
the same way that after the first dressing the  $\H_1$-ghost $\uprho$ was replaced by the 1-jet of the $\H_0$-ghost $\epsilon$. So that the total dressing $\bs u = \bs u_1 C(\bs \s)$ replaces the $\H$-ghost $v \sim \epsilon+ \rho$ by the 1-jet and 2-jet of the $\Diff(M)$-ghost $\xi$. 
This in particular leads to $\tfrac{1}{2}d(\d \dot{\bs \xi}) =-\tfrac{1}{2} \d^3 \bs\xi d\tau$,  the BRST version of the Riccati-Miura/Schwarzian 1-form $R(J) =\tfrac{1}{2}\text{Sch}(\psi)$ which is an Abelian $\Diff(M)$-1-cocycle \eqref{Riccati-Miura-form-diff}-\eqref{Riccati-Miura-form-diff-2}, as noted around  \eqref{RM-form-JJ'-Schw}. 
Therefore, $\tfrac{1}{2}d(\d\dot{\bs \xi})$ is a $\diff(M)$-1-cocycle with values in the Abelian group $\Omega^1(M)$, arising from the deeper cocyclic structure, the cocyclic ghost $ a(\xi)$ \eqref{BRST-diff-cocycle},
whose  ghost relation $s_{\text{\tiny{$\diff$}}}  a (\bs\xi)$  encodes the defining $\diff(M)$-1-cocycle property \eqref{1-cocycle-general-def-diff-Lie}:
\begin{align}
\label{diff(M)-cocycle-prop}
-a([X, X']) + L_X a (X') - L_{X'} a (X)
= 
\tfrac{1}{2}
\begin{pmatrix}
  0 & 0 \ \,\\
 \, \dot X \d \dot Y - \dot Y \d \dot X & 0\ 
\end{pmatrix}
=
\big[a(X),  a(X')\big].
\end{align}
We highlight the  fact that the bracket above, and thus $s_{\text{\tiny{$\diff$}}}  a (\bs\xi)$, yields the (antisymmetrized) Gelfand-Fuchs 2-cocycle defining the Lie algebra centrally extending the algebra $\diff(S^1)$. 
This is yet another sign of the connection of the projective geometry with the Bott-Thurston group and  Gelfand-Fuchs-Weis algebra, which we discuss in the final next section \ref{Relation to the Bott-Thurston and Gelfand-Fuchs 2-cocycles}.
\medskip

For the sake of completeness, let us consider the dressed BRST algebra in the presence of a $\Diff(M)$-dressing field $\bs \ups$. 
The case at hand would require the common generalization of 
\eqref{dressed-BRST-alg}-\eqref{Dressed-ghost} and \eqref{dressed-BRST-alg-for-P3}-\eqref{dressed-BRST-alg-for-P3-bis}, which is  
\begin{equation}
\label{Most-general-dressed-BRST-alg-bis}
\begin{aligned}
s\upphi^{(\bs\ups, \bs u)} 
&=
L_{\xi^{\bs\ups}}\, \upphi^{(\bs\ups, \bs u)} \ 
\ +\  (-)^{deg\left(\upphi^{(\bs\ups, \bs u)}\right)} \, \alpha\big( v_{\xi^{\bs\ups}}^{\bs u} \big)\,\upphi^{(\bs\ups, \bs u)}, \\[1.5mm]
s\big(\xi^{\bs\ups},  v_{\xi^{\bs\ups}}^{\bs u}\big)
&=
\left(\,  s_{\text{\tiny{$\diff$}}} \,\xi^{\bs\ups}\, , \  s v_{\xi^{\bs\ups}}^{\bs u}\, \right)
=
\left( -\tfrac{1}{2} \big[\xi^{\bs\ups}, \xi^{\bs\ups}\big]_\diff \,,\ \, 
{L}_{\xi^{\bs\ups}} \,  v_{\xi^{\bs\ups}}^{\bs u}  - \tfrac{1}{2}\big[ v_{\xi^{\bs\ups}}^{\bs u},  v_{\xi^{\bs\ups}}^{\bs u} \big]  \,\right), 
\qquad \text{with }\quad
 v_{\xi^{\bs\ups}}^{\bs u}\defeq v^{\bs u} + b(\xi^{\bs\ups}),
\end{aligned}
\end{equation}
which trivializes for $(\bs\ups, \bs u)$ full dressing fields satisfying by definition \eqref{Def-BRST-prop-tot-dressing}. 
From above we have $v^{\bs u}\equiv0$ and $b(\xi^{\bs \ups})= a(\xi^{\bs \ups})$. 
So,  with $\bs \ups$ s.t.\ $s_{\text{\tiny{$\diff$}}} \bs\ups = -\xi \circ \bs \ups$ by hypothesis, we have indeed 
$\xi^{\bs\ups}\defeq \bs\ups\-_* \xi \circ \bs  \ups + \bs\ups\-_* s_{\text{\tiny{$\diff$}}} \bs\ups \equiv 0$. 
Thus, we have that $\upvarpi^{(\bs\ups, \bs u)}$ and ${\sf t}^{(\bs\ups, \bs u)}$,  given by \eqref{Diff-dressed-final-connection} and \eqref{Full-dressing-t} respectively, satisfy  
$s\upvarpi^{(\bs\ups, \bs u)} =0$ and $s {\sf t}^{(\bs\ups, \bs u)}=0$, reflecting their complete invariance under $\Diff(M)\ltimes \H$.

\section{Relation to the Bott-Thurston and Gelfand-Fuchs 2-cocycles}
\label{Relation to the Bott-Thurston and Gelfand-Fuchs 2-cocycles}

In section \ref{Cocyclic transformation under Diff(M)} we showed that  
the $\H$-invariant field $\upvarpi^{\bs u}$ is a cocyclic field  \eqref{Diff-cocyclic-trsf-varpi-u-bis}-\eqref{Diff-cocyclic-trsf-varpi-u-2} under the action of $\Diff(M)$. 
The transformation of the component $\b P$ of $\upvarpi^{\bs u}$, the projective Schouten tensor, involves the Schwarzian derivative of $\psi\in \Diff(M)$: 
This, one may formally recognize as the well-known coadjoint action of the Bott-Thurston group on the (regular) dual of its Lie algebra, the Gelfand-Fuchs-Weis algebra, respectively the central extensions of the group $\Diff(S^1)$ of diffeomorphisms and of the Lie algebra $\diff(S^1)$  of vector fields of the~circle 
-- often  named the `Virasoro algebra' and `Virasoro group' (sometimes `Bott-Virasoro group'), which we shall avoid\footnote{In 1967, Gelfand and Fuchs  \cite{Gelfand-Fuchs1967} defined the cohomology of the Lie algebra $\diff(S^1)=$Vect$(S^1)$, yielding in particular the 2-cocycle, now bearing their name, defining the central extension of $\diff(S^1)$. 
In the physics literature, in 1971 two  papers by Fubini \& Veneziano \cite{Fubini-Veneziano1971} and Brower \& Thorn  \cite{Brower-Thorn1971}, respectively credit J. H. Weis for pointing out that a term centrally extends the commutation relation of the Witt algebra ($\sim \diff(S^1)$). 
Such a term does not appear in Virasoro's work, which introduces the operator $L_n$ in terms of which the Witt algebra is written. 
Therefore, the correct naming convention for the central extension of $\diff(S^1)$ should be ``Gelfand-Fuchs algebra" or  \mbox{``Gelfand-Fuchs-Weiss algebra"}.  
In 1977, Bott \cite{Bott1977} defined the cohomology of $\Diff(M)$ crediting Thurston's unpublished work for the particular case $M=S^1$ (see also \cite{Hurder-Katok1990} definition 8.1): it  yields in particular the 2-cocycle now named the Bott-Thurston (BT) cocycle, integrating the Gelfand-Fuchs (GF) cocycle, and defining the central extension of $\Diff(S^1)$. It was reported earlier, during a conference held in January 1976, whose proceedings were published in 1978 \cite{Bott1978}.  
Legitimately, the central extension of $\Diff(S^1)$ should then be called the ``Bott-Thurston group".
For~the sake of historical accuracy 
we shall abide by the above naming conventions. 
}~--~see~e.g.~\cite{Ovsienko2006}.
Naturally,~one may then wonder how our approach relates to the central extensions of $\Diff(M)$ and of $\diff(M)$.
The~answer rests on  general results about (Abelian) group and Lie algebra cohomologies, 
which we  review next.

\subsection{Cohomology maps via 1-cocycles, and pullback of central extensions}
\label{Cohomology maps}

We here synthesize, in conventions adapted to our context, results presented and proven in papers by Billig
\cite{Billig2003} (cited by  \cite{Neeb2004}) and Billig-Neeb \cite{Billig-Neeb2008}. 
The generality goes beyond our immediate needs, but is worth understanding. 

Consider the groups $D$, $M$ and $A$: $M$ and $A$  support a right action of $D$ by automorphisms, $A$ Abelian and written additively is thus a right module for $D$. 
For $m\in M$, $a \in A$ and $d\in D$,
we write the right actions as $m \cdot d \in M$ and $a \cdot d \in A$. 
Meanwhile $M$ has a trivial action on $A$, $a\cdot m=a$. 
Let $\big( \mathcal C^\bullet(M, A), \updelta_M \big)$ be the complex of $A$-valued $M$-cochains, with elements $f: M^{\times n} \rarrow A$, $(m_1, \ldots, m_n) \mapsto f(m_1, \ldots, m_n)$, with (right action) coboundary operator
\begin{align}
\label{delta_M}
\updelta_M f (m_1, \ldots, m_n)
=
f(m_1, \ldots, m_{n-1})\cdot m_n 
+ \textstyle\sum\limits_{i=1}^{n-1}
(-1)^{n-i} f(m_1, \ldots,  m_i m_{i+1},\ldots m_n)
+ (-1)^n f(m_2, \ldots, m_n),
\end{align}
s.t.\ $\updelta_M^2=0$.
The space of cocycles is $Z^\bullet(M, A)\defeq\{f \in \mathcal C^\bullet(M, A)\, |\, \updelta_M f =0_A\}$, the space of coboundaries is $B^\bullet(M, A)\defeq\{f \in \mathcal C^\bullet(M, A)\, |\, f=\updelta_M f'\}$, and 
the cohomology of the complex is $H^\bullet(M, A)=Z^\bullet(M, A)/B^\bullet(N, A)$; it is a case of Abelian group cohomology (of $M$, in this case, with coefficient in $A$). 
Since we assumed $A$ to be  a trivial $M$ module, $f(m_1, \ldots, m_{n-1})\cdot m_n =f(m_1, \ldots, m_{n-1})$. 
Consider the subspace $\mathcal{C}_D^\bullet(M, A)$ of $D$-equivariant cochains whose elements satisfy by definition
\begin{align}
\label{D-equiv-cond}
f(m_1 \cdot d, \ldots, m_{n}\cdot d) =f(m_1, \ldots, m_n)\cdot d,
\end{align}
then $\big(\mathcal{C}_D^\bullet(M, A), \updelta_M\big)$ is a subcomplex of $\big(\mathcal{C}^\bullet(M, A), \updelta_M\big)$, with cohomology $H^\bullet_D(M, A)$ ($\subset H^\bullet(M, A))$.
The complex $\big(\mathcal{C}^\bullet(D, A), \updelta_D\big)$ and its cohomology $H^\bullet(D, A)$ are defined likewise, with coboundary operator $\updelta_D g(d_1, \ldots, d_n)$ given \emph{mutatis mutandis} by \eqref{delta_M}.

Suppose now given a \emph{non-Abelian} group 1-cocycle $C: D \rarrow M$, $d \mapsto C(d)$, satisfying by definition 
\begin{align}
\label{C-1-cocycle-D-M}
C(dd')=[C(d)\cdot d']C(d'),
\end{align}
also known as a \emph{crossed homomorphism} of groups. 
Then one has the morphism of complexes 
 \cite[Thm.~3.1]{Billig2003}
 \begin{equation}
\label{Group-complex-morphism}
\begin{aligned}
\big(\mathcal{C}^\bullet_D(M, A), \updelta_M\big) &\rarrow  \big(\mathcal{C}^\bullet(D, A), \updelta_D\big), \\
f(m_1, \ldots, m_n)& \mapsto 
\tilde f(d_1, \ldots, d_n) 
\defeq f\big(
C(d_1)\cdot d_2 d_3 \ldots d_n\,,\  
C(d_2)\cdot d_3 \ldots d_n\,,\ 
\ldots\,,\  
C(d_{n-1})\cdot d_n\,,\  
C(d_n)
\big).
\end{aligned}
 \end{equation}
A direct computation shows indeed that 
$\updelta_D \tilde f = \widetilde{\updelta_M f}$, using in particular \eqref{C-1-cocycle-D-M}  in the second term of $\updelta_D \tilde f$
to write $[C(d_i)\cdot d_{i+1}d_{i+2} \cdots d_n ]\, [C(d_{i+1})\cdot d_{i+2}\cdots d_n] = C(d_i d_{i+1})\cdot d_{i+2} \cdots d_n$. 
This  yields a  map  
$H^\bullet_D(M, A) \rarrow H^\bullet(D, A)$.

From this, the  following corollary immediately ensues \cite[Cor.~3.2]{Billig2003}:  
Consider an equivariant (central) \mbox{2-cocycle} $f \in \mathcal{C}_D^2(M, A)$, which defines the central extension $\widehat M$ of $M$ by $A$
via the group structure on $M \times A$ given by the product  $(m,a)\cdot(m', a') \defeq \big(mm', a+ a' + f(m, m') \big)$, whose associativity is secured by the 1-cocycle property of $f$, 
\begin{align}
\label{prop-2-cocycle-M}
\delta_M f=0_A 
\quad \leftrightarrow \quad
f(m_1, m_2) + f(m_1m_2, m_3) - f(m_1, m_2m_3) - f(m_2, m_3) =0_A. 
\end{align}
Then the Abelian 2-cocycle 
\begin{align}
 \label{Induced-2-cocycle-D}
 \tilde f(d, d') \defeq f\big( C(d)\cdot d', C(d') \big) \ \, \in \mathcal{C}(D,A) 
\end{align}
defines the \emph{Abelian} extension $\widehat D$ of $D$ by $A$
 via the group structure on $D \times A$ given by the product
 \begin{align}
 \label{Abelian-ext-D}
(d, a) \cdot (d', a')\defeq 
\big(dd'\,,\ a \cdot d' + a + \tilde f(d, d')  \big),
 \end{align}
 whose associativity is secured by the 1-cocycle property of $\tilde f$, 
 \begin{align}
 \delta_D \tilde f=0_A 
 \quad\leftrightarrow  \quad
\tilde f(d_1, d_2)\cdot d_3 + \tilde f(d_1d_2, d_3) - \tilde f(d_1, d_2d_3) - \tilde f(d_2, d_3) =0_A. 
\end{align}
In other words, the $M$-valued $D$-1-cocycle $C$ allows to `pullback', so to speak, the $A$-central extension $\widehat M$ of $M$ as an $A$-Abelian extension $\widehat D$ of $D$. 
If furthermore $A$ is a trivial $D$-module, $\widehat D$ is  a central extension (and remark that the $D$-equivariance condition \eqref{D-equiv-cond} reduces to  $D$-invariance).
 \bigskip

The Lie algebraic counterpart of the above is as follows. 
Consider the Lie algebras $\mathfrak d$, $\mathfrak m$ and $\mathfrak a$: $\mathfrak m $ and $\mathfrak a$ support a right action of $\mathfrak d$ by automorphisms, with $\mathfrak a$ Abelian.
For $\mu \in \mathfrak m$, $\alpha \in \mathfrak a$ and $x \in \mathfrak d$, we write the actions as $\mu 
\cdot x \in \mathfrak m$ and $\alpha \cdot x \in \mathfrak a$. The action of $\mathfrak m$ on $\mathfrak a$ is trivial. 
Let $\big(\mathfrak C^\bullet(\mathfrak m, \mathfrak a), {\sf d}_{\mathfrak m} \big)$ be the Chevalley-Eilenberg (CE) complex of $\mathfrak m$-cochains with coefficient in $\mathfrak a$, i.e.\ alternating maps $ \omega \in \text{Hom}(\wedge^\bullet \mathfrak m, \mathfrak a)$, with (right) coboundary operator
\begin{align}
 \label{CE-op-m}
 {\sf d}_{\mathfrak m} \omega(\mu_1, \ldots ,\mu_n)
 =
  \textstyle\sum\limits_{i=1}^{n-1} (-1)^{i} \omega(\mu_1, \ldots, \hat\mu_i, \ldots, \mu_n) \cdot \mu_i
  +
  \textstyle\sum\limits_{1<i<j<n} (-1)^{i+j} \omega([\mu_i, \mu_j], \ldots, \hat\mu_i, \ldots, \hat\mu_j, \ldots, \mu_n),
\end{align}
s.t.\ ${\sf d_\mathfrak{m}^2=0}$. 
The CE cohomology of $\mathfrak{m}$ with coefficient in $\mathfrak{a}$ is $H^\bullet(\mathfrak{m}, \mathfrak{a})=Z^\bullet(\mathfrak{m}, \mathfrak{a})/B^\bullet(\mathfrak{m}, \mathfrak{a})$. 
Having assumed the action of $\mathfrak{m}$ on  $\mathfrak{a}$ to be trivial, the first term above vanishes.
Consider the subspace $\mathfrak C_{\mathfrak{d}}^\bullet(\mathfrak m, \mathfrak a)$ of $\mathfrak{d}$-equivariant cochains whose elements satisfy by definition
\begin{align}
 \label{d-equiv-cond}
 \omega(\mu_1, \ldots, \mu_n)\cdot x 
 =
\textstyle\sum\limits^n_{i=1} \omega(\mu_1, \ldots, \mu_i\cdot x, \ldots \mu_n), 
\end{align}
then $\big(\mathfrak C_{\mathfrak d}^\bullet(\mathfrak m, \mathfrak a), {\sf d}_{\mathfrak m} \big)$ is a subcomplex of $\big(\mathfrak C^\bullet(\mathfrak m, \mathfrak a), {\sf d}_{\mathfrak m} \big)$, with equivariant cohomology $H^\bullet_\mathfrak{d}(\mathfrak{m}, \mathfrak{a}) \subset H^\bullet(\mathfrak{m}, \mathfrak{a})$.
The CE complex $\big(\mathfrak C^\bullet(\mathfrak d, \mathfrak a), {\sf d}_{\mathfrak d} \big)$ and its cohomology $H^\bullet(\mathfrak{d}, \mathfrak{a})$ are defined likewise, with coboundary operator ${\sf d}_\mathfrak{d} \upeta (x_1, \ldots, x_n)$ given \emph{mutatis mutandis} by 
\eqref{CE-op-m}.

Suppose now given a non-Abelian Lie algebra 1-cocycle 
$a: \mathfrak{d} \rarrow \mathfrak{m}$, $x\mapsto a(x)$, satisfying by definition
\begin{align}
 \label{a-1-cocycle-d-m}   
 a([x, y]) = [a(x), a(y)] - a(y)\cdot x + a(x) \cdot y,
\end{align}
also called a crossed homomorphism of Lie algebras. 
It is the linearization of \eqref{C-1-cocycle-D-M}. 
We have then the morphism of CE complexes
\cite[Thm.~1.7]{Billig-Neeb2008},
 \begin{equation}
\label{Lie-alg-complex-morphism}
\begin{aligned}
\big(\mathfrak{C}^\bullet_\mathfrak{d}(\mathfrak{m}, \mathfrak{a}), {\sf d}_\mathfrak{m}\big) &\rarrow  \big(\mathfrak{C}^\bullet(\mathfrak d, \mathfrak a), {\sf d}_\mathfrak{d}\big), \\
\omega  
&\mapsto 
\tilde \omega  
\defeq   a^* \omega, 
\quad \text{ i.e. } \quad 
\tilde \omega(x_1, \ldots, x_n) 
\defeq    \omega \big(a(x_1), \ldots, a(x_n)\big).
\end{aligned}
 \end{equation}
Again, a direct computation shows that ${\sf d}_\mathfrak{d} \tilde{\omega} = \widetilde{{\sf d}_\mathfrak{m} \omega}$; it uses \eqref{a-1-cocycle-d-m} in the second term of ${\sf d}_\mathfrak{d} \tilde{\omega}$, but the less trivial part is to use the covariance  \eqref{d-equiv-cond}
 in its first term and rearrange the double sum to show it produces two terms cancelling $(-1)^{i+j} \omega\big( -a(x_j) \cdot x_i + a(x_i)\cdot x_j, \ldots, a(x_n)\big)$. This leaves 
 ${\sf d}_\mathfrak{d} \tilde{\omega}(x_1, \ldots, x_n)
 =
  \textstyle\sum_{i<j} (-1)^{i+j}
  \omega\big([a(x_i), a(x_j)], \ldots, a(x_n) \big) \rdefeq \widetilde{{\sf d}_\mathfrak{m} \omega}(x_1, \ldots, x_n)
 $.\footnote{
 The alternative elegant proof by \cite{Billig-Neeb2008} involves showing that $\big(\mathfrak C_{\mathfrak d}^\bullet(\mathfrak m, \mathfrak a), {\sf d}_{\mathfrak m} \big)$ is isomorphic to the $\mathfrak d$-relative, or $\mathfrak{d}$-basic, subcomplex $\big(\mathfrak C_\text{rel}^\bullet(\mathfrak g, \mathfrak a), {\sf d}_{\mathfrak g} \big)$
 of the CE complex of $\mathfrak{g}= \mathfrak d \ltimes \mathfrak m$, with bracket $[(x, \mu), (x', \mu')]=([x, x'], [\mu, \mu'] - \mu'\cdot x + \mu\cdot x')$, and then using the fact that a 1-cocycle $a: \mathfrak d \rarrow \mathfrak{ m}$ induces a Lie algebra morphism $\tilde a=(\id_\mathfrak{d}, a): \mathfrak{d} \rarrow \mathfrak{g}$, then concluding from the fact that Lie algebra morphisms  induce maps of complexes. A similar line of argument can be built at the group level, taking advantage of the fact that a group 1-cocycle $C: D \rarrow M$ induces a group morphism $\tilde C: D \rarrow G\defeq D\ltimes M$  where the product in $G$ is $(d, m)\cdot (d', m') = \big(dd', (m\cdot d') m' \big)$.}
One has then a cohomology map $H^\bullet_\mathfrak{d}(\mathfrak{m}, \mathfrak{a}) \rarrow H^\bullet(\mathfrak{d}, \mathfrak{a})$. 

The following corollary follows: 
Suppose given an equivariant (central) 2-cocycle $\omega \in \mathfrak{C}^2_\mathfrak{d}(\mathfrak{m}, \mathfrak{a})$, 
 defining the central extension $\widehat{\mathfrak{m}}=\mathfrak{m}\times \mathfrak{a}$ of $\mathfrak{m}$ by $\mathfrak{a}$ 
 via the Lie bracket 
$
[(\mu, \alpha), (\mu', \alpha')]=\big(\, [\mu, \mu']\,,\ \omega(\mu, \mu')\, \big)
$,
whose satisfaction of the Jacobi identity is ensured by the 2-cocycle property of $\omega$
\begin{align}
\label{prop-2-cocycle-m}
{\sf d}_\mathfrak{m} \omega =0_\mathfrak{a}
\quad \leftrightarrow \quad
\omega\big([\mu_1, \mu_2], \mu_3\big)
+
\omega\big([\mu_2, \mu_3], \mu_1\big)
+
\omega\big([\mu_3, \mu_1], \mu_2\big)
=0_\mathfrak{a}.
\end{align}
Then the Abelian 2-cocycle 
\begin{align}
\label{Induced-2-cocycle-d}
\tilde\omega(x, x')\defeq \omega\big(a(x), a(x') \big) \ \, \in\mathfrak{C}^2(\mathfrak{d}, \mathfrak{a})
\end{align}
defines the \emph{Abelian} extension $\widehat{\mathfrak{d}}$ of $\mathfrak{d}$ by $\mathfrak{a}$ via the Lie  bracket on $\mathfrak d \times \mathfrak{a}$
\begin{align}
 \label{Abelian-ext-d}
\big[(x, \alpha)\, , \ (x', \alpha') \big] 
=
\big(\, [x, x']\,,\ a\cdot x' - a' \cdot x + \tilde\omega(x, x')\, \big), 
\end{align}
whose Jacobi identity is secured by the 2-cocycle property of $\tilde\omega$, ${\sf d}_\mathfrak{d} \tilde\omega =0_\mathfrak{a}$, which reads explicitly
\begin{align}
  \tilde \omega([x_1, x_2], x_3)
 + \tilde \omega([x_2, x_3], x_1)
 + \tilde \omega([x_3, x_1], x_2)
 =
  - \tilde \omega(x_1, x_2)\cdot x_3
 - \tilde \omega(x_2, x_3)\cdot x_1
 - \tilde \omega(x_3, x_1)\cdot x_2.
\end{align}
In other words, the $\mathfrak{m}$-valued $\mathfrak d$-1-cocycle $a$ allows to pull-back (literally) the $\mathfrak a$-central extension $\widehat{\mathfrak m}$ of $\mathfrak m$ as an \mbox{$\mathfrak a$-Abelian} extension $\widehat{\mathfrak d}$ of $\mathfrak d$. 
If furthermore $\mathfrak a$ is a trivial $\mathfrak d$-module, $\widehat{\mathfrak d}$ is  a central extension (and  the $\mathfrak{d}$-equivariance condition \eqref{d-equiv-cond} reduces to  $\mathfrak{d}$-invariance).
 \medskip

We show next how these general results  apply in our case, thereby clarifying how and why our DFM-based construction relates to the coadjoint action of the Bott-Thurston group and Gelfand-Fuchs-Weis algebra.

\subsection{Gelfand-Fuchs from Kac-Moody, Bott-Thurston from Heisenberg}
\label{Gelfand-Fuchs from Kac-Moody}

The gauge group $\H=\H_0\ltimes \H_1$ of the projective Cartan geometry can be seen as a subgroup of the current group $H^M\defeq C^\infty(M, H)$, itself a subgroup of 
$S\!L^M\defeq C^\infty\big(M, S\!L(2,R)\big)$. 
The gauge Lie algebra  Lie$\H$ is likewise a subalgebra of the current  algebra 
$\mathfrak{h}^M \defeq C^\infty(M , \mathfrak h)$ itself a subalgebra of $\mathfrak{sl}(2,\RR)^M\defeq C^\infty\big(M , \sl(2, \RR)\big)$. 
The latter has a natural central extension $\widehat{\sl(2, \RR)^M}$,\footnote{Beware, the notation may be confusing: it is not $[\widehat{ \sl(2, \RR)}]^M = C^\infty\left(M, \widehat{\sl(2,\RR)} \right)$, which would be defined via a short exact sequence (SES):  $0 \rarrow \RR^M=C^\infty(M, \RR) \rarrow [\widehat{ S\!L(2, \RR)}]^M \rarrow  \sl(2,\RR)^M  \rarrow 0$.
Instead, $\widehat{\sl(2, \RR)^M}$ above enters the SES: 
$0 \rarrow \RR \rarrow \widehat{\sl(2, \RR)^M} \rarrow \sl(2, \RR)^M$. These have distinct kernels. } defined via the $\RR$-valued  Kac-Moody 2-cocycle
\begin{align}
\label{KM-cocycle}
\omega_{\text{{\tiny KM}}}(\uplambda, \uplambda') 
=
-\tfrac{\ell}{2}\!
\int_M \Tr\big(\uplambda d\uplambda' - \uplambda' d\uplambda\big),
\quad \text{for}\ 
\uplambda, \uplambda' \in \sl(2, \RR)^M,
\end{align}
yielding a bracket on $\sl(2, \RR)^M \times \RR$ given by 
$[(\uplambda, \alpha), (\uplambda', \alpha')]=\big(\, [\uplambda, \uplambda'], \omega_{\text{{\tiny KM}}}(\uplambda, \uplambda') \,  \big)$.
The subalgebras $\widehat{\mathfrak{h}^M}$  and $\widehat{\text{Lie}\H}$ are defined likewise.
All are by definition affine Kac-Moody (KM) algebras. 
These are formally valid definitions, but
 for the integral in \eqref{KM-cocycle} to be finite one  restricts $\omega_{\text{{\tiny KM}}}$ to compactly supported maps, i.e.\ $\sl(2, \RR)^M_c$,  $\mathfrak{h}^M_c$ and Lie$\H_c$. 
Then, 
after integration by part and  the boundary term vanishing,
the KM cocycle  reduces to 
\begin{align}
\label{KM-cocycle-compact}
\omega_{\text{{\tiny KM}}}(\uplambda, \uplambda') 
=
-\ell \!\!\int_M \Tr\big(\uplambda d\uplambda'\big),
\quad \text{for}\ 
\uplambda, \uplambda' \in \sl(2, \RR)^M_c,
\end{align}
 and defines the affine KM algebras $\widehat{\sl(2, \RR)^M_c} \supset \widehat{\mathfrak{h}^M_c}\supset \widehat{\text{Lie}\H}_c$. 
Similarly, if $M$ is the homogeneous model of the projective Cartan geometry, i.e.\ the base  $M=\text{P}\RR^1 \simeq S^1$ of the projective Klein geometry, 
then $\H$ is a subgroup of the \emph{loop group} $LH=C^\infty(S^1, H)$, itself a subgroup of the loop group $LS\!L(2, \RR)$, and Lie$\H$ is a subalgebra of the \emph{loop algebra} $L\mathfrak{h}=C^\infty(S^1, \mathfrak{h})$, itself a subalgebra of $L\sl(2, \RR)$. 
The KM cocycle \eqref{KM-cocycle-compact} then also defines the KM affine algebras
$\widehat{L\sl(2, \RR)} \supset \widehat{L\mathfrak{h}} \supset \widehat{\text{Lie}\H}$.

As is known and typical of affine KM algebras, the  coadjoint actions of $\widehat{S\!L(2,\RR)^M_c}$ and $\widehat{\mathfrak{sl}(2,\RR)^M_c}$ on the latter's \emph{regular} dual  $\widehat{\sl(2, \RR)^M}\!\phantom{|}^*\!\simeq \Omega^1\big(M , \sl(2,\RR) \big) \times \RR$,
under the duality pairing 
\enlargethispage{.4\baselineskip}
\begin{align}
\label{pairing-sl2's}
\langle\ , \ \rangle: 
\widehat{\sl(2, \RR)^M}\!\phantom{|}^* \times \widehat{\sl(2, \RR)^M_c} 
&\rarrow \RR, \notag\\
\big( \,(A, \kappa)\, ,  (\uplambda, \alpha) \,\big)
&\mapsto
\langle \,(A, \kappa)\,,\ (\uplambda, \alpha) \, \rangle = \int_M \Tr(A\uplambda) \ + \ \kappa\alpha,
\end{align}
produce a `gauge/affine transformation' of $A$.
Indeed, the (right) coadjoint action of 
$\widehat{\mathfrak{sl}(2,\RR)^M_c}$  is 
given~by
\begin{align}
\label{coadj-sl2-compact}
\langle \,\ad_{(\uplambda,\, \alpha)}^* (A, \kappa)\,,\ (\uplambda' , \alpha')\,\rangle
\defeq&\, 
\langle \, (A, \kappa)\,,\  \ad_{(\uplambda, \,\alpha)}(\uplambda' , \alpha')\,\rangle  \notag\\
=&\, 
\int_M \Tr\big(A [\uplambda, \uplambda']\big) 
+
\kappa \omega_{\text{{\tiny KM}}}(\uplambda, \uplambda')
=
\int_M \Tr\big( \, ([A, \uplambda] + \kappa\ell\,  d\uplambda)\, \uplambda'\big). 
\end{align}
So one has
$ \ad_{(\uplambda,\, \alpha)}^* (A, \kappa) = \big( [A, \uplambda]+ \kappa \ell\, d \uplambda \, ,\  0\big)$.
The adjoint action of $\widehat{S\!L(2,\RR)^M_c}$  on $\widehat{\sl(2, \RR)^M_c}$ must reproduce upon linearization that of $\widehat{\sl(2, \RR)^M_c}$, i.e.\ the Lie bracket;
it is easily deduced to be
\begin{align}
\label{Adjoint-SL2-sl2}
\Ad_{(\gamma, \,a)}(\uplambda' , \alpha') 
= 
\Big(\Ad_{\gamma} \uplambda'\, ,\  \alpha' + \ell \!\!\int_M \Tr\big( \gamma\-d\gamma\, \uplambda' \big)\, \Big), \quad \text{for } \ (\gamma, a) \in \widehat{S\!L(2,\RR)^M_c}.
\end{align}
So, the (right) coadjoint action of $\widehat{S\!L(2, \RR)^M_c}$ on  $\widehat{\sl(2, \RR)^M}\!\phantom{|}^*$ is 
\begin{align}
\label{coadj-SL2-compact}
\langle \Ad_{(\gamma, \, a)}^* (A, \kappa), (\uplambda' , \alpha')\rangle
\defeq&\, 
\langle  (A, \kappa), \Ad_{{(\gamma,\, a)}}(\uplambda' , \alpha')\rangle  \\
=&\, 
\int_M \Tr\big(A (\Ad_\gamma \uplambda')\big) 
+ 
\kappa \alpha'
+
\kappa\ell \!\!\int_M \Tr\big( \gamma\-d\gamma\, \uplambda' \big)\, \big)
=
\int_M \Tr\big( \, (\Ad_{\gamma\-}A + \kappa\ell\, \gamma\-d\gamma) \uplambda'\, \big)
+
\kappa \alpha'. \notag
\end{align}
Thus, $\Ad_{(\gamma, \,a)}^* (A, \kappa)= \big( \Ad_{\gamma\-}A + \kappa\ell\, \gamma\-d\gamma\, , \ \kappa\big)$. 
As one can see, the coadjoint actions of $\widehat{\mathfrak{sl}(2,\RR)^M_c}$ and $\widehat{S\!L(2,\RR)^M_c}$ are actually reducing to those of ${\mathfrak{sl}(2,\RR)^M_c}$ and ${S\!L(2,\RR)^M_c}$, which is expected for central extensions.

Then $\upvarpi \defeq (\kappa\ell)\- A$ behaves as  a $\sl(2, \RR)$ Ehresmann connection under $S\!L(2, \RR)^M_c$ `gauge-like' transformations. 
As a special case,  the coadjoint action of $\widehat{\H}_c$ (or $\H_c$) -- and of   $\widehat{\text{Lie}\H_c}$ (or $\text{Lie}\H_c$) -- on $\widehat{\sl(2, \RR)^M}\!\phantom{|}^*$ yields the interpretation of $\upvarpi$ as a projective Cartan connection. 
Or, the other way around, the space of projective Cartan connections could be interpreted as $\widehat{\sl(2, \RR)^M}\!\phantom{|}^*$ fibered by coadjoint orbits of $\H_c$, or $\widehat{\H_c}$.\footnote{
In the last equality of \eqref{coadj-sl2-compact}, invariance of the trace is used and, importantly, 
the compactness of the support of $\widehat{\sl(2, \RR)^M_c}$'s elements. 
The same calculation then holds for the coadjoint action of $\widehat{L\sl(2, \RR)}$ (or  ${L\sl(2, \RR)}$), on $\widehat{L\sl(2, \RR)}^*$ -- which can be understood as the space of Cartan connections of the flat model of projective Cartan geometry, i.e.\ of Maurer-Cartan forms on projective Klein geometry.} 

The central extension $\widehat \H_c$ of the gauge group -- or of $\widehat{H^M_c}$ -- can be described via a 2-cocycle on $\H$; 
 reminding that $\gamma =\gamma_0 \gamma_1=Z(z) \ell(r) \in \H=\H_0\ltimes\H_1$ and defining $Q(\gamma)=\begin{psmallmatrix}
   - \ln |z| & 0 \\ 0  &\ln|z| 
\end{psmallmatrix}$, s.t.\ $Q(\gamma\gamma')=Q(\gamma) + Q(\gamma')$, we  define,
\begin{equation}
 \label{Heisenberg-2-cocyle}
\begin{aligned}
 f(\gamma, \gamma')
 = 
 -\ell\! \int_M \Tr\big( \, 
 Q(\gamma)\, d Q(\gamma')\,
 \big)
 &= 
  -2\ell\! \int_M \ln |z|\, d( \ln|z'|) \quad \text{for} \ \gamma,\gamma'\in \H_c \\[1mm]
  &= 
  -2\ell\! \int_M \ln z\, d( \ln z'), \quad \text{for} \ \gamma,\gamma'\in \H_c^+, 
\end{aligned}
\end{equation}
where $\H^+_c$ is the component of $\H_c$ connected to the identity. 
This satisfies the  group 2-cocycle property \eqref{prop-2-cocycle-M}.
Linearized and antisymmetrized, it yields the KM 2-cocycle 
\eqref{KM-cocycle} on Lie$\H$ (or $\mathfrak{h}^M$) which, for $\uplambda =\begin{psmallmatrix}
    - \lambda & 0 \\ \rho & \lambda
\end{psmallmatrix} \in$ Lie$\H$, reduces to
\begin{equation}
\label{KM-H}
\begin{aligned}
\omega_{\text{{\tiny KM}}}
(\uplambda, \uplambda')
=
-\tfrac{\ell}{2} \!\int_M \Tr\big(\uplambda d\uplambda' - \uplambda'd\uplambda\big),
&=
-\ell \!\!\int_M 
\lambda d\lambda' - \lambda'd\lambda
\quad \text{for}\ 
\uplambda, \uplambda' \in \text{Lie}\H \\[1mm]
&=
-2\ell\!\!\int_M
\lambda d\lambda',
\quad \text{for}\ 
\uplambda, \uplambda' \in \text{Lie}\H_c.
\end{aligned}
\end{equation}
Clearly, 
 \eqref{Heisenberg-2-cocyle} naturally yields $f(\gamma_0, \gamma_0')$, a 2-cocycle for $\H_{0,c}$ defining  $\widehat\H_{0,c}$, the central extension of the Abelian subgroup $\H_{0,c}$. 
 Since $\H_{0,c}$ is a subgroup of $(H_0^M)_c \simeq GL(1)_c^M$, which for $M=\text{P}\RR^1\simeq S^1$ is isomorphic to $LGL(1)$, the same cocycle also defines $\widehat{GL(1)_c^M}$ and $\widehat{LGL(1)}$. 
 Since the latter is the (infinite-dimensional) Heisenberg group, we may call  \eqref{Heisenberg-2-cocyle} the Heisenberg 2-cocycle. 
 Likewise, \eqref{KM-H} defines $\widehat{\text{Lie}\H_{0,c}}$, but also $\widehat{({\mathfrak{h}_0}^M)_c}$ and $\widehat{L\gl(1)}$, the latter being the Heisenberg algebra. 
\medskip

Now, let us first notice that the 2-cocycles \eqref{Heisenberg-2-cocyle} and \eqref{KM-H}  are $\Diff(M)$-invariant. 
Secondly, let us remember that the DFM approach gave us the 1-cocycles \eqref{Diff-cocycle} and \eqref{diff-cocycle}, which we remind are
\begin{equation}
\label{Diff-diff-1-cocycles}
\begin{aligned}
C:\Diff(M) &\rarrow H^M\subset S\!L(2, \RR)^M, 
&\qquad \text{and } \quad 
a: \diff(M) &\rarrow \LieH^M \subset \sl(2, \RR)^M,
\\
\psi &\mapsto 
C(\j)
=
\begin{pmatrix}
    \j & 0 \\
    - \j \Upsilon(\j) & \j\-
\end{pmatrix},  
&\qquad
X &\mapsto a(X)
=
\tfrac{1}{2}\begin{pmatrix}
\dot{\bs X} & 0 \\ 
\,-\d\dot{\bs X} & -\dot{\bs X} 
\end{pmatrix},
\end{aligned}
\end{equation}
where $\j=\j(\psi)=J(\psi)^{\sfrac{1}{2}}$ is the square root of the Jacobian of $\psi \in \Diff(M)$, while $\Upsilon(\j)=\d \ln \j$, and $\dot{\bs X}=\d \bs X$ is its linearization, with $\bs X$  the component of the vector field $X=\bs X \,\d \in \diff(M)$.
We may  apply the results of section \ref{Cohomology maps} for $M=H^M$ (`maps') with Lie algebra $\mathfrak{m}=\LieH^M$,  $D=\Diff(M)$ (`diffeomorphisms') with Lie algebra $\mathfrak{d}=\diff(M)$, and $A=(\RR, +)$ with $\mathfrak{a}=\RR$.

The $\diff(M)$-1-cocycle $a$ pulls back the invariant CE complex $\mathfrak C_{\diff}^\bullet \big(\mathfrak{h}^M, \RR \big)$, according to \eqref{Lie-alg-complex-morphism},
into the CE complex $\mathfrak C^\bullet\big(\diff(M), \RR\big)$; 
in particular, pulling back the KM 2-cocycle \eqref{KM-H} yields the 2-cocycle 
\begin{equation}
\label{GF-diff-2-cocycle}
\begin{aligned}
\tilde \omega_{\text{{\tiny GF}}}(X, X')
\defeq &\,
a^* \omega_{\text{{\tiny KM}}}(X, X')  \\
=&\, 
-\tfrac{\ell}{2} \!\int_M \Tr\big(\, a(X) da(X') - a(X')da(X)\, \big)
\!\!\!\!&&=
-\tfrac{\ell}{4}  \!\int_M 
\dot{\bs{X}} d \dot{\bs{X}'} - \dot{\bs{X}'}d\dot{\bs{X}}
\quad \text{for}\ 
X, X' \in \diff(M) \\[1mm]
 &   &&=
-\tfrac{\ell}{2}\!\int_M
\dot{\bs{X}}d\dot{\bs{X}}',
\quad \text{for}\ 
X, X' \in \diff(M)_c,
\end{aligned}
\end{equation}
which defines the central extension 
$\widehat\diff(M)_c$, with bracket
\begin{align}
\label{Lie-brack-diff-hat}
[(X, \alpha)\, ,\ (X', \alpha')] =\big([X, X']_{\text{{\tiny $\diff$}}}\,,\ \tilde\omega_{\text{{\tiny GF}}}(X, X') \big)
=
\big( -[X, X']\, ,\ \tilde\omega_{\text{{\tiny GF}}}(X, X')\big).
\end{align}
In case $M=\text{P}\RR^1\simeq S^1$, \eqref{GF-diff-2-cocycle} is  the Gelfand-Fuchs 2-cocycle 
$\tilde \omega_{\text{{\tiny GF}}}(X, X')=
-\tfrac{\ell}{2}\!\int_M \dddot{X} X' d\tau$
defining $\widehat\diff(S^1)$,  which we have called the Gelfand-Fuchs-Weis algebra.

Likewise, the $\Diff(M)$-1-cocycle $C$ maps the invariant complex $\mathcal{C}_{\Diff}^2(H^M, \RR)$
into the complex $\mathcal{C}^\bullet\big( \Diff(M), \RR \big)$ according to \eqref{Group-complex-morphism}; 
in particular, it maps the Heisenberg 2-cocycle \eqref{Heisenberg-2-cocyle}
according to  \eqref{Induced-2-cocycle-D} into the 2-cocycle 
\begin{equation}
\label{BT-Diff-2-cocycle}
\begin{aligned}
\tilde f_{\text{{\tiny BT}}}(\psi, \psi')
\defeq &\,
f\big(\, \psi'^* C(\j) , C(\j') \, \big)  \\
=&\, 
-\ell\! \!\int_M \Tr\big( \, 
 \psi'^*Q(C(\j))\, d Q(C(\j'))\,
 \big)
\!\!\!\!&&=
-\tfrac{\ell}{2}  \!\int_M \psi'^* \ln|J(\psi)|\, d\ln|J(\psi')|
\quad \text{for}\ 
\psi, \psi' \in \Diff(M)_c \\[1mm]
 &   &&=
-\tfrac{\ell}{2}  \!\int_M \psi'^* \ln J(\psi)\, d\ln J(\psi'),
\quad \text{for}\ 
\psi, \psi' \in \Diff(M)_c^+,
\end{aligned}
\end{equation}
 defining the central extension $\widehat{\Diff(M)_c}$, with group law
\begin{align}
 \label{Grp-law-Diff-hat}
 (\psi, \mathcal a)\cdot(\psi', \mathcal a')
 =
 \big(\psi \circ \psi', \mathcal{a}+\mathcal{a'}+ \tilde f_{\text{{\tiny BT}}}(\psi, \psi') \big).
\end{align}
For $M=\text{P}\RR^1\simeq S^1$, \eqref{BT-Diff-2-cocycle} is the Bott-Thurston 2-cocycle defining $\widehat\Diff(S^1)$, which we  called the Bott-Thurston~group. 
This reproduces, and slightly generalizes, \cite[Thm.~2.1]{Billig2003}.

Then,  the regular dual of $\widehat\diff(M)_c$ is $\widehat\diff(M)^* \simeq S^2(T^*\!M)\times \RR$, with $S^2(T^*\!M)$ the space of bilinear (quadratic) forms on $M$,
under the pairing
\begin{align}
\label{pairing-diff}
\langle\ , \ \rangle: 
\widehat\diff(M)^* \times \widehat\diff(M)_c
&\rarrow \RR, \notag\\
\big( \,(b, c)\, ,  (X, \alpha) \,\big)
&\mapsto
\langle \,(b, c)\,,\ (X, \alpha) \, \rangle 
=
\int_M b(X) \ + \ c\alpha
=
\int_M \bs b \bs X\, d\tau \ + \ c\alpha,
\end{align}
where $b(X)= [\bs b(\tau)\,d\tau \otimes d\tau ]\big( \bs X(\tau) \d_\tau \big) =\bs b(\tau) \bs X(\tau )d\tau = \bs b \bs X d\tau \in \Omega^1(M, \RR)$. 
It is known that the coadjoint actions of $\widehat\diff(M)_c$ and  $\widehat\Diff(M)_c$ produce the Schwarzian shift of the quadratic form $b$ \cite{Ovsienko-Tabachnikov2004}. 
We have indeed, on the one hand, 
\begin{equation}
\label{coadj-diff-hat}
\begin{aligned}
\langle \ad^*_{(X, \alpha)}(b, c) \, , \ (X', \alpha')  \rangle 
\defeq&\,
\langle (b , c)\, ,\ [(X, \alpha), (X', \alpha')]\rangle \\
=&\,
-\int_M \bs b (\bs X \dot{\bs X}' 
- \bs{X}' \dot{\bs X})\ -\ \tfrac{c\ell}{2}\int_M \dot{\bs{X}} d \dot{\bs{X}}'
=
\int_M
\big(\, \bs X \dot{\bs b} + 2 \dot{\bs X}\bs b 
\, -\, \tfrac{c \ell}{2} \dddot{\bs X} \, \big) \bs X', \\[1mm]
\Rightarrow\quad 
\ad^*_{(X, \alpha)}(b, c) 
=&\, 
\left(\, \bs X \dot{\bs b} + 2 \dot{\bs X}\bs b 
\, -\, \tfrac{c \ell}{2} \dddot{\bs X} \, , 0 \,\right).
\end{aligned}
\end{equation}
On the other hand, the adjoint action of $\widehat\Diff(M)_c$ on $\widehat\diff(M)_c$ is computed from the basic definition:
Using $(X, \alpha)=\tfrac{d}{ds}(\phi_s, s\alpha)\big|_{s=0}$ and $(\psi, \mathcal{a})\-=(\psi\-, -\mathcal a - \tilde f_{\text{{\tiny BT}}}(\psi, \psi\-))$,\footnote{One finds  $\tilde f_{\text{{\tiny BT}}}(\psi, \psi^{-1})=\tfrac{\ell}{2}\int_M \tfrac{1}{2}d [\ln J(\psi^{-1})]^2 =\tfrac{\ell}{4}\int_{\d M} [\ln J(\psi^{-1})]^2$. 
So for $\psi \in \Diff(M)_c$, or for $M=\text{P}\RR^1\simeq S^1$, $\tilde f_{\text{{\tiny BT}}}(\psi, \psi^{-1})=0$, and the inverse element is just $(\psi, \mathcal{a})\-=(\psi^{-1}, -\mathcal a)$. This term drops in the computation of the adjoint action; the result thus formally holds for~$\widehat\Diff(M)$. } it is found to be
\begin{equation}
 \label{Adj-action-Diff-hat}
\begin{aligned}
 \Ad_{(\psi, c)}(X, \alpha) 
 =\tfrac{d}{ds}\, 
 (\psi, \mathcal a)\cdot (\phi_s, s \alpha) \cdot (\psi, \mathcal a)\- \, \big|_{s=0}
 &=
 \Big( \,
\Ad_\psi X\, ,\ 
\alpha - \tfrac{\ell}{2}\int_M [S(\psi)](X)
 \, \Big) \\
 &= 
 \Big(\,  
\psi_* X \circ \psi\-\, ,\ 
\alpha - \tfrac{\ell}{2}\int_M \text{Sch}(\psi; \tau) \bs X\, d\tau
 \,\Big),
\end{aligned}
\end{equation}
where $S(\psi) = \text{Sch}(\psi; \tau)\, d\tau \otimes d\tau \in S^2(T^*\!M)$ is the Schwarzian \eqref{Riccati-Miura-form-diff-2} -- and $\tfrac{1}{2}\text{Sch}(\psi)=\tfrac{1}{2}\text{Sch}(\psi; \tau)\, d\tau \in \Omega^1(M, \RR)$.
The coadjoint action $\widehat\Diff(M)_c$ of is then
\begin{equation}
 \label{coadj-Diff-hat}
\begin{aligned}
\langle \Ad^*_{(\psi, \mathcal a)}(b, c) \, , \ (X, \alpha)  \rangle 
\defeq&\,
\langle (b , c)\, ,\ \Ad_{(\psi, \mathcal a)} (X, \alpha)]\rangle \\
=&\,
\int_M b(\psi_* X\circ \psi\-) 
\ + \ c \alpha
- \tfrac{c\ell}{2}\!\int_M [S(\psi)](X)
=
\int_M \big[\,  (\psi^* b) 
- \tfrac{c\ell}{2} S(\psi) \,\big](X) + c\alpha,
 \\[1.5mm]
\Rightarrow\quad 
\Ad^*_{(\psi, \mathfrak{a})}(b, c)
=&\,
\Big( \,  (\psi^* b) 
- \tfrac{c\ell}{2} S(\psi)\, ,\ c\,\Big)
=
\Big( \, \big[ (b \circ \psi)\, \dot{\psi}^2 
- \tfrac{c\ell}{2} \text{Sch}(\psi; \tau') \big]\, d\tau' \otimes d\tau' \, ,\ c\,\Big).
\end{aligned}
\end{equation}
Clearly, this linearizes as \eqref{coadj-diff-hat}, as it should.
And, again, these coadjoint actions are found to actually reduce to those of $\Diff(M)_c$ and $\diff(M)_c$, as expected for central extensions.
These are standard results.
\medskip

 Comparing \eqref{coadj-diff-hat} to  \eqref{diff-transf-varpi-u}-\eqref{diff-P-infinitesimal} or \eqref{diff-trsf-CFT-varpi-u-c}, and \eqref{coadj-Diff-hat} to \eqref{Diff-cocyclic-trsf-varpi-u-2}-\eqref{Diff-trsf-Schouten} or \eqref{Diff-cocyclic-trsf-varpi_u_c}, 
we see that, as we alluded to at the beginning of the section, our dressed cocyclic Cartan connection $\upvarpi^{\bs u}$ can be interpreted as a realization of the regular dual $\widehat\diff(M)^*$.
But we may stress that a distinct  advantage of our approach via the DFM is that it naturally yields actions of $\diff(M)$ and $\Diff(M)$, 
while the typical Lie algebraic and group calculations above hold for $\diff(M)_c$ (ideal of $\diff(M)$) and $\Diff(M)_c$ (normal subgroup of $\Diff(M)$), or for $\diff(S^1)$ and $\Diff(S^1)$ -- i.e.\ for  $M=\text{P}\RR^1\simeq S^1$:
First, to ensure the 2-cocycles \eqref{GF-diff-2-cocycle} and \eqref{BT-Diff-2-cocycle} to be finite, and for them to define central extensions that are not merely formal, 
and secondly because calculations often require neglecting boundary terms when integrating by parts.  

Indeed, from the DFM perspective, the regular dual $\widehat{\diff(M)^*}$ is isomorphic to the space of cocyclic Cartan connections, with elements of the form $\upvarpi^{\bs u}_{c\ell} = \begin{psmallmatrix}
    0 &\, c\ell\, d\tau \\[1mm]
    \b P & 0
\end{psmallmatrix}$, and the coadjoint actions of $\diff(M)$ and $\Diff(M)$ are realized as $\mathfrak L_X \upvarpi^{\bs u}_{c\ell}$ and  $(\upvarpi^{\bs u}_{c\ell})^\psi$ transforming via the 1-cocycles \eqref{Diff-diff-1-cocycles}.
The latter may be considered, alongside $\upvarpi^{\bs u}$, as the key outputs of the DFM applied to projective Cartan geometry, especially in light of the fundamental role they play in realizing maps between the CE and group cohomology complexes seen above,  yielding in particular the Gelfand-Fuchs 2-cocycle \eqref{GF-diff-2-cocycle} from the Kac-Moody 2-cocycle \eqref{KM-H} and the Bott-Thurston 2-cocycle \eqref{BT-Diff-2-cocycle} from the Heisenberg 2-cocycle \eqref{Heisenberg-2-cocyle}.

\section{Conclusion}
\label{Conclusion}

We conclude on two observations hinting at future works, both relevant to the broader DFM-based program of relational reformulation of general-relativistic gauge field theory (gRGFT) initiated in \cite{JTF-Ravera2024gRGFT}.

First, we note that the 
the template developed in this paper can likely be extended straightforwardly to projective Cartan \emph{supergeometry} over a  $(1|1)$-dimensional supermanifold $M$ locally isomorphic to P$\RR^{1|1}\simeq S^{1|1}$. 
Applying the DFM in this context may yield a 
dressed Cartan superconnection $\bar \upvarpi^{\bs u}$ whose `residual' $\Diff(M^{1|1})$-transformation  would, we speculate, identify it with (a generalization of) the regular dual of the Ramond and/or Neveu-Schwarz superalgebras, central extensions of   $\diff(\text{P}\RR^{1|1})\simeq \diff(S^{1|1})$ \cite{Ovsienko2006}.  
As in section \ref{Cocyclic dressed projective tractor fields as 1D twistors}, 
the DFM could naturally yield projective super tractors/twistors, covariantly parallel among which  reproducing super Sturm-Liouville-Hill operators on $M^{1|1}$. 
From a field-theoretic perspective, this would count as an instance of the `super' DFM \cite{JTF-Ravera2024-SUSY, JTF-Ravera2025-AdP},  the relational field $\bar \upvarpi^{\bs u}$  representing the universal structure of the energy momentum tensors of super-CFTs.\footnote{
In  dimension $>2$, we
mentioned several times that conformal Cartan geometry, and twistor theory in $4D$ in particular, already provides another instance of our framework, where the dressed conformal Cartan (twistor) connection $\upvarpi^{\bs u}$ is cocyclic under $\Diff(M) \ltimes \W$, where $\W$ is the group of Weyl rescalings \cite{FLM2015_II, FLM2016_I, Attard-Francois2016_I, Attard-Francois2016_II}.
In \cite{Francois2019}, a cocyclic $\W$-dressing field is extracted from a conformal tractor field to build Dirac spinors from  twistors.  
Conformal Cartan supergeometry and its super twistors likely provide another natural application.
}

Following up on that last point,  let us highlight the following: 
In section \ref{CFT energy-momentum tensors as cocyclic dressed projective Cartan connections} we  observed that the dressed cocyclic projective Cartan connection $\upvarpi^{\bs u}$ encodes the universal structure of  CFT EM tensors.
From the perspective of the DFM-based program mentioned earlier, 
a standard CFT is then already the dressed, relational reformulation of a  1-dimensional projective gRGFT, in which the relational variable $\upvarpi^{\bs u}$ plays a central role. 
Quantization of CFTs can thus be seen as a case of quantization of dressed theories. 
To some extend, one could thus claim  quantum CFTs as an instance, hiding in plain sight, of the DFM-based notion of \emph{relational quantization}.
The latter was first advocated in \cite{JTF-Ravera-MFS2026}, via another  low-dimensional theory: particle mechanics seen as a 1-dimensional gRGFT. There, it was shown that the standard path integral of non-relativistic quantum mechanics is exactly a case of relational quantization (quantization of dressed, relational d.o.f.). 
The idea was further outlined in \cite{JTF-Ravera2026InvariantQuant-Seesaw} for higher-dimensional gRGFTs, stressing that it features an inbuilt anomaly cancellation mechanism. 
A detailed follow-up is forthcoming \cite{JTF-Ravera2026-RQcompanion}.
\enlargethispage{.2\baselineskip}
This work thus  showcases the versatility and the synthesizing and streamlining power of the DFM program.

\appendix

\section{A simple known example of $\Diff(M)$-cocyclic fields}
\label{Appendix A}

This appendix follows-up on a remark made at the end of section \ref{Partial symmetry reduction and residual transformations of the first kind: cocyclic fields}. 
It illustrates its Proposition 3  via a very well-known example, 
which may thus be seen in a new light. 
Considered in the context of the rest of the paper, it may also allow to appreciate how unifying and systematic is the DFM framework.

Consider the tetrad formulation of GR, whose underlying geometry is Cartan-Riemann (or Cartan-de Sitter) geometry \cite{Francois2021, JTF-Ravera2024review}.
The gauge group is $\H=\SO(1,3)$, the group of local Lorentz rotations, the  gravitational potential is the local Cartan connection $\b A=\begin{psmallmatrix}
    A & \uptheta \\ 0 & 0
\end{psmallmatrix} \in \Omega^1(M, \mathfrak{poinc})$, with $\mathfrak{poinc}=\so \ltimes \RR^4$ the Poincaré algebra, and where $A \in \Omega^1(M, \so)$ is the spin connection, while $\uptheta \in \Omega^1(M, \RR^4)$ is the soldering form. 
The Cartan curvature is
$\b R=\begin{psmallmatrix}
    R & \Uptheta \\ 0 & 0
\end{psmallmatrix} \in \Omega^2(M, \mathfrak{poinc})$,
with $R=dA + \tfrac{1}{2}[A, A]$ the Riemann curvature 2-form of $A$, and $\Uptheta=D\uptheta=d\uptheta + A\uptheta$ the torsion 2-form.
The $\SO$-transformation of the Cartan connection and its curvature, for $\gamma=\begin{psmallmatrix}
    S & 0 \\ 0& 1
\end{psmallmatrix} \in \H$, are
\begin{align}
\label{GT-SO-GR}
\b A^\gamma 
=
\gamma\- \b A\gamma + \gamma\-d\gamma
=\begin{pmatrix}
    S\- AS + S\- dS\ &\ S\- \uptheta \\ 0 & 0
\end{pmatrix}
\quad \text{ and }\quad 
\b R^\gamma 
=
\gamma\- \b R\gamma 
=\begin{pmatrix}
    S\- RS \ &\ S\- \Uptheta \\ 0 & 0
\end{pmatrix}.
\end{align}
In components, $\uptheta =\bs e\cdot dx={e^a}_\mu\, dx^{\, \mu}$, and $\bs e: M\rarrow GL(4)$ is the co-tetrad field. 
Given the $\SO$-invariant Minkowski metric ${\upeta}$ on $\RR^4$, the soldering form induces the metric field ${\sf g}\defeq \upeta \circ \uptheta$ on $M$ -- as is typical of Cartan geometries -- which in matrix form (components) is $g=\bs e^T \upeta \bs e \in \Omega^0\big(M, \text{Sym}_n(\RR)\big)$, with $\text{Sym}_n(\RR)$ the additive group (vector space) of symmetric real matrices. Clearly, $g^\gamma =g$.

The $\SO$-dressing field is 
$\bs u=\bs u[\b A]\defeq \begin{psmallmatrix}
    \bs e & 0 \\ 0 & 1
\end{psmallmatrix}$, and indeed satisfies the defining property $\bs u^\gamma =\gamma\- \bs u$, special case of  \eqref{dressing-field-def}.
One has then the $\SO$-invariant dressed Cartan connection and its dressed curvature
\begin{equation}
\begin{aligned}
\label{Dress-SO-GR}
\b \Gamma = \b A^{\bs u} 
&=
\bs u\- \b A\bs u + \bs u\-d\bs u, 
 &\text{ and }\qquad 
\b {\sf R} =\b R^{\bs u} 
&=
\bs u\- \b R\bs u , \\
\begin{pmatrix} 
\,\Gamma & dx^{\phantom. } \\ 0 & 0\end{pmatrix}
&=
\begin{pmatrix}
   \, \bs e\- A \bs e + \bs e\- d\bs e\ &\ \bs e\- \uptheta^{\phantom. } \\ 0 & 0
\end{pmatrix},
&
\begin{pmatrix}
\,{\sf R} & {\sf T}^{\phantom. } \\ 0& 0 \end{pmatrix}
&=\begin{pmatrix}
   \, \bs e\- R\bs e \ &\ \bs e\- \Uptheta^{\phantom. } \\ 0 & 0
\end{pmatrix}.
\end{aligned}
\end{equation}
where $\Gamma \defeq   A^{\bs e}=\bs e\-  A \bs e + \bs e\- d\bs e$ is just the affine connection,  $dx=\uptheta^{\bs e}=\bs e\- \uptheta$ is the dressed soldering form, 
and  ${\sf R}=d\Gamma +\tfrac{1}{2}[\Gamma, \Gamma]$.
This is a case of self-dressing, for $\b A$, or of dressing of $A$ by the (`internal') d.o.f.\ of $\uptheta$.
The metric (matrix) $g$ itself can be re-interpreted as the dressing of $\upeta$: $g=\upeta^{\bs e}$. 

Now, since under $\Diff(M)$ one has $\psi^*\uptheta = \psi^*e  \, \psi^* dx=\psi^*e \,  J(\psi) dx'$ with $J(\psi)$ the Jacobian of  $\psi \in \Diff(M)$, the dressing field transforms as 
\begin{align}
\label{Gr-SO-dressing-field}
\bs u^\psi = \psi^*\bs u\, C(\psi), 
\quad\text{ with }\quad
C(\psi)=\begin{psmallmatrix} J(\psi) & 0 \\ 0 & 1\end{psmallmatrix}.
\end{align}
Since, furthermore, the Jacobian is precisely an example of 1-cocycle, or crossed homomorphism, for $\Diff(M)$ -- actually the canonical, foundational, case -- satisfying $J(\psi \circ \psi') = [\psi'^*J(\psi)] \, J(\psi')$ (chain rule), it trivially follows 
\begin{align}
\label{C-Jacobian-1-cocycle}
C(\psi \circ \psi') = [\psi'^*C(\psi)] \, C(\psi').
\end{align}
We are precisely in the situation of Proposition 3, eq.\ \eqref{1-cocycle-general-def-diff}.
From which follows the well-known transformation of the affine connection 1-form,  the Riemann curvature and torsion 2-forms, as well as the metric:
\begin{align}
\label{Standard-Riem-fields=cocyclic}
 \b\Gamma^{\,\psi} &= C(\psi)\- [\psi^*\b\Gamma]\, C(\psi) + C(\psi)\-dC(\psi),
&\quad 
 \b{\sf R}^{\,\psi} &= C(\psi)\- [\psi^*\b{\sf R}]\, C(\psi),  \notag\\
 \begin{pmatrix} 
 \,\Gamma^{\,\psi} & dx^{\,\psi} \\[1mm] 0 & 0
 \end{pmatrix}
 &=
 \begin{pmatrix}
\,J(\psi)\- [\psi^*\Gamma]\, J(\psi) + J(\psi)\-dJ(\psi)\  &\ {dx'}^{\phantom. }  \\[1mm] 0 & 0 \end{pmatrix},
&\quad 
 \begin{pmatrix} 
\,{\sf R}^{\,\psi} & {\sf T}^\psi \\[1mm] 0 & 0
 \end{pmatrix}
 &=
 \begin{pmatrix}
\,J(\psi)\- [\psi^*{\sf R}]\, J(\psi) \  & J(\psi)\- [\psi^*{\sf T}]^{\phantom. }  \\[1mm] 0 & 0 \end{pmatrix},
 \notag\\[2mm]
g^{\,\psi} &= J(\psi)^T [\psi^*g]\, J(\psi). 
\end{align}
These standard geometrical object are thus naturally cocyclic fields under $\Diff(M)$. 
In particular, $\Gamma$ indeed induces the $\Diff(M)$-covariant derivative $D^{\bs u}= d\  + \Gamma$ on dressed tensorial forms (tensors fields).
The cocyclic property \eqref{C-Jacobian-1-cocycle} ensures that the action of $\Diff(M)$ on the above fields is a right action, e.g.\ $(\Gamma^{\,\psi})^{\psi'}=\Gamma^{\,\psi \circ \psi'}$.

One may notice that, here also, the dressed soldering $dx=\uptheta^{\bs e} =\bs e\- \uptheta$  is $\Diff(M)$-invariant:  $dx^{\,\psi} = (\bs e^\psi)\- \psi^*\uptheta = [J(\psi)\-\psi^* \bs e\-]\ \psi^*\bs e\, J(\psi)\, dx' = dx'$.  
As discussed in section \ref{Cocyclic transformation under Diff(M)}, this reflects the $\Aut(LM)$-invariance \eqref{Aut-inv-solder-form} of the canonical soldering form $\theta$  on the frame bundle $LM$ of $M$ \cite{Trautman1980}. 
It is the case that the canonical soldering form on $LM$ is part of a Cartan connection (here $\b\Gamma$) whose  Ehresmann (principal) part (here $\Gamma)$, is non-canonical \cite{Kobayashi1972, Ochiai}. 

The Lie derivative is $ \mathfrak L_X \upphi \defeq \tfrac{d}{d\s}\, \upphi^{\psi_s} |_{s=0}$, with $X=\tfrac{d}{d\s} \psi_s\, |_{s=0} = \bs X\!\cdot\!\d$ the vector field generating $\psi$, 
while the  Lie derivative of forms is $L_X \upphi\defeq \tfrac{d}{d\s}\, \psi_s^*\upphi \,|_{s=0}$, and also given by Cartan's magic formula $L_X =[\iota_X, d]$.
So, the linearization of \eqref{Standard-Riem-fields=cocyclic} immediately yields the well-known results (see e.g.\ chap.\ 12 of \cite{Bertlmann}):
\begin{align}
 \label{Lie-deriv-GR}
 \mathfrak L_X \b \Gamma &= L_X \b \Gamma + {\b D}^{\bs u} a(X), 
&\quad 
  \mathfrak L_X \b{\sf R} &= L_X \b{\sf R} + [\b{\sf R},  a(X)],  \notag\\
 \begin{pmatrix} 
 \,\mathfrak L_X \Gamma & \mathfrak L_X dx^{\phantom. } \\[1mm] 0 & 0
 \end{pmatrix}
 &=
 \begin{pmatrix}
\, L_X \Gamma + D^{\bs u} (\d\bs X) & 0^{\phantom. } \\[1mm] 0 & 0^{\phantom. } 
\end{pmatrix},
&\quad 
 \begin{pmatrix} 
 \,\mathfrak{L}_X  {\sf R} &  \mathfrak L_{X}  {\sf T}^{\phantom. }  \\[1mm] 0 & 0
 \end{pmatrix}
 &=
 \begin{pmatrix}
\,L_X {\sf R} + [{\sf R},  \d {\bs X}]\  & 
L_X   {\sf T} -  (\d \bs X)\, {\sf T}^{\phantom. }
\\[1mm] 0 & 0 
\end{pmatrix}, \notag\\[2mm]
 \mathfrak{L}_X g &= \iota_X d g + (\d \bs{X})^T g + g\, \d \bs X, 
\end{align}
where 
 $a( X)\defeq \tfrac{d}{ds} C(\psi_s) |_{s=0}= \begin{psmallmatrix}
     \d \bs X & 0 \\0 & 0
 \end{psmallmatrix}$ 
 is the $\diff(M)$ 1-cocycle  satisfying the defining property \eqref{1-cocycle-general-def-diff-Lie},
 \begin{align}
 \label{CC-a(X)-GR}
      a([ X,   X'])= X\, a( X') - X' a(  X) - [a( X), a( X')], 
 \end{align}
as necessary to ensures $[\mathfrak L_X, \mathfrak L_{X'}]=\mathfrak L_{[X, X']}$. 
This is  checked by direct computation via $a([ X,   X']) \defeq \begin{psmallmatrix}
    \d \big(\bs X \d \bs X' -\bs X' \d \bs X\big) & 0 \\0 & 1
\end{psmallmatrix}$.
Indeed, as $J(\psi)$ is the fundamental $\Diff(M)$-1-cocycle, its linearization $\d \bs X$ is the fundamental $\diff(M)$-1-cocycle. 
Both feature in the main text as building blocks of the cocycles $C(\j)$ and $a(X)$ controlling the $\Diff(M)$-transformations of the dressed projective Cartan connection $\upvarpi^{\bs u}$.
Remark that $a(X)$ could be called a  `classical' $\diff(M)$-anomaly, and \eqref{CC-a(X)-GR} is its generalized (non-Abelian) ``Wess-Zumino consistency condition". 
Remark also the result $\mathfrak{L}_X dx=0$, reflecting the invariance of the canonical soldering form, mentioned above. 
\medskip

The BRST version is straightforward. 
The total ghost is $(\xi, v)$, with the  Lorentz ghost  $v =\begin{psmallmatrix}
    v_\l &0 \\ 0 & 0
\end{psmallmatrix}$ and $v_\l$ is $\so(1,3)$-valued, $\xi=\bs\xi^{\,\mu}\d_\mu=\bs \xi\, \d$ it the ghost vector field.
The bare BRST algebra satisfied by $\bar A$ and $\bar R$ is,
\label{BRST-GR}
\begin{align}
s \b A  
=
s_{\text{\tiny{$\diff$}}} \bar A \, +\,   s_{\text{\tiny{int}}} \b A
&= L_\xi \bar A \, -\b{D} v = L_\xi \bar A\,   -d v - \bar Av - v \bar A, 
\quad &
 s \bar R 
 =
 s_{\text{\tiny{$\diff$}}} \bar R \, +\,   s_{\text{\tiny{int}}} \b R
&= L_\xi \bar R \, +\, [\b R, v] , \notag\\
\hookrightarrow 
\quad 
\begin{pmatrix} 
s A & s \uptheta \\[1mm] 0 & 0
 \end{pmatrix}
 &=
 \begin{pmatrix}
 L_\xi A\, - D v_\l &   L_\xi \uptheta \, -v_\l \uptheta  \\[1mm] 0 & 0 \end{pmatrix},
&
\hookrightarrow 
\quad
\begin{pmatrix} 
s R &  s \Uptheta \\[1mm] 0 & 0
 \end{pmatrix}
 &=
\begin{pmatrix}
L_\xi R  + \left[R, v_\l \right] &  L_\xi  \Uptheta -v_\l \Uptheta \\[1mm]
 0 & 0 
 \end{pmatrix}, 
\notag \\[2mm]
\text{with } \quad
s\big(\xi, v\big)
=
\big(\,  &s_{\text{\tiny{$\diff$}}} \,\xi\,  , \  s_{\text{\tiny{$\diff$}}}  v +  s_{\text{\tiny{int}}} v\, \big),
&
 \notag\\
=
\big(& -\tfrac{1}{2} \big[\xi, \xi\big]_\diff \,,\ \, 
{L}_{\xi} \,v  - \tfrac{1}{2}\big[v, v \big]_{\text{\tiny{$\so$}}}   \,\Big),
&
\end{align}
where $L_\xi =\iota_\xi d - d\iota_\xi$ is the odd degree Lie derivative on differential forms. 
The BRST counterpart of \eqref{Gr-SO-dressing-field} is $ s_{\text{\tiny{$\diff$}}} \bs u 
 =
 L_\xi \bs u \,+ \,  \bs u a(\xi)$,  
which is a case of \eqref{BRST-res-1s-kind-dressing-cocyclic-diff},
Proposition 3.b  section \ref{Dressed BRST framework and dressed ghosts},
meaning that the dressed total ghost is 
$\big( \xi, v^{\bs u} + a(\xi) \big)$ by \eqref{ghost-shift-dressing}, with 
$a(\xi)=\begin{psmallmatrix}
     \d \bs\xi & 0 \\0 & 0
 \end{psmallmatrix}$ a \emph{cocyclic ghost} for $\diff(M)$.
But since  the BRST version of the dressing field's  defining property is $s_{\text{\tiny{int}}}\bs u = -v \bs u$, i.e.\ 
$\begin{psmallmatrix}
    s\bs e & 0 \\ 0 & 1
\end{psmallmatrix}
=
\begin{psmallmatrix}
    -v_\l \bs e & 0 \\ 0 & 1
\end{psmallmatrix}
$, 
it follows that $v^{\bs u}\defeq \bs u \- v \bs u + \bs u \- s_{\text{\tiny{int}}} \bs u\equiv 0$. 
So~the total ghost is just $\big( \xi,  a(\xi) \big)$, expressing that the dressed fields are fully $\SO$-invariant, and have $\Diff(M)$ as only residual transformations (of the first kind). 
Therefore, by \eqref{dressed-BRST-alg-for-P3-bis} or \eqref{dressed-BRST-alg-P3} of Proposition 3.b, we have the dressed BRST algebra for the dressed fields,
\begin{align}
s_{\text{\tiny{$\diff$}}} \b \Gamma 
&=
L_\xi \bar \Gamma \, -\b{D}^{\bs u} a(\xi)  
\quad &
 s_{\text{\tiny{$\diff$}}} \bar {\sf R} 
&= L_\xi \bar {\sf  R} \, +\, [\b {\sf R}, a(\xi)] , \notag\\
\begin{pmatrix} 
 s_{\text{\tiny{$\diff$}}} \Gamma &  s_{\text{\tiny{$\diff$}}} dx 
 \\ 0 & 0
 \end{pmatrix}
 &=
 \begin{pmatrix}
 L_\xi \Gamma \, - D^{\bs u}(\d \bs\xi) &   0 \\[1mm] 0 & 0 \end{pmatrix},
&
\begin{pmatrix} 
 s_{\text{\tiny{$\diff$}}} {\sf R} &   s_{\text{\tiny{$\diff$}}}  {\sf T}\, \\[1mm] 0 & 0
 \end{pmatrix}
 &=
\begin{pmatrix}
L_\xi {\sf R}  + \left[R, \d\bs \xi \right] &  L_\xi  {\sf T} -(\d\bs\xi) \, {\sf T}\, \\[1mm]
 0 & 0 
 \end{pmatrix}, 
\notag \\[2mm]
   s_{\text{\tiny{$\diff$}}} \big(\xi,  a(\xi) \big)
&=
\left( -\tfrac{1}{2} \big[\xi, \xi\big]_\diff \,,\ \, 
{L}_{\xi} \, a(\xi)   - \tfrac{1}{2}\big[ a(\xi),  a(\xi) \big]   \,\right),
\end{align}
which manifestly reproduces  \eqref{Lie-deriv-GR}. 
In particular, in $ s_{\text{\tiny{$\diff$}}} \b \Gamma$ the soldering component is explicitly computed to be 
$s_{\text{\tiny{$\diff$}}} dx= L_\xi dx -\d\bs \xi dx = -d\iota_\xi dx - \d\bs \xi dx = -d(\bs \xi) + d(\bs\xi) \equiv 0$, which indeed matches $\mathfrak{L}_X dx =0$, and again reflect the invariance of the canonical soldering form.
Also, the non-trivial component of $s_{\text{\tiny{$\diff$}}} a(\xi)$ is
$s_{\text{\tiny{$\diff$}}} \d\bs \xi
 =
 L_\xi \d\bs\xi -\tfrac{1}{2}[\d\bs\xi, \d\bs\xi]$. 
Finally, the non-trivial component of   $s_{\text{\tiny{$\diff$}}} \bs u$  is $s_{\text{\tiny{$\diff$}}} \bs e 
 =
 L_\xi \bs e \,+ \,  \bs e \d\bs\xi$, from which follows that the BRST transformation of the matrix of the metric, $g=\bs e^T \upeta \bs e$, is
 \begin{equation}
 \label{BRST-metric}
  \begin{aligned}
 s_{\text{\tiny{$\diff$}}} g 
 &=
 (s_{\text{\tiny{$\diff$}}} \bs e)^T \upeta \bs e + \bs e^T\upeta (s_{\text{\tiny{$\diff$}}} \bs e) 
 =
(L_\xi \bs e)^T\upeta \bs e + \bs e^T \upeta (L_\xi \bs e)+ (\d\bs\xi)^T \bs e^T \upeta \bs e + \bs e^T \upeta \bs e\d\bs\xi, \\ 
&=
L_\xi g + (\d\bs\xi)^Tg + g \,\d\bs\xi,
\end{aligned}
\end{equation}
which correctly reproduces the well-known result $\mathfrak L_X g$ in   \eqref{Lie-deriv-GR}.  
One may check that $s_{\text{\tiny{$\diff$}}}^2 g =0$ via $s_{\text{\tiny{$\diff$}}} \d\bs\xi$.


\section*{Acknowledgments}  

J.F. is supported by the Austrian Science Fund (FWF), grant \mbox{[P 36542]}, 
and by the Czech Science Foundation (GAČR), grant GA24-10887S.
L.R. is supported by the project GrIFOS, YOUR 2024 MSCA, Seal of Excellence, of which this work is part.
This Project (GrIFOS – CUP E13C24003600006) was supported by the European Union – NextGenerationEU, under the Italian National Recovery and Resilience Plan (NRRP), Mission 4 Component 2 Investment 1.2, funding scheme ``Young Researchers" (D.D. 201, 03.07.2024). 
This work is entirely the product of human minds.  



{
\normalsize 
 \bibliography{Biblio17}
}

\end{document}